\documentclass{aa}

\usepackage{graphicx}
\usepackage{txfonts}
\usepackage{subcaption}
\usepackage{placeins}
\usepackage{amsmath}
\usepackage{booktabs}
\usepackage{multirow}
\usepackage[colorlinks=true,citecolor=blue,linkcolor=blue,urlcolor=blue]{hyperref}
\newcommand{\rev}[1]{#1}
\newcommand{\revb}[1]{#1}
\begin{document}
\titlerunning{K-band interferometry of Herbig Ae/Be stars}
   \authorrunning{Dasgupta et al.}
\title{Probing the inner disks of previously unresolved Herbig stars with near-infrared interferometry}
\author{Anuroop Dasgupta\inst{1,2,3}\corrauth{anuroop.dasgupta@mail.udp.cl}
        \and A.\,Labdon\inst{2}
        \and M.\,Vioque\inst{4}
        \and A.\,J.\,Frost\inst{2}
        \and E.\,Koumpia\inst{5,2}
        \and J.\,D.\,Monnier\inst{6}
        \and N.\,Anugu\inst{7}
        \and T.\,Gardner\inst{8}
        \and M.\,Gutierrez\inst{6}
        \and N.\,Ibrahim\inst{6}
        \and S.\,Kraus\inst{9}}
\institute{Instituto de Estudios Astrofísicos, Facultad de Ingeniería y Ciencias, Universidad Diego Portales, Av. Ejército Libertador 441, Santiago, Chile
\and European Southern Observatory, Alonso de Córdova 3107, Casilla 19001, Vitacura, Santiago, Chile
\and Millennium Nucleus on Young Exoplanets and their Moons (YEMS), Chile
\and European Southern Observatory, Karl-Schwarzschild-Str. 2, 85748 Garching bei München, Germany
\and Joint ALMA Observatory, Alonso de Córdova 3107, Vitacura, Santiago, Chile
\and Astronomy Department, University of Michigan, Ann Arbor, MI 48109, USA
\and The CHARA Array of Georgia State University, Mount Wilson Observatory, Mount Wilson, CA 91203, USA
\and Cooperative Institute for Research in Environmental Sciences, 216 UCB, University of Colorado Boulder, Boulder, CO 80309, USA
\and Astrophysics Group, Department of Physics \& Astronomy, University of Exeter, Stocker Road, Exeter, EX4 4QL, UK}

\date{Received 17 September 2026; accepted 7 December 2026}

   \abstract
   {The inner regions of protoplanetary disks around Herbig stars, where dust sublimates and terrestrial planets may form, need the milliarcsecond resolution of long-baseline near-infrared interferometry. \rev{Previous surveys concentrated on the best-studied Herbig stars, so much of the known population has no resolved constraint on its inner disk.}}
   {We present a near-infrared interferometric survey of 13 Herbig stars whose inner disks had not been resolved before. We characterise their sizes, morphologies and multiplicity, search for resolved Br$\gamma$ emission, and test the size-luminosity relation of brighter Herbigs.}
   {We observed eleven targets ($d = 268$--$465$\,pc) with VLTI/GRAVITY in the K band ($R \approx 500$) and two with CHARA/MIRCX-MYSTIC. We modelled squared visibilities and closure phases with \texttt{PMOIRED}, derived companion detection limits, searched the acquisition images for wide companions, and modelled the Br$\gamma$ line.}
   {All 13 targets are resolved, with $R_\mathrm{in}$ of $0.36$--\rev{$4.1$}\,au across $L \approx 4$--$240\,L_{\odot}$. Most lie above the sublimation radius by factors of $3$--$20$, \revb{and for targets not fully resolved at our longest baseline the stellar flux fraction and disk size remain degenerate, so the sizes carry a model-dependent systematic.} \rev{We resolve two close binaries and recover the wide \textit{Gaia} companion of HD~287823 at $808$\,au; upper limits on the rest span $44$--$429\,M_\mathrm{Jup}$.} Br$\gamma$ is resolved in HD~290770 and HD~37357, more compact than the continuum and, for HD~290770, inside the sublimation radius; both are strong accretors. We identify two transition disk candidates \rev{and detect a brightening of the inner disk of the dipper V1650~Ori, where the disk-to-star flux ratio rises by $2.8$ while the optical photosphere stays unobscured. HIP~3401 is disk-dominated with a flat slope and compact size reminiscent of FUors.}}
   {Inner disk structure varies substantially across a narrow range in luminosity. \revb{Establishing how far the emission exceeds the sublimation scale requires longer baselines that separate the stellar and circumstellar flux directly.}}
   \keywords{protoplanetary disks --
             techniques: interferometric --
             stars: pre-main sequence --
             circumstellar matter --
             binaries: close}

   \maketitle
\nolinenumbers
\nolinenumbers
\renewcommand{\linenumbers}{}
\section{Introduction}
\label{sec:intro}
Herbig stars are intermediate-mass ($1.5$--$15\,M_{\odot}$) pre-main-sequence stars surrounded by circumstellar disks of gas and dust from which planetary systems are expected to form. Millimetre-wavelength observations have shown that their disks are more massive than those around lower-mass T~Tauri stars \citep{Stapper2022, Stapper2026} and exhibit a higher fraction of substructures in the dust continuum \citep{vanderMarel2021}, making them prime candidates for studying planet formation in action. \rev{In particular, the innermost regions of these disks, within the first few astronomical units of the central star, host processes common to all young stellar objects: dust sublimation, accretion, and the formation of terrestrial planets \citep{Dullemond2010}. Around Herbig stars these regions are larger and hotter than around T~Tauri stars, which places them within reach of near-infrared interferometry.} Dust sublimation sets the inner boundary of the dusty disk: silicate grains survive only outside a radius where the temperature drops below $\sim$1200--1800\,K, depending on composition and gas density \citep{Isella2005}. This defines a characteristic sublimation radius that scales with stellar luminosity as $R_\mathrm{sub} \propto L_{\star}^{1/2}$ \citep{Monnier2002}. Theoretical models predict that this inner rim can be vertically extended or ``puffed up'' by direct irradiation from the central star, producing a characteristic near-infrared excess in the spectral energy distribution \citep{Dullemond2001}. Resolving these regions requires angular resolutions of a few milliarcseconds, achievable only through long-baseline near-infrared interferometry. We note at the outset that an interferometric characteristic size need not correspond to the physical dust rim. Scattered light, extended emission, rim geometry, backwarming and inner clearing all move the measured size away from this expectation, and we return to this in Sect.~\ref{sec:size_luminosity}.

Over the past two decades, near-infrared interferometry has been applied to progressively larger samples of Herbig stars, building a detailed picture of their inner disk structure. The first systematic measurements by \citet{Monnier2002} and \citet{Millan-Gabet2007} established the empirical size-luminosity relation, showing that inner disk sizes follow this scaling and are broadly consistent with dust sublimation, albeit with significant scatter. This relation was later refined by the two largest surveys to date: \citet{Lazareff2017} observed 51 Herbig stars with VLTI/PIONIER in the H-band, and \citet{Perraut2019} observed 27 stars with VLTI/GRAVITY in the K-band, both fitting geometric models to characterise the inner disk sizes and orientations. Distinguishing a ring from a Gaussian requires baselines that sample the second visibility lobe, which few datasets reach, so the choice of brightness profile is often set by what the coverage can support rather than by the source itself. These surveys provide the primary reference samples against which we compare our results. Complementary work has revealed substructures in inner disks: \citet{Kluska2020} used image reconstruction to expose asymmetries in the PIONIER data, while \citet{Varga2018} probed the warm silicate emission at 10\,$\mu$m with VLTI/MIDI, though with limited baseline coverage. Image reconstruction with the longer baselines of the CHARA Array has resolved inner disk structure directly in several young systems: \citet{Kraus2020} found direct evidence of disk tearing in the hierarchical triple GW~Ori, \citet{Ibrahim2023} resolved a sub-au cavity and a ring-like dust destruction front in HD~190073, and \citet{Labdon2023} imaged a warped dusty disk wind in SU~Aurigae.

The physical origin of the scatter about the size-luminosity relation remains unsettled. \citet{MarcosArenal2021} tested the main scenarios proposed to explain it, namely the presence of gas inside the dust destruction radius, the disk-to-star accretion mechanism, and whether inner dust cavities inferred from the spectral energy distribution \citep{Meeus2001} could be responsible, using GRAVITY observations of five Herbig Be stars together with a compilation of all Herbig stars resolved in the K-band. They found none of these scenarios to provide a general explanation, and the question remains open. Despite this unexplained scatter, the relation extends to the most luminous young stars: \citet{Koumpia2021} showed that it holds from Herbig stars up to massive young stellar objects. \rev{Interferometry can test the first of these scenarios directly.} \citet{Tannirkulam2008} first showed with sub-milliarcsecond CHARA observations of AB~Aurigae and HD~163296 that a significant fraction of the near-infrared excess arises well inside the expected sublimation radius, and that the emission lacks the sharp edge of an illuminated inner rim. Subsequent work confirmed this across a larger sample, with the interior emission attributed to hot gas or refractory grains \citep{Eisner2007, Benisty2010, Lazareff2017}, and showed that the Br$\gamma$ line at 2.166\,$\mu$m traces accretion flows and disk winds on sub-au scales \citep{Kraus2008}. \rev{Which of these effects dominates cannot be settled from the best-studied stars alone. The expected sublimation radius shrinks as $L_{\star}^{1/2}$ while scattered light, over-resolved emission, rim curvature and inner clearing do not, so towards lower luminosities, and especially below $\sim 30\,L_\odot$, these effects contribute a larger fractional bias to the measured size. Measuring that bias requires a sample that is representative at each luminosity rather than selected by apparent brightness.}

\rev{Despite these advances, the targets of existing interferometric surveys were selected by apparent K-band brightness, which depends on distance, extinction, inclination and disk excess as much as on the star itself. Stellar luminosity, the quantity that enters the size-luminosity relation, is only loosely correlated with it. Previous samples are therefore not necessarily representative of the Herbig population at a given luminosity, and a large fraction of that population still has no interferometric observations at all. Our sample overlaps the luminosity range of previous surveys but consists of Herbig stars that had never been observed interferometrically. The motivation is not to extend the relation to lower luminosities but to test whether it holds for objects drawn from the population without the brightness selection of earlier work. The recent GRAVITY$+$ upgrade will allow such samples to grow in future campaigns.}

In this paper, we present near-infrared interferometric \rev{observations of 13 Herbig stars that no earlier interferometric survey had observed} obtained with VLTI/GRAVITY and CHARA/MYSTIC in the K-band, with supplementary H-band data from CHARA/MIRCX for one target. Our primary aim is to determine whether their characteristic inner disk sizes follow the size-luminosity behaviour established for brighter Herbig stars, and to investigate the origin of any departure from the expected dust sublimation scale. We additionally characterise their inner disk morphologies and flux distributions, search for close and wide companions, which lets us test whether companions are responsible for the sizes, cavities and asymmetries we measure, investigate spatially resolved Br$\gamma$ emission as a probe of the hot gas interior to the dust rim, and use multi-epoch observations to probe inner disk variability. The paper is organised as follows. Section~\ref{sec:obs} describes the sample, observations, and data reduction. Section~\ref{sec:modeling} presents the modelling framework. Section~\ref{sec:results} presents the results. Section~\ref{sec:discussion} discusses the findings in the context of the size-luminosity relation, multiplicity, and inner disk variability. Section~\ref{sec:conclusions} summarises our conclusions.

\section{Observations and data reduction}
\label{sec:obs}

\subsection{Sample Selection}
\label{sec:sample}
We drew our sample from the catalogues of known Herbig stars compiled by \citet{Vioque2018}, \citet{GuzmanDiaz2021}, and \citet{Valegard2021}. From these, we selected objects that show a near-infrared excess indicative of a hot inner disk and that had not been previously observed with optical or near-infrared interferometry. To ensure the disks could be spatially resolved, we restricted the sample to objects within 1\,kpc, since at larger distances the sizes predicted by the size-luminosity relation of \citet{MarcosArenal2021} fall below the resolution available at the VLTI and the CHARA Array. We did not impose a predicted angular size threshold on individual targets, so the selection does not bias the distribution of measured sizes. A further consideration was the technical feasibility with GRAVITY at the time of the proposal.

The full proposed sample comprises 23 targets in the southern hemisphere to be observed with VLTI/GRAVITY and 6 targets in the northern hemisphere with CHARA/MIRCX-MYSTIC. In this paper, we present results for the 11 GRAVITY targets and 2 CHARA targets for which observations have been obtained to date. The observed subset is not a random draw from the proposed sample. \rev{The 11 GRAVITY targets span $\log(L/L_{\odot}) = 0.63$ to $1.94$ with a median of $1.08$; including the two CHARA targets the full observed sample spans $0.63$ to $2.38$ with a median of $1.35$. The targets still awaiting observation span $0.21$ to $4.11$ with a median of $1.55$, and the most luminous targets in the proposal have not yet been observed.} A two-sample Kolmogorov-Smirnov test gives $p = 0.09$ in luminosity and $p = 0.02$ in distance. The sample presented here therefore probes a narrower range than the programme as a whole, which should be borne in mind when we compare our targets with previous surveys in Sect.~\ref{sec:size_luminosity}.

\begin{figure*}
\centering
\includegraphics[width=0.62\textwidth]{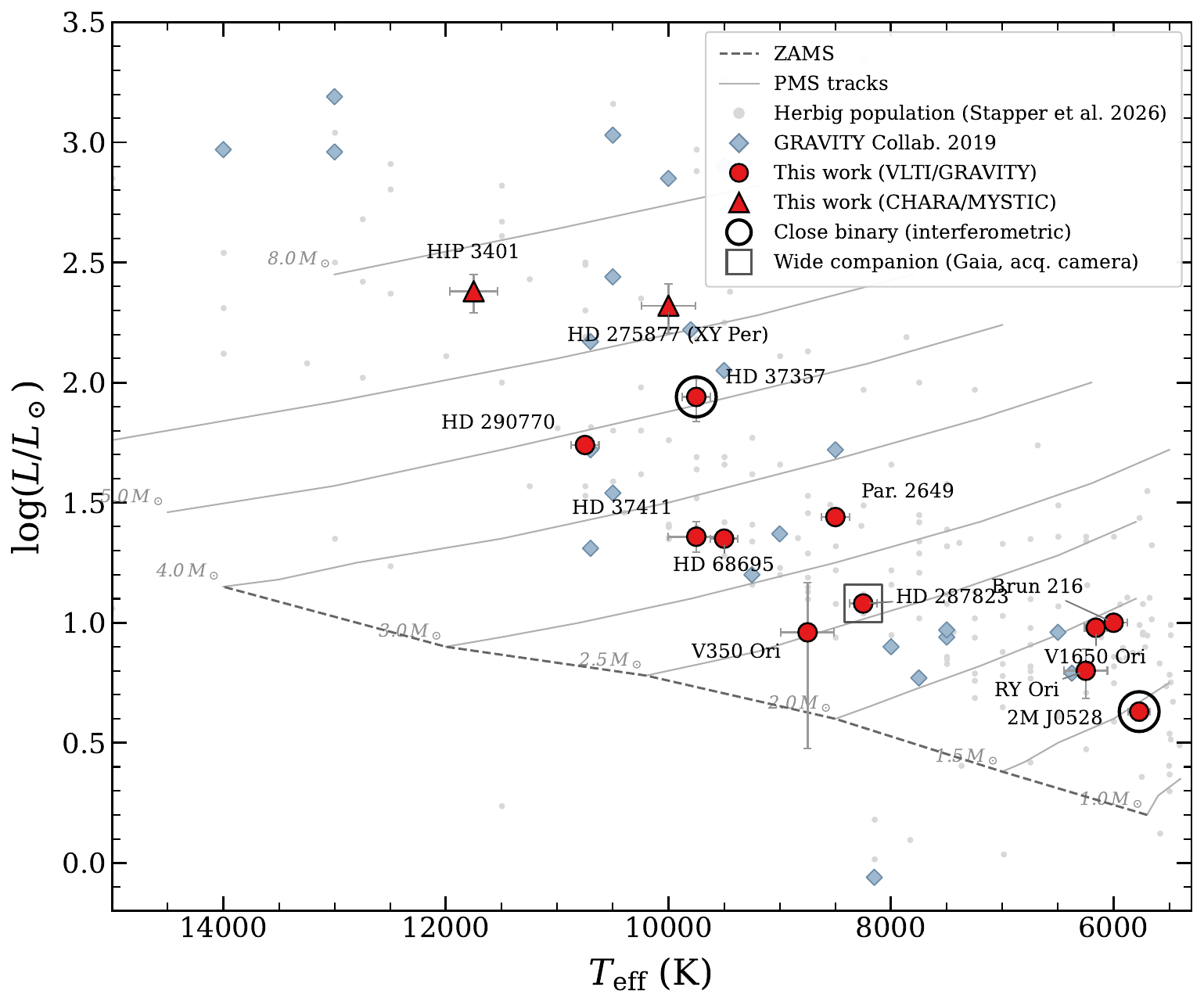}
\caption{Hertzsprung-Russell diagram of our sample. Red circles show VLTI/GRAVITY targets and red triangles show CHARA/MIRCX-MYSTIC targets. Open black rings mark the two close binaries resolved interferometrically, \rev{and an open grey square marks HD~287823, whose wide \textit{Gaia} companion is recovered in the acquisition-camera images.} Blue diamonds show the GRAVITY sample of \citet{Perraut2019}, and light grey circles the full Herbig population within 1\,kpc from \citet{Stapper2026}, which is the parent sample from which our targets are drawn. Our median luminosity, $\log(L/L_\odot) = 1.35$, is close to that of the parent population, $1.33$, so the sample occupies the middle of the Herbig luminosity distribution rather than its faint end; what distinguishes these targets is that none had been resolved interferometrically before. Pre-main-sequence evolutionary tracks and the zero-age main sequence (ZAMS) from \citet{Bressan2012} are shown in grey, with initial masses indicated. Error bars denote the $1\sigma$ uncertainties on $T_\mathrm{eff}$ and $\log(L/L_\odot)$.}
\label{fig:hr}
\end{figure*}

The GRAVITY targets lie at distances of 268--465\,pc, most of them projected towards the Orion star-forming region, while the two CHARA targets lie further away, at 419 and 552\,pc. We adopt stellar parameters from \citet{Stapper2026}, who compile homogeneous distances, luminosities, effective temperatures, ages, accretion rates, and disk masses for the Herbig population within 1\,kpc. HIP~3401 appears in that catalogue under the identifier BD$+$61\,154. The full set of adopted parameters is summarised in Table~\ref{tab:stellar}. The resulting sample spans spectral types from B8 to F8, effective temperatures from 5770 to 11750\,K, and luminosities from $\log(L/L_{\odot}) = 0.63$ to 2.38. These ranges follow from the selection rather than being criteria applied to it, since no luminosity cut was imposed. The positions of our targets in the Hertzsprung-Russell diagram are shown in Fig.~\ref{fig:hr}, alongside the sample of \citet{Perraut2019} and the full Herbig population within 1\,kpc. Our median luminosity, $\log(L/L_{\odot}) = 1.35$, is close to that of the parent population, $1.33$, so the sample is representative of the Herbig population in luminosity, and what distinguishes it is the absence of prior interferometric coverage. For brevity we refer to 2MASS~J05281785$+$0110061 as 2MASS~J05281785 throughout.

\begin{table*}
\caption{Stellar parameters of the sample.}
\label{tab:stellar}
\centering
\scriptsize
\setlength{\tabcolsep}{3pt}
\begin{tabular}{llcccccccccc}
\hline\hline
Target & SpTy & $d$ (pc) & $K$ (mag) & $\log(L/L_{\odot})$ & $M_\star$ ($M_\odot$) & $T_\mathrm{eff}$ (K) & $A_V$ (mag) & $\log(t/\mathrm{yr})$ & $\log(L_\mathrm{acc}/L_{\odot})$ & $\log(\dot{M}_\mathrm{acc})$ & $R_\mathrm{sub}$ (au) \\
\hline
V1650 Ori       & F7   & $352.8^{+3.1}_{-3.3}$   & 7.968 & $0.979^{+0.011}_{-0.037}$ & $1.85\pm0.05$ & $6160^{+100}_{-100}$   & 0.56 & $6.768\pm0.040$ & \dots                     & \dots                      & $0.105^{+0.001}_{-0.004}$ \\
HD 37411        & A3   & $347.7^{+5.0}_{-5.9}$   & 7.579 & $1.358^{+0.063}_{-0.064}$ & $2.09\pm0.04$ & $9750^{+250}_{-250}$   & 0.50 & $6.899\pm0.106$ & $0.445^{+0.432}_{-0.275}$ & $-6.919\pm0.279$           & $0.162^{+0.012}_{-0.012}$ \\
Parenago 2649   & A5e  & $393.1^{+2.9}_{-2.1}$   & 7.978 & $1.440^{+0.010}_{-0.010}$ & $2.06\pm0.01$ & $8500^{+125}_{-125}$   & 4.08 & $6.753\pm0.008$ & $0.648^{+0.078}_{-0.068}$ & $-6.552\pm0.061$           & $0.178^{+0.002}_{-0.002}$ \\
RY Ori          & F7   & $346.8^{+2.3}_{-2.4}$   & 8.280 & $0.800^{+0.089}_{-0.114}$ & $1.57\pm0.09$ & $6250^{+194}_{-194}$   & 1.77 & $6.963\pm0.077$ & $0.295^{+0.094}_{-0.076}$ & $-6.841^{+0.137}_{-0.110}$ & $0.085^{+0.009}_{-0.010}$ \\
Brun 216        & F8   & $383.5^{+2.6}_{-2.5}$   & 8.279 & $1.000^{+0.030}_{-0.030}$ & $1.99\pm0.10$ & $6000^{+125}_{-125}$   & 0.07 & $6.662\pm0.073$ & $-0.012^{+0.104}_{-0.084}$& $-7.118^{+0.106}_{-0.092}$ & $0.108^{+0.004}_{-0.004}$ \\
HD 287823       & A0   & $343.3^{+3.2}_{-2.9}$   & 7.900 & $1.080^{+0.010}_{-0.010}$ & $1.83\pm0.03$ & $8250^{+125}_{-125}$   & 0.00 & $7.009\pm0.037$ & $0.378^{+0.260}_{-0.189}$ & $-6.927\pm0.179$           & $0.118^{+0.001}_{-0.001}$ \\
HD 290770       & B9   & $394.1^{+4.0}_{-4.5}$   & 7.078 & $1.740^{+0.010}_{-0.010}$ & $2.71\pm0.05$ & $10750^{+125}_{-125}$  & 0.80 & $6.567\pm0.027$ & $0.724^{+0.161}_{-0.137}$ & $-6.648^{+0.119}_{-0.113}$ & $0.252^{+0.003}_{-0.003}$ \\
HD 68695        & A3V  & $375.0^{+2.1}_{-2.2}$   & 8.083 & $1.350^{+0.020}_{-0.020}$ & $2.06\pm0.02$ & $9500^{+125}_{-125}$   & 0.50 & $6.899\pm0.024$ & $-0.095^{+0.505}_{-0.316}$& $-7.442\pm0.321$           & $0.161^{+0.004}_{-0.004}$ \\
V350 Ori        & A7V  & $391.6^{+7.7}_{-6.3}$   & 8.371 & $0.960^{+0.207}_{-0.483}$ & $1.82\pm0.06$ & $8750^{+238}_{-238}$   & 0.69 & $7.199\pm0.087$ & $0.321^{+0.252}_{-0.180}$ & $-7.061^{+0.211}_{-0.177}$ & $0.103^{+0.028}_{-0.040}$ \\
HD 37357        & A3V  & $465.1^{+53.2}_{-41.3}$ & 7.368 & $1.940^{+0.079}_{-0.101}$ & $2.80\pm0.12$ & $9750^{+125}_{-125}$   & 0.00 & $6.431\pm0.051$ & $1.342^{+0.099}_{-0.087}$ & $-5.859^{+0.115}_{-0.099}$ & $0.317^{+0.031}_{-0.035}$ \\
2MASS J05281785 & F8   & $268.3^{+8.4}_{-10.2}$  & 8.366 & $0.630^{+0.034}_{-0.039}$ & $1.65\pm0.06$ & $5770^{+100}_{-100}$   & 0.87 & $6.832\pm0.054$ & \dots                     & \dots                      & $0.070^{+0.003}_{-0.003}$ \\
\hline
HD 275877       & A2II & $419.5^{+6.0}_{-5.4}$   & 6.092 & $2.320^{+0.091}_{-0.113}$ & $3.73\pm0.19$ & $10000^{+244}_{-244}$  & 1.47 & $6.091\pm0.065$ & $1.188^{+0.063}_{-0.055}$ & $-5.967^{+0.117}_{-0.098}$ & $0.491^{+0.054}_{-0.063}$ \\
HIP 3401        & B8eq & $552.2^{+3.7}_{-4.3}$   & 5.896 & $2.380^{+0.070}_{-0.090}$ & $3.60\pm0.14$ & $11750^{+215}_{-215}$  & 1.90 & $6.165\pm0.047$ & $2.067^{+0.050}_{-0.044}$ & $-5.186^{+0.088}_{-0.079}$ & $0.527^{+0.044}_{-0.052}$ \\
\hline
\end{tabular}
\tablefoot{\rev{The upper block lists the GRAVITY targets and the lower block the CHARA targets; instruments and configurations are given in Table~\ref{tab:obs_log}.} Distances, luminosities, stellar masses, effective temperatures, stellar ages, accretion luminosities, and mass accretion rates are adopted from \citet{Stapper2026}, which compiles homogeneous parameters for the Herbig population within 1\,kpc. HIP~3401 appears in that catalogue as BD$+$61\,154. Accretion luminosities and rates are logarithmic; $\dot{M}_\mathrm{acc}$ is in $M_\odot\,\mathrm{yr}^{-1}$. Entries marked \dots have no measurement in that catalogue. Spectral types and $K$ magnitudes are from SIMBAD and 2MASS respectively. The dust sublimation radius $R_\mathrm{sub}$ is computed for $T_\mathrm{sub} = 1500$~K following \citet{Monnier2002}, as $R_\mathrm{sub} = 0.034\,(L_\star/L_\odot)^{1/2}\,(1500\,\mathrm{K}/T_\mathrm{sub})^2$~au, with its uncertainty propagated from $L_\star$; this is a uniform fiducial value, and Sect.~\ref{sec:size_luminosity} considers a broader range of rim assumptions. The luminosities are derived from unresolved photometry, so for HD~37357 and 2MASS~J05281785, which we resolve as binaries in Sect.~\ref{sec:results_geometric}, they include the companion. The extinction $A_V$ was checked by fitting the spectral energy distribution with both the literature value and the value from the Virtual Observatory SED Analyzer \citep[VOSA;][]{Bayo2008}; the two agree for all targets except HD~290770 and HD~68695, where the literature reports no extinction but the SED requires $A_V = 0.80$ and $0.50$~mag respectively, and we adopt the VOSA value that better reproduces the SED.}
\end{table*}

\subsection{VLTI/GRAVITY observations and data reduction}
\label{sec:gravity_obs}
We obtained the GRAVITY observations under ESO programme 116.28Z9 (PI: Aaron Labdon), using the four 1.8\,m Auxiliary Telescopes of the VLTI at Paranal Observatory, Chile. GRAVITY combines the light from the four telescopes in the K-band (2.0--2.4\,$\mu$m) and delivers spectrally dispersed squared visibilities and closure phases \citep{GRAVITYCollab2017}. We used the medium spectral resolution mode ($R \approx 500$), which offers higher sensitivity than the high-resolution mode and is well suited to our faint targets. We observed with the Small (baselines 10--34\,m) and Medium (baselines 21--90\,m) AT configurations. \rev{We deliberately avoided the Large configuration (baselines up to 130\,m): a pilot study showed that some targets were over-resolved on it, and the shorter baselines better sample the visibility transition associated with the characteristic disk size. In hindsight this choice was conservative. For the most compact targets in the sample, the disk visibility at our longest baseline remains at $V^2 \gtrsim 0.4$ (Sect.~\ref{sec:results}), and baselines of 100--130\,m would have constrained their sizes and stellar flux fractions considerably better. Future epochs of the programme will include the Large configuration for these targets.} For each target, we requested up to four epochs across both configurations to build adequate baseline coverage. We obtained the full set for only four targets (V1650~Ori, RY~Ori, HD~37357, and 2MASS~J05281785); scheduling and weather constraints limited the rest to one or two configurations. The baseline coverage therefore varies substantially across the sample. We observed each target in a standard calibrator-science-calibrator sequence, selecting calibrators with the JMMC SearchCal tool \citep{Bonneau2011}. All observations were carried out in service mode between 2025 and 2026. Table~\ref{tab:obs_log} lists the configurations obtained for each target.

We reduced the data with the standard GRAVITY pipeline, version 1.7.0 \citep{Lapeyrere2014} within the ESO Reflex environment \citep{Freudling2013}. The calibrated observables used in this work are the squared visibilities ($V^{2}$) and closure phases from the science combiner.

\subsection{CHARA observations and data reduction}
\label{sec:chara_obs}
We observed two additional targets with the CHARA Array at Mount Wilson Observatory, California, under programme 2024B-675058 (PI: Labdon), using the MIRCX and MYSTIC beam combiners. MIRCX combines the light from up to six telescopes in the H-band ($1.45$--$1.8\,\mu$m), while MYSTIC operates in the K-band ($2.0$--$2.4\,\mu$m), together providing projected baselines up to 331\,m \citep{Anugu2020, Setterholm2022}. For HD~275877 we used both combiners, giving simultaneous H- and K-band coverage. For HIP~3401 we used only the K-band MYSTIC data; the H-band data were of insufficient quality, with no valid closure phases surviving the quality flagging and a severe degeneracy between disk size and halo fraction in the remaining squared visibilities.

We reduced the data with the standard \texttt{mircx\_pipeline} \citep{Anugu2020}, which extracts calibrated squared visibilities and closure phases from the raw interferograms. The CHARA reduction depends on several parameters, such as the coherent and incoherent integration times and the background averaging window. To choose these objectively rather than by default, we reduced each MIRCX and MYSTIC dataset with a range of parameter combinations, producing one set of calibrated OIFITS files per combination. Since every combination reduces the same observations of the same target, the optimal set is the one that yields the most stable calibrated observables. We used the frame-to-frame scatter of the calibrated squared visibilities as the stability metric, computing the standard deviation of $V^{2}$ across repeated frames for each baseline and spectral channel. Comparing these scatter maps across parameter sets, we adopted for each dataset the combination that minimised the $V^{2}$ scatter, and used the corresponding OIFITS files in the subsequent analysis.
\rev{The pipeline flags squared visibilities and closure phases whose fringe signal-to-noise ratio falls below its threshold, and for these two faint targets the flagging removes most of the long baselines: of the 15 baselines in each dataset, only four (34 to 209\,m) retain unflagged K-band $V^{2}$ for HD~275877, and only three (66 to 221\,m) for HIP~3401. The uv plots in Appendix~\ref{app:individual} show all baselines for which data were recorded, whereas the $V^{2}$ and closure-phase panels show only the unflagged subset that enters the fits.}

A summary of all observations, including dates, baseline configurations, and calibrators, is given in Table~\ref{tab:obs_log}.

\begin{table*}
\caption{Log of interferometric observations.}
\label{tab:obs_log}
\centering
\begin{tabular}{llccll}
\hline\hline
Target & Instrument & $N_\mathrm{point}$ & Configs. & $B$ range (m) & Calibrator \\
\hline
V1650 Ori        & GRAVITY & 4 & Med, Med, Sm, Sm  & 9.9--76.2   & HD 32995 (0.165)             \\
HD 37411         & GRAVITY & 1 & Med                & 31.3--82.5  & HD 35928 (0.232), HD 36984 (0.237)    \\
Parenago 2649    & GRAVITY & 1 & Sm                 & 11.3--33.8  & HD 32995 (0.165)            \\
RY Ori           & GRAVITY & 4 & Med, Med, Sm, Sm   & 10.3--88.1  & TYC 85-63-1 (0.135)\rev{, HD 37409 (0.229)} \\
Brun 216         & GRAVITY & 1 & Med                & 29.8--90.1  & HD 31191 (0.121)            \\
HD 287823        & GRAVITY & 2 & Sm, Sm             & 9.7--32.0   & TYC 85-63-1 (0.135)          \\
HD 290770        & GRAVITY & 1 & Med                & 28.3--89.5  & HD 32995 (0.165), HD 38119 (0.297)  \\
HD 68695         & GRAVITY & 1 & Med                & 30.9--77.4  & HD 67000 (0.158)             \\
V350 Ori         & GRAVITY & 2 & Med, Med           & 25.0--88.8  & HD 43629  (0.127)           \\
HD 37357         & GRAVITY & 4 & Med, Med, Sm, Sm   & 11.1--87.9  & HD 36984 (0.237), HD 35928 (0.232)  \\
2MASS J05281785  & GRAVITY & 4 & Med, Med, Sm, Sm   & 10.3--90.5  & HD 241352 (0.121)            \\
\hline
HD 275877        & MIRCX-MYSTIC & 1 & S1-S2-E1-E2-W1-W2 & \rev{33.7--209.3} & SAO 38272 (0.176), HD 31534 (0.584)\\
HIP 3401         & MYSTIC       & 1 & S1-S2-E1-E2-W1-W2 & \rev{65.7--221.5} & SAO 38272 (0.176)          \\
\hline
\end{tabular}
\tablefoot{$N_\mathrm{point}$: number of pointings. Configs.: for GRAVITY, the AT configurations obtained (Med = Medium, Sm = Small); for CHARA, the telescope stations. $B$ range: projected baseline lengths. \rev{For the CHARA targets the range refers to the baselines with unflagged data (Sect.~\ref{sec:chara_obs}).} Values in parentheses after each calibrator are its angular diameter in mas, from SearchCal \citep{Bonneau2011}. The GRAVITY observations were taken between 2025 October and 2026 January under ESO programme 116.28Z9 (PI: Labdon); the four multi-epoch targets (V1650~Ori, RY~Ori, HD~37357 and 2MASS~J05281785) span that full range, while the single- and two-epoch targets were observed within 2025 October and November, except HD~37411 which was observed in 2026 January. The CHARA observations were taken in 2024 October under programme 2024B-675058 (PI: Labdon). \rev{The individual epochs, with dates and atmospheric conditions, are listed in Table~\ref{tab:obslog}.}}
\end{table*}

\section{Modelling}
\label{sec:modeling}
We analyse the interferometric data with a geometric modelling framework, which characterises the spatial morphology of the emission directly from the visibilities and closure phases without assuming a physical disk structure. We performed the modelling using \texttt{PMOIRED} \citep{Merand2022}, a Python tool for parametric model fitting of optical interferometric data, which fits parametric brightness distributions directly to the calibrated squared visibilities ($V^{2}$) and closure phases (T3PHI), without image reconstruction. In this section we describe the continuum modelling, the method used to derive companion detection limits, and the modelling of the spatially resolved Br$\gamma$ emission.

\subsection{Continuum modelling}
\label{sec:pmoired_continuum}

We model the brightness distribution of each target as a combination of an unresolved central star, a resolved circumstellar component, and an over-resolved halo. We treat the central star as an unresolved point source ($V_{\star} = 1$). This is an excellent approximation at the distances of our targets: the expected stellar angular diameters are at most $\sim0.1$--$0.2$\,mas, well below the interferometric resolution of $\sim1$\,mas. We describe the circumstellar component by either an elliptical Gaussian or a ring, whichever fits better, and parameterise its spectral behaviour across the K-band by a power-law spectral index (SPX). The halo represents fully over-resolved emission that contributes flux but is completely resolved at all baselines, lowering the measured visibility uniformly. The free parameters are the angular size (\rev{full width at half maximum, FWHM}) of the circumstellar component, its inclination and position angle, the disk-to-star flux ratio, the halo flux fraction, and the spectral index.

\rev{We leave the unresolved flux fraction free, without the prior from the photometric SED that \citet{Lazareff2017} and \citet{Perraut2019} added to their fits to pull the circumstellar fraction towards the value expected from the photosphere. The two choices are not equivalent: a tight prior forces any compact excess into the resolved component and shrinks the fitted size, while leaving the fraction free returns the partition that the data and the chosen model shape allow. We compare the two in Sect.~\ref{sec:results_geometric}.}

The formalism for computing model visibilities from parametric brightness distributions is described in detail by \citet{Berger2003} and \citet{Merand2022}, and we summarise only the essentials here. Each component contributes a complex visibility, and the total is their flux-weighted sum. For our star, disk, and halo model, the squared visibility is
\begin{equation}
V^{2} = \left| \frac{f_{\star}(\lambda)\,V_{\star} + f_\mathrm{disk}(\lambda)\,V_\mathrm{disk}(u,v)}{f_{\star}(\lambda) + f_\mathrm{disk}(\lambda) + f_\mathrm{halo}(\lambda)} \right|^{2},
\label{eq:vis2_pmoired}
\end{equation}
with $V_{\star} = 1$ for the unresolved star and $V_\mathrm{halo} = 0$ for the fully resolved halo. We parameterise the chromatic variation of the disk flux across the K-band as a power law $f_\mathrm{disk}(\lambda) \propto (\lambda/\lambda_0)^{d}$, where $d$ is the spectral index (SPX) and $\lambda_0$ is a reference wavelength.

We did not assume a fixed model for all targets. Instead, we started from the simplest physically motivated model, a star with an elliptical Gaussian disk, a power-law spectral index, and an over-resolved halo (hereafter Gauss+SPX+halo), and added complexity only when the data required it. For each target, we judged the fit both by the reduced $\chi^{2}$ and by the \rev{bootstrap distributions}, checking that the parameters were well constrained and did not run to unphysical values or show strong degeneracies. We adopted a more complex model only when it clearly improved the $\chi^{2}$ while keeping the parameters well behaved. This procedure led to the following target-specific choices. Most targets were well described by the Gauss+SPX+halo model. For Brun~216, which shows a resolved inner cavity, we adopted a ring model instead. For HD~68695 and V350~Ori, we added a spatial offset of the disk centroid from the star to reproduce the closure-phase signal. For HD~37357 and 2MASS~J05281785, we added a binary point source to account for the detected companions, which we identify in Sect.~\ref{sec:results_geometric}. For V1650~Ori, which shows strong inter-epoch \rev{variability of its K-band flux fractions}, we fitted the four epochs both jointly and individually; we present this analysis in Sect.~\ref{sec:v1650ori}. HD~68695 required more freedom than the other targets. Its visibilities show a chromatic behaviour that a single disk spectral index cannot reproduce, so for this target we allowed the stellar and halo components to carry their own spectral slopes. The additional parameters are correspondingly less well constrained than elsewhere in the sample, and we treat its spectral decomposition as indicative rather than as a measurement.

The choice between a Gaussian and a ring depends on our baseline coverage. The two profiles differ mainly through the secondary maximum in $V^{2}$ at intermediate baselines, whose depth reflects the sharpness of the inner rim. We deliberately avoided the longest AT configurations (Sect.~\ref{sec:gravity_obs}), so for most targets the data do not sample the spatial frequencies where the two diverge, and the Gaussian is preferred simply because nothing in the data requires more structure. Brun~216 is the exception: its visibility minimum is sharp enough to demand a ring. We used the same power-law spectral index for the ring as for the Gaussian disks, and this target is the only one whose fit requires no halo component. Earlier work reaches the same conclusion in both directions. \citet{Lazareff2017} found ring-like distributions to give significantly better $\chi^{2}$ than elliptical Gaussians for most of their PIONIER sample, while \citet{Setterholm2018}, using longer CHARA baselines, found a Gaussian to describe HD~163296 and HD~190073 better than a narrow ring.

We modelled the two CHARA targets separately in the H- and K-bands. For HD~275877, we fitted a Gauss+halo model independently in each band. The H-band data alone do not separate the disk size from the halo fraction, so we anchored the H-band halo to the K-band value through a wavelength-dependent scattering prescription, $f_\mathrm{halo,H} = f_\mathrm{halo,K}\,(\lambda_K/\lambda_H)^{\alpha}$. We fixed $\alpha$ by scanning it from $0$ to $3$ in steps of $0.25$ and refitting at each value. The reduced $\chi^{2}$ falls monotonically with $\alpha$, from $1.28$ at $\alpha = 0$ to $0.93$ at $\alpha = 2$, crossing unity near $\alpha \approx 1.75$. We adopted $\alpha = 1.5$, which gives $\chi^{2}_\mathrm{red} = 1.05$ without entering the overfitting regime, and which returns an H-band size smaller than the K-band one, as expected if the shorter wavelength traces hotter and more compact material. The choice is not strongly constrained: $\alpha = 1.0$ and $\alpha = 2.0$ shift $R_\mathrm{in,H}$ by $+0.09$ and $-0.10$\,au respectively, comparable to its statistical uncertainty, so the H-band size carries this systematic in addition to the quoted errors.

HIP~3401 required a different treatment: the fit does not require an unresolved stellar component, so we modelled it with a disk and halo alone. This does not mean the photosphere contributes nothing in the K-band, only that our data do not constrain a separate unresolved component.

We determined the best-fit parameters by least-squares minimisation of the $\chi^{2}$ from the $V^{2}$ and closure-phase residuals. \rev{We chose this over a Markov chain Monte Carlo exploration for two reasons. The single-disk models have six free parameters, the binary and offset models a few more, and all have smooth $\chi^{2}$ surfaces, so a local minimiser started from a coarse grid finds the global minimum reliably. More importantly, several fits have $\chi^{2}_\mathrm{red} > 1$ (Table~\ref{tab:pmoired_results}), so posterior widths derived from the formal likelihood would be underestimated, whereas resampling the data propagates the actual scatter and the parameter covariances without assuming the error bars are correct.} We estimated uncertainties with the bootstrap implemented in \texttt{PMOIRED}, which resamples the calibrated observables and repeats the fit 500 times, \rev{yielding a sampling distribution for each parameter}; we report the 16th--84th percentile ranges. These uncertainties are statistical. They capture the scatter within our data and the covariances between fitted parameters, but not systematic terms such as the uncertainty on the calibrator angular diameters or drifts in the transfer function between calibrator and science observations. The quoted errors on the best-constrained targets should therefore be read as lower bounds on the true uncertainty. The disk size and the halo fraction are strongly anticorrelated in the bootstrap distributions, with correlation coefficients between $-60$\% and $-96$\% and a median of $-75$\% across the eight targets requiring a halo. This is expected, since both lower the visibility at short baselines, and it means the two are not independently constrained by our data. The uncertainties we quote on $R_\mathrm{in}$ include this covariance. Throughout, we adopt the half-flux radius $R_\mathrm{in} = \mathrm{FWHM}/2$ as the characteristic size of the circumstellar emission, following \citet{Lazareff2017} and \citet{Perraut2019}. \rev{We keep the symbol $R_\mathrm{in}$ for continuity with those surveys, but it is a half-light radius: because the Gaussian has extended wings, $R_\mathrm{in}$ should be read as a characteristic emission size rather than as the physical location of the inner rim.} We present the results in Sect.~\ref{sec:results_geometric} and show the individual fits in Appendix~\ref{app:individual}.

\subsection{Companion detection limits}
\label{sec:detection_limits}
To search for faint companions around each target, we used the detection-limit tool implemented in \texttt{PMOIRED}, which follows the method of \citet{Absil2011} as implemented in the \texttt{CANDID} algorithm \citep{Gallenne2015}. Starting from the best-fit continuum model of each target, we injected an additional unresolved point source at randomised positions within the interferometric field of view. The search range is set by the data themselves. The inner bound is half the resolution element, $\lambda/2B_\mathrm{max}$, and the outer bound is the bandwidth-smearing field of view, $\sim R\lambda/2B_\mathrm{max}$, where $R$ is the spectral resolution. For the GRAVITY targets this gives $4$--$6$\,mas to $1.1$--$1.6$\,arcsec, and for the CHARA targets $0.7$ to $26$\,mas, the difference following from their lower spectral resolution and longer baselines. Table~\ref{tab:mass_limits} lists the corresponding physical separations for each target. At each position, we adjusted the flux of the injected companion to find the level at which it produced a $3\sigma$ improvement in $\chi^{2}$ relative to the model without a companion. We repeated this over typically 500 randomised positions, yielding a map of the $3\sigma$ contrast limit as a function of angular separation. We report the median contrast and its distribution across all positions in magnitudes relative to the primary.

Two of the thirteen targets, HD~37357 and 2MASS~J05281785, host a companion detected directly in the interferometric data, through its signature in the closure phases and the modulation of the squared visibilities (Sect.~\ref{sec:results_geometric}). For these two we used the best-fit binary model as the reference, so that the search probes the presence of a tertiary component. For the remaining eleven targets the search probes an undetected secondary.

We converted both the contrast limits and the contrasts of the detected companions into masses using evolutionary models, following the procedure set out in Sect.~\ref{sec:results_companions}. We used the BHAC15 models \citep{Baraffe2015} throughout, except for the companion to HD~37357, which is brighter than the upper end of that grid and for which we used the PARSEC v2.0 isochrones instead \citep{Nguyen2022}. We evaluated each isochrone at the age of its own host, taken from \citet{Stapper2026} and listed in Table~\ref{tab:stellar}, rather than assuming a common age for the sample. These ages span $1.5$--$15.8$\,Myr, so a single assumed value would misestimate the masses in both directions. We propagated the $1\sigma$ age uncertainty of each host into the quoted mass. For the two CHARA targets the achievable contrast places any companion above the upper end of the BHAC15 grid, so we report their limits as flux ratios rather than masses (Sect.~\ref{sec:results_companions}).

We also checked our targets against the \textit{Gaia} proper-motion-anomaly search of \citet{Vioque2026}, which identifies companions with mass ratios $q \gtrsim 0.01$ at separations of $0.1$--$30$\,au. None of our thirteen targets is in that sample, which is restricted to disks with an inner dust cavity resolved at millimetre wavelengths, so the two techniques are at present complementary rather than overlapping. We present the detection limits and the corresponding mass constraints in Sect.~\ref{sec:results_companions}.

\subsection{Acquisition-camera photometry and astrometry}
\label{sec:acq_method}
Alongside the interferometric data, the GRAVITY acquisition camera records H-band field images of all four telescope beams simultaneously \citep{Anugu2018}. We inspected these images for all eleven GRAVITY targets. For each detected source, we measured its position with an intensity-weighted centroid and its flux by aperture photometry, taking the primary as reference. \rev{We converted pixel offsets to on-sky separations using a field-imager plate scale of $79 \pm 2$\,mas\,pixel$^{-1}$ for the Auxiliary Telescopes. This value follows from the $17.8$\,mas\,pixel$^{-1}$ measured on the Unit Telescopes \citep{Anugu2018} scaled by the ratio of the telescope apertures, and it is confirmed by the \textit{Gaia} DR3 positions of the two field sources detected in our images (Sect.~\ref{sec:results_acq}). The field imager therefore covers about $20'' \times 20''$ per telescope (250 pixels), which sets the maximum separation at which we can detect a companion in these images. We derived the on-sky orientation from the instrument header keywords and verified the de-rotation against the same \textit{Gaia} sources. Because the plate scale is not recorded in the headers, we propagate its $\pm 2$\,mas\,pixel$^{-1}$ uncertainty into the separations.} \rev{We cross-matched each detected source against \textit{Gaia} DR3 and used its parallax and proper motion to decide whether it is bound to the target.}

\subsection{\texorpdfstring{Br$\gamma$}{Brg} line modelling}
\label{sec:brg_modeling}
The K-band of the GRAVITY science combiner covers the Br$\gamma$ hydrogen recombination line at $\lambda = 2.1661\,\mu$m, allowing us to search for spatially resolved line emission. We stress that at our medium spectral resolution ($R \approx 500$, channel spacing $2.198$\,nm) the line is sampled by only one to two channels within its fitted width. This is not enough to resolve the line profile, so we do not measure a velocity width. It is, however, sufficient to detect the line and to constrain the spatial scale of the emitting region from the interferometric observables. We therefore aim to locate the line-emitting gas rather than to determine its physical origin, since distinguishing accretion from a disk wind requires kinematic information we do not have. \rev{The pipeline flux spectra also contain an instrumental feature in the channel one resolution element blueward of Br$\gamma$, present in the A0 and D0 beams in every science and calibrator observation and absent in the other two beams; we identified it by comparing the four beams and removed it by dividing each science spectrum by the calibrator spectrum of the same beam before any line analysis.} \revb{Because this division also imprints the photospheric Br$\gamma$ absorption of the calibrator on the result, the line analysis corrects for the photospheres of both the calibrator and the target (Sect.~\ref{sec:results_brg}).}

We modelled the line by fitting the squared visibilities and closure phases simultaneously across all 233 spectral channels of the K-band ($1.97$--$2.48\,\mu$m). We first determined the continuum geometry (disk FWHM, inclination, position angle, spectral index, and halo fraction) from the full-band fit, and then held it fixed. The continuum fit used the full K-band without masking the line channels. Br$\gamma$ occupies two of the 233 spectral channels, so its effect on the continuum geometry is negligible. We then added a Br$\gamma$ emission component, described by a Lorentzian line profile in wavelength space with its own spatial FWHM, independent of the continuum disk size. We fitted this component over a window of 11 channels ($2.155$--$2.180\,\mu$m) bracketing the line. The key output of the fit is the spatial FWHM of the Br$\gamma$ emitting region, which we compare to the continuum disk size. We derived formal uncertainties on the line parameters from 500 bootstrap resampling iterations. We did not use the differential phases. A differential phase signal requires a photocentre shift between the line and continuum channels large enough to exceed the measurement noise, and for the weak line-to-continuum contrasts in our targets, with the line sampled by only one to two spectral channels, the expected shift lies below our sensitivity. The size constraint therefore comes from the change in $V^{2}$ across the line.

The interpretation of a change in $V^{2}$ across the line requires care. The visibility in a spectral channel is a flux-weighted combination of the model components, so a change across Br$\gamma$ can arise in two ways. The first is spatial: line emission from a region more compact than the continuum raises $V^{2}$, while more extended emission lowers it. The second is photometric: absorption that removes flux from one component alters the relative weights of the others and shifts $V^{2}$ without any component changing size. \rev{Our model treats the line as pure emission and does not include the photospheric absorption of the star, so part of the measured visibility change may have a photometric rather than a spatial origin. The sizes we derive therefore carry a systematic uncertainty of unknown sign in addition to the quoted errors, and separating the two contributions would require modelling the photospheric component explicitly.}

\rev{We detect Br$\gamma$ emission in four of the eleven GRAVITY targets and resolve it spatially in two, HD~290770 and HD~37357. We present the results in Sect.~\ref{sec:results_brg}.}

\section{Results}
\label{sec:results}
We first report the geometric properties derived from the continuum fits for all 13 targets (Sect.~\ref{sec:results_geometric}), followed by the companion detection limits and mass constraints (Sect.~\ref{sec:results_companions}) and the Br$\gamma$ results (Sect.~\ref{sec:results_brg}). We then describe V1650~Ori, for which we detect inter-epoch \rev{brightening of the inner disk, a dipper caught between its optical dips} (Sect.~\ref{sec:v1650ori}).

\subsection{Geometric properties of the sample}
\label{sec:results_geometric}
Tables~\ref{tab:pmoired_results} and \ref{tab:pmoired_fluxes} summarise the geometric modelling results. We resolve all 13 targets, with $R_\mathrm{in}$ ranging from $0.36$\,au (HIP~3401) to \rev{$4.07$\,au (Brun~216)}. The disk inclinations span the full range, from nearly face-on ($\sim25^\circ$ for Parenago~2649) to \rev{highly inclined ($\sim82^\circ$ for Brun~216 and $\gtrsim 60^\circ$ for 2MASS~J05281785, where the fit reaches the upper boundary of the allowed range)}. The halo fraction ranges from $\sim1$\% (Parenago~2649) to \rev{$28$\% (HD~68695)}, with a median of $\sim4$\% across the sample.

Eight of the thirteen targets are well described by the standard Star+Gauss+SPX+halo model. Brun~216 instead requires a ring to reproduce the sharp visibility minimum characteristic of a resolved inner cavity, yielding an inner diameter of $15.52^{+0.78}_{-1.31}$\,mas ($5.95$\,au, so a cavity radius of $2.98$\,au) and an outer diameter of $27.41 \pm 0.18$\,mas ($10.51$\,au) at an inclination of $82.4 \pm 0.8^\circ$. \rev{The adopted profile is parabolic between these two diameters. To test whether the cavity size depends on this choice, we refitted the data with a ring of radius $r_0$ convolved with a Gaussian or a Lorentzian kernel, the two profiles used by \citet{Lazareff2017}. All three give the same ring radius, $r_0 = 10.3 \pm 0.2$\,mas ($4.0$\,au), the same half-light radius of $10.6$\,mas ($4.1$\,au), the same inclination and position angle, and indistinguishable $\chi^{2}_\mathrm{red}$ ($2.05$, $2.05$, $2.02$). What depends on the profile is the ring width, and hence where its inner edge is placed: the radius at half maximum on the inner side is $7.9$, $8.5$, and $9.6$\,mas ($3.1$--$3.7$\,au) for the parabolic, Gaussian, and Lorentzian profiles. The ring radius is therefore a robust measurement, whereas the cavity radius of $2.98$\,au is specific to the parabolic profile and should be read as a lower limit on the inner edge. In Table~\ref{tab:pmoired_results} and Fig.~\ref{fig:size_luminosity} we use the half-light radius, $4.1$\,au, so that $R_\mathrm{in}$ has the same meaning as for the Gaussian targets.} \rev{Together with 2MASS~J05281785 ($i \gtrsim 60^\circ$), these are the two highly inclined systems in the sample.} \rev{For 2MASS~J05281785 the inclination should not be read as a measurement of $90^\circ$. Refitting with the inclination fixed on a grid from $90^\circ$ to $50^\circ$ raises $\chi^{2}_\mathrm{red}$ from $6.32$ to only $6.75$, and the FWHM changes from $23.7$ to $19.7$\,mas, so the data require a highly inclined disk but do not distinguish between $i \approx 60^\circ$ and $90^\circ$. The fit settles at the boundary because a Gaussian model gains nothing from a finite minor axis, which is unphysical for a disk of finite scale height. The size and position angle are robust to this choice.}
 
HD~68695 and V350~Ori both show non-zero closure phases that a centro-symmetric model cannot reproduce. Both require a spatial offset of the disk centroid from the stellar position, of $0.59$\,mas ($0.22$\,au) and $0.56$\,mas ($0.22$\,au) respectively. The bootstrap uncertainties for HD~68695 are the largest in the sample, reflecting a strong degeneracy between its disk size and halo fraction, so its offset is less well determined than that of V350~Ori. The companion search of Sect.~\ref{sec:detection_limits} finds nothing above the $3\sigma$ threshold at any separation in either target, so a binary origin can be ruled out. The signals are therefore consistent with an intrinsic asymmetry in the circumstellar emission. A brightness asymmetry at the inner rim, an eccentric inner disk, or an optically thick accretion continuum displaced from the photosphere could each produce them. We note that a photocentre offset does not require the disk itself to be displaced: an asymmetric brightness distribution across an inclined or curved rim shifts the photocentre while the disk remains centred on the star. The present data cannot distinguish between these possibilities.

HD~287823 is the only target where the disk flux exceeds the stellar flux in the K-band, with normalised fractions of $f_\mathrm{disk} = 0.48$, $f_{\star} = 0.43$, and $f_\mathrm{halo} = 0.09$. Its spectral index, SPX $= 10.9^{+0.6}_{-0.8}$, is the steepest in the sample and indicates a very red circumstellar component. Its $R_\mathrm{in}$ of $1.79$\,au is among the largest in the sample, and its fitted inclination of $26.5^\circ$ is close to face-on, so the size is not a projection effect. We discuss the interpretation of this target in Sect.~\ref{sec:disc_classification}. Because the disk dominates the K-band flux, we fixed the stellar flux to the value derived from the broadband $J-K$ photometry, breaking the degeneracy between the stellar and disk contributions. The steep spectral index is therefore conditional on that external constraint: SPX and $f_{\star}$ trade off against each other, and a different assumed stellar flux would return a different value. We treat SPX $= 10.9$ as indicating a very red circumstellar component rather than as a precise measurement.

\rev{HIP~3401 is the only target for which the fit converges to a vanishing unresolved component: the disk and halo alone reproduce the data, with the disk contributing $87$\% of the K-band flux and the halo $13$\%.} It also has the most compact size in the sample, with a FWHM of $1.30 \pm 0.02$\,mas ($R_\mathrm{in} = 0.36$\,au). Unlike the GRAVITY targets, HIP~3401 is fully resolved at our longest \rev{usable} baseline (\rev{$V^{2} \approx 0.04$ at $221$\,m}), so the squared visibilities reach the plateau set by the unresolved flux fraction. That plateau is what constrains the stellar component: a stellar fraction of $0.2$ would raise $V^{2}$ at the longest baselines by more than an order of magnitude above what we measure. \rev{Fixing a point source at increasing flux and refitting the disk and halo gives $f_\star < 0.1$ at $3\sigma$.} The quoted error is the bootstrap scatter alone and excludes calibration systematics (Sect.~\ref{sec:pmoired_continuum}), so the true uncertainty is larger than the $1.4$\% it implies. Its near-infrared spectral slope is flat ($\alpha = -0.55$, measured from $J$ to $M$ band), unlike typical Herbig disks; we discuss this further in Sect.~\ref{sec:discussion}.

For RY~Ori the spectral index is unconstrained: it converged to the upper boundary of the allowed range, so we fixed it at SPX $= 6$. This value is a fitting boundary rather than a measurement, and we do not use it in any physical comparison.

\rev{The unresolved flux fractions in Table~\ref{tab:pmoired_fluxes} are systematically larger than the photospheric contribution expected from the SED. We computed $f_\mathrm{SED}$, the fraction of the 2MASS $K_s$ flux supplied by the stellar photosphere, from the luminosity, effective temperature, distance, and extinction of Table~\ref{tab:stellar}, using PHOENIX model atmospheres and $A_K = 0.112\,A_V$, and propagated the uncertainties of those parameters by Monte Carlo. For the GRAVITY targets $f_\mathrm{SED}$ ranges from $0.16$ to $0.59$, whereas the interferometric $f_\star$ ranges from $0.43$ to $0.96$; the interferometric value exceeds the photospheric one by a factor of $1.6$ to $4.7$ for the eight targets with a free stellar fraction, and by $1.8$ for HD~287823, whose fraction was fixed from the $J-K$ colour. To test whether this reflects the known degeneracy between the stellar and disk contributions \citep{Lazareff2017}, we refitted the nine single GRAVITY targets with the unresolved fraction fixed to $f_\mathrm{SED}$ and the disk and halo sharing the remaining flux. The free-fit values quoted in this comparison are the single least-squares solutions used as the starting point of the refits; Table~\ref{tab:pmoired_results} lists the bootstrap medians, which differ from them by up to $15$\%. For RY~Ori the constrained fit is acceptable ($\chi^{2}_\mathrm{red}$ from $3.69$ to $3.94$) and the FWHM decreases from $2.25$ to $1.91$\,mas, so there the two solutions are degenerate within the data. For the other eight targets the constrained fit is rejected: $\chi^{2}_\mathrm{red}$ increases by a factor of $2.4$ (V350~Ori) to $260$ (Brun~216), with factors of $4$ to $30$ for the rest, and in six cases the fit drives the Gaussian FWHM to zero, that is, it attempts to return the flux to an unresolved component. For HD~287823 and Brun~216 the size changes to $7.7$ and $20.3$\,mas, respectively, with the same large $\chi^2$ penalty. \revb{Within our model, then, the photospheric fraction alone does not reproduce the visibilities at our longest baselines, and the mismatch amounts to $19$\% to $62$\% of the total K-band flux ($f_\star - f_\mathrm{SED}$, Table~\ref{tab:pmoired_fluxes}). We do not read this as the detection of a new component, because at least four effects can produce the same signature and the present data do not distinguish between them: a genuine compact excess within $\lesssim 1$\,mas ($\lesssim 0.4$\,au) from an unresolved rim or from gas or refractory grains inside it; a systematic overestimate of $V^2$ in the calibration, which would mimic unresolved flux; an error in $f_\mathrm{SED}$ from the adopted extinction, from variability between the 2MASS and GRAVITY epochs, or from the photospheric model; and the shape of the geometric model itself, since a ring, a Gaussian, or an additional inner component partition the flux between the unresolved and resolved parts differently and return different stellar fractions from the same data. The free fits already have $\chi^{2}_\mathrm{red}$ of $2$ to $5$, so the model does not describe the data within their errors in any case. We therefore keep the free fits, note that the fitted sizes carry a model-dependent systematic beyond the bootstrap errors for the targets not fully resolved at our longest baseline, and discuss the implications in Sect.~\ref{sec:disc_large_sizes}.} We note that for HD~287823 the stellar fraction fixed from the $J-K$ colour, $0.43$, is itself larger than $f_\mathrm{SED} = 0.24$, because the $J$ band already contains excess emission; the SED-constrained refit gives a FWHM of $7.7 \pm 0.3$\,mas instead of $10.4$\,mas, which does not change its classification. For HIP~3401, by contrast, $f_\mathrm{SED} = 0.08$ is consistent with the interferometric upper limit $f_\star < 0.1$.}

The bootstrap distributions confirm that the key parameters ($R_\mathrm{in}$, inclination, and $f_\mathrm{halo}$) are well constrained for all targets, with no significant multimodality. We note that several fits retain a high reduced $\chi^{2}$, in particular HD~37357 ($11.96$) and 2MASS~J05281785 ($6.32$), and that HD~290770 reaches $5.20$. For these targets the adopted model captures the dominant structure but does not reproduce the data within their formal errors, so the quoted parameters should be read as characterising that dominant structure rather than as a complete description of the source. We show the individual $V^{2}$ and closure phase fits, UV coverage, and model images in Appendix~\ref{app:individual}, and provide the bootstrap corner plots at \url{https://doi.org/10.5281/zenodo.22284307}.

\begin{table*}
\caption{Geometric properties from \texttt{PMOIRED} continuum modelling.}
\label{tab:pmoired_results}
\centering
\begin{tabular}{llcccccc}
\hline\hline
Target & Model & Band & FWHM (mas) & $R_\mathrm{in}$ (au) & $i$ ($^\circ$) & PA ($^\circ$) & $\chi^{2}_\mathrm{red}$ \\
\hline
V1650 Ori       & Star+Gauss+SPX+halo        & K & $2.90^{+0.66}_{-0.56}$  & $0.51^{+0.12}_{-0.10}$ & $37.3^{+6.6}_{-7.9}$  & $-77.6^{+9.6}_{-12.6}$ & 2.99 \\
HD 37411        & Star+Gauss+SPX+halo        & K & $4.40^{+0.46}_{-0.42}$  & $0.76^{+0.08}_{-0.07}$ & $47.4^{+4.5}_{-11.8}$ & $104.2^{+6.5}_{-10.6}$ & 3.57 \\
Parenago 2649   & Star+Gauss+SPX+halo        & K & $8.31^{+0.90}_{-0.80}$  & $1.63^{+0.18}_{-0.16}$ & $24.7^{+6.8}_{-10.0}$ & $-7.2^{+24.2}_{-17.9}$ & 3.21 \\
RY Ori          & Star+Gauss+SPX+halo        & K & $2.66 \pm 0.17$         & $0.46 \pm 0.03$        & $54.3^{+2.9}_{-3.0}$  & $-8.2^{+5.2}_{-6.7}$   & 3.73 \\
Brun 216        & Star+Ring+SPX              & K & \rev{$21.2 \pm 0.4$}    & \rev{$4.07 \pm 0.10$}  & $82.4 \pm 0.8$        & $9.0^{+0.7}_{-0.4}$    & 2.05 \\
HD 287823       & Star+Gauss+SPX+halo        & K & $10.43^{+0.18}_{-0.11}$ & $1.79^{+0.04}_{-0.03}$ & $26.5^{+1.3}_{-1.8}$  & $-18.3 \pm 1.8$        & 3.17 \\
HD 290770       & Star+Gauss+SPX+halo        & K & $6.95 \pm 0.28$         & $1.37 \pm 0.06$        & $38.4^{+6.4}_{-1.2}$  & $9.3^{+6.2}_{-3.6}$    & 5.20 \\
HD 68695        & Star+Gauss+SPX+halo+offset & K & $5.06^{+1.36}_{-0.96}$  & $0.95^{+0.26}_{-0.18}$ & $40.0 \pm 5.8$        & $48.3^{+3.6}_{-5.1}$   & 3.81 \\
V350 Ori        & Star+Gauss+SPX+halo+offset & K & $2.37^{+0.16}_{-0.09}$  & $0.46^{+0.03}_{-0.02}$ & $44.3 \pm 2.9$        & $-23.8 \pm 3.5$        & 3.32 \\
HD 37357        & Star+Gauss+SPX+binary      & K & $2.61^{+0.10}_{-0.12}$  & $0.61^{+0.08}_{-0.06}$ & $39.9^{+2.1}_{-3.5}$  & $24.7^{+3.5}_{-3.6}$   & 11.96 \\
2MASS J05281785 & Star+Gauss+SPX+binary      & K & $23.75^{+1.94}_{-1.56}$ & $3.19^{+0.28}_{-0.24}$ & \rev{$\gtrsim 60$$^{(a)}$} & $78.8 \pm 1.1$         & 6.32 \\
\hline
HD 275877       & Star+Gauss+halo            & H & $2.73^{+0.53}_{-0.31}$  & $0.57^{+0.11}_{-0.07}$ & 0 (fixed)             & 0 (fixed)              & 1.05 \\
HD 275877       & Star+Gauss+halo            & K & $4.24^{+0.16}_{-0.19}$  & $0.89^{+0.04}_{-0.04}$ & 0 (fixed)             & 0 (fixed)              & 1.99 \\
HIP 3401        & Gauss+halo                 & K & $1.30 \pm 0.02$         & $0.36 \pm 0.01$        & 0 (fixed)             & 0 (fixed)              & 1.57 \\
\hline
\end{tabular}
\tablefoot{Model names list all fitted components; ``Star'' denotes an unresolved point source. FWHM is the full width at half maximum of the circumstellar component, and $R_\mathrm{in} = \mathrm{FWHM}/2$ converted to au using the distances in Table~\ref{tab:stellar}; its uncertainty includes both the FWHM and distance errors. \rev{For Brun~216 the model is a ring, and the FWHM column gives twice its half-light radius so that $R_\mathrm{in}$ is defined as for the other targets; the ring has an inner diameter of $15.5^{+0.8}_{-1.3}$\,mas ($2.98$\,au) and an outer diameter of $27.4 \pm 0.2$\,mas ($10.5$\,au), see Sect.~\ref{sec:results_geometric}.} The upper block lists the eleven VLTI/GRAVITY targets and the lower block the two CHARA targets. For HD~275877 we report separate H- and K-band fits, with the H-band halo fraction anchored to the K-band value (Sect.~\ref{sec:pmoired_continuum}). HIP~3401 is the only target whose model requires no stellar component. \rev{$^{(a)}$ The fit converges to the $90^\circ$ boundary of the allowed range; the data require $i \gtrsim 60^\circ$ but do not distinguish higher values (Sect.~\ref{sec:results_geometric}).}}
\end{table*}

\begin{table*}
\caption{Spectral indices and normalised flux fractions from \texttt{PMOIRED} continuum modelling\rev{, compared with the photospheric flux fraction expected from the SED}.}
\label{tab:pmoired_fluxes}
\centering
\begin{tabular}{lcccccccl}
\hline\hline
Target & Band & SPX & $f_{\star}$ & $f_\mathrm{disk}$ & $f_\mathrm{halo}$ & $f_\mathrm{comp}$ & \rev{$f_\mathrm{SED}$} & Notes \\
\hline
V1650 Ori       & K & $3.76^{+0.70}_{-0.67}$  & 0.903 & 0.085 & 0.012 & \dots             & \rev{0.43} & Dipper (Sect.~\ref{sec:v1650ori}) \\
HD 37411        & K & $3.32^{+0.60}_{-0.55}$  & 0.809 & 0.150 & 0.041 & \dots             & \rev{0.19} & \\
Parenago 2649   & K & $4.73^{+0.48}_{-0.39}$  & 0.870 & 0.119 & 0.011 & \dots             & \rev{0.27} & \\
RY Ori          & K & 6.00 (fixed)            & 0.751 & 0.231 & 0.017 & \dots             & \rev{0.33} & SPX at fitting boundary \\
Brun 216        & K & $1.90^{+0.59}_{-0.42}$  & 0.957 & 0.043 & \dots & \dots             & \rev{0.59} & \rev{Inclined ring ($82^\circ$); no halo} \\
HD 287823       & K & $10.90^{+0.55}_{-0.81}$ & 0.427 & 0.481 & 0.092 & \dots             & \rev{0.24} & $f_{\star}$ fixed from $J-K$ \\
HD 290770       & K & $3.97^{+0.97}_{-0.19}$  & 0.757 & 0.216 & 0.037 & \dots             & \rev{0.16} & Br$\gamma$ detected \\
HD 68695        & K & $5.13^{+2.29}_{-1.63}$  & 0.564 & 0.282 & 0.283 & \dots             & \rev{0.28} & Offset 0.59\,mas; halo SPX $= 7.9$ \\
V350 Ori        & K & $7.21 \pm 0.94$         & 0.685 & 0.289 & 0.026 & \dots             & \rev{0.16} & Offset 0.56\,mas \\
HD 37357        & K & $7.00^{+0.43}_{-0.38}$  & \dots & \dots & \dots & $0.389 \pm 0.024$ & \rev{0.34} & Binary; Br$\gamma$ detected \\
2MASS J05281785 & K & \dots                   & \dots & \dots & \dots & $\geq 0.051$      & \rev{0.57} & \rev{Binary; $i \gtrsim 60^\circ$} \\
\hline
HD 275877       & H & \dots                   & 0.590 & 0.227 & 0.182 & \dots             & \dots      & Halo fixed ($\alpha = 1.5$) \\
HD 275877       & K & \dots                   & 0.556 & 0.337 & 0.107 & \dots             & \rev{0.25} & \\
HIP 3401        & K & \dots                   & 0     & \rev{0.872} & \rev{0.128} & \dots & \rev{0.08} & \rev{Disk-dominated; $f_\star < 0.1$ ($3\sigma$)} \\
\hline
\end{tabular}
\tablefoot{Normalised flux fractions satisfy $f_{\star} + f_\mathrm{disk} + f_\mathrm{halo} = 1$. $f_\mathrm{comp}$ is the K-band flux ratio of the companion relative to the primary, listed for the two binaries. For those two targets the flux is modelled as a primary plus a companion rather than split into star, disk, and halo components, so the individual fractions do not apply. Entries marked \dots are not applicable to that model. The upper block lists the eleven VLTI/GRAVITY targets and the lower block the two CHARA targets. For 2MASS~J05281785, fibre attenuation suppresses the companion flux, so the listed ratio is a lower limit (Sect.~\ref{sec:results_geometric}). \rev{$f_\mathrm{SED}$ is the fraction of the 2MASS $K_s$ flux contributed by the stellar photosphere, computed from the luminosity, effective temperature, distance, and extinction of Table~\ref{tab:stellar}; the comparison with $f_\star$ is discussed in Sect.~\ref{sec:results_geometric}.}}
\end{table*}

\subsection{Resolved close binaries}
\label{sec:results_binaries}
\begin{figure*}
\centering
\includegraphics[width=\textwidth]{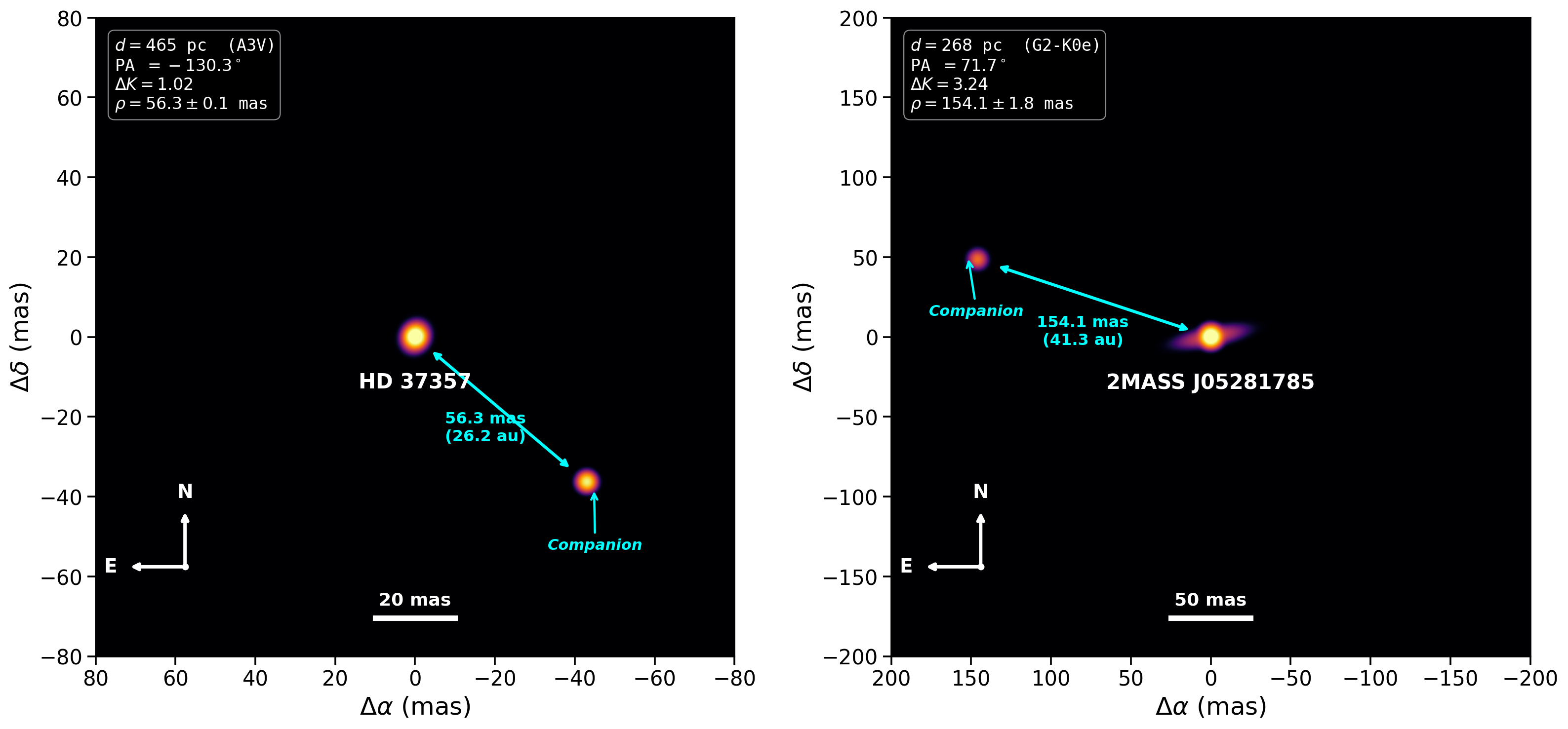}
\caption{Best-fit models of the two close binary systems, shown as synthetic images. Left: HD~37357, with the companion $56.3$\,mas ($26.2$\,au) to the southwest. Right: 2MASS~J05281785, with the companion $154.1$\,mas ($41.3$\,au) to the northeast. Each panel renders the fitted components, the unresolved primary, the Gaussian disk, and the point-source companion, convolved with the interferometric beam ($\lambda/2B_\mathrm{max}$, $2.5$\,mas and $6.5$\,mas respectively) and displayed with an asinh stretch so that the faint companion stays visible beside the primary. These are illustrations of the best-fit models rather than reconstructed images; the fits were performed in the Fourier plane on the squared visibilities and closure phases. The upper-left box gives the distance and spectral type of the primary, the position angle of the companion measured from north through east, the K-band contrast, and the angular separation. North is up, east is to the left.}
\label{fig:binaries}
\end{figure*}

We identify two targets as binary systems, through the non-zero closure phases and the sinusoidal modulation of the squared visibilities that a single resolved disk cannot produce (Figs.~\ref{fig:app_hd37357} and \ref{fig:app_2mass}). Figure~\ref{fig:binaries} shows the resulting sky-plane geometry. HD~37357 hosts a companion at a separation of $56.3$\,mas ($26.2$\,au) with a position angle of $-130.3^\circ$ and a K-band flux ratio of $0.389 \pm 0.024$ ($\Delta K = 1.02$\,mag). We fitted the four epochs together with a single fixed companion position, and the resulting reduced $\chi^{2}$ of $11.96$ is high. Orbital motion over the 99 days spanned by the observations is one possible cause, since a single position cannot describe a moving companion, but we have not tested this by fitting the epochs independently and other sources of model mismatch may contribute. 2MASS~J05281785 hosts a wider companion at $154.1 \pm 1.8$\,mas ($41.3$\,au) with a position angle of $71.7^\circ$ and a flux ratio of $0.051 \pm 0.001$. This companion lies at a significant fraction of the GRAVITY fibre field of view, where the transmission drops. Its measured flux is therefore suppressed: the flux ratio is a lower limit, and the true contrast is $\Delta K \lesssim 3.24$\,mag. The separation and position angle are unaffected, since they come from the fringe phase rather than the throughput.

\subsection{Wide sources in the acquisition-camera images}
\label{sec:results_acq}
\rev{We found resolved sources close to two of the eleven GRAVITY targets, HD~290770 and HD~287823. In both cases the source coincides with a \textit{Gaia} DR3 star once the plate scale and de-rotation of Sect.~\ref{sec:acq_method} are applied, and \textit{Gaia} astrometry settles its nature.}

\begin{figure*}
\centering
\includegraphics[width=\textwidth]{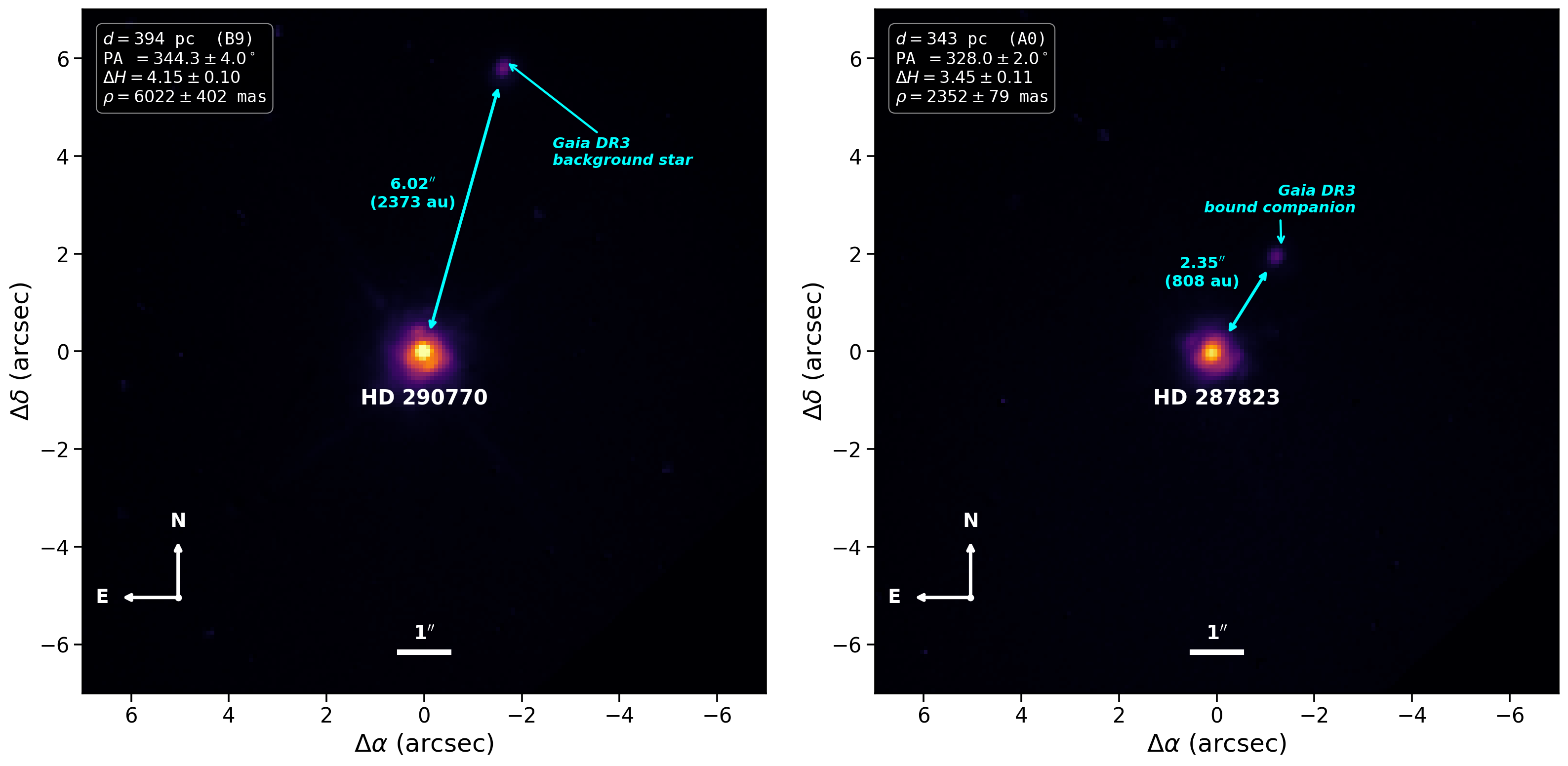}
\caption{\rev{Sources detected in the GRAVITY acquisition-camera H-band field images of HD~290770 (left) and HD~287823 (right). Each panel shows the cleanest of the four telescope sub-windows, background-subtracted and displayed with an asinh stretch and an identical colour scale, at the same angular scale centred on the primary. The images are de-rotated to north up and east to the left, as indicated by the compass, with the plate scale and orientation of Sect.~\ref{sec:acq_method}. The white bar marks $1''$. The primary is connected to the detected source by a double-headed arrow annotated with the projected separation. The upper-left box lists the primary distance and spectral type, the position angle (measured from north through east), the $H$-band contrast ($\Delta H$), and the angular separation ($\rho$), all with $1\sigma$ uncertainties. The source next to HD~287823 is its bound \textit{Gaia} DR3 companion; the source next to HD~290770 is a \textit{Gaia} DR3 background star.}}
\label{fig:acq_companions}
\end{figure*}

\rev{For HD~287823, we detect a source at a separation of $2352 \pm 79$\,mas and a position angle of $328.0 \pm 2.0^\circ$, fainter than the primary by $\Delta H = 3.45 \pm 0.11$\,mag (Fig.~\ref{fig:acq_companions}, right). This is the known \textit{Gaia} DR3 companion at $2.33''$ and position angle $329^\circ$ ($G = 15.3$), whose parallax and proper motion match those of the primary and establish that it is bound. The projected separation is $808 \pm 27$\,au. The companion is much redder than the primary ($\Delta G \approx 5.8$ against $\Delta H = 3.45$), as expected for a lower-mass star in the same system. HD~287823 is therefore a wide binary, and the acquisition camera provides the first near-infrared contrast for its companion. The primary has an elevated \textit{Gaia} RUWE of $1.37$. An unresolved close companion would produce such a value, but so would a bright circumstellar disk, variable extinction, or accretion variability, all of which perturb the photocentre in young stars \citep{Fitton2022, Vioque2026}. The RUWE alone therefore does not establish an additional companion.}

\rev{For HD~290770, we detect a source at $6022 \pm 402$\,mas and a position angle of $344.3 \pm 4.0^\circ$, fainter than the primary by $\Delta H = 4.15 \pm 0.10$\,mag (Fig.~\ref{fig:acq_companions}, left). It coincides with the \textit{Gaia} DR3 star at $6.37''$ and position angle $343^\circ$, whose parallax of $1.79$\,mas is inconsistent with the $2.52$\,mas of the primary and whose proper motion differs from it. This source is a background star, not a companion, and we do not consider it further.}

\rev{The acquisition-camera images thus reveal no companion that was not already known from \textit{Gaia}. Their value here is the H-band contrast of the wide companion of HD~287823, which we use to estimate its mass in Sect.~\ref{sec:results_companions}.}

\subsection{Companion masses and detection limits}
\label{sec:results_companions}

\begin{figure*}
\centering
\includegraphics[width=\textwidth]{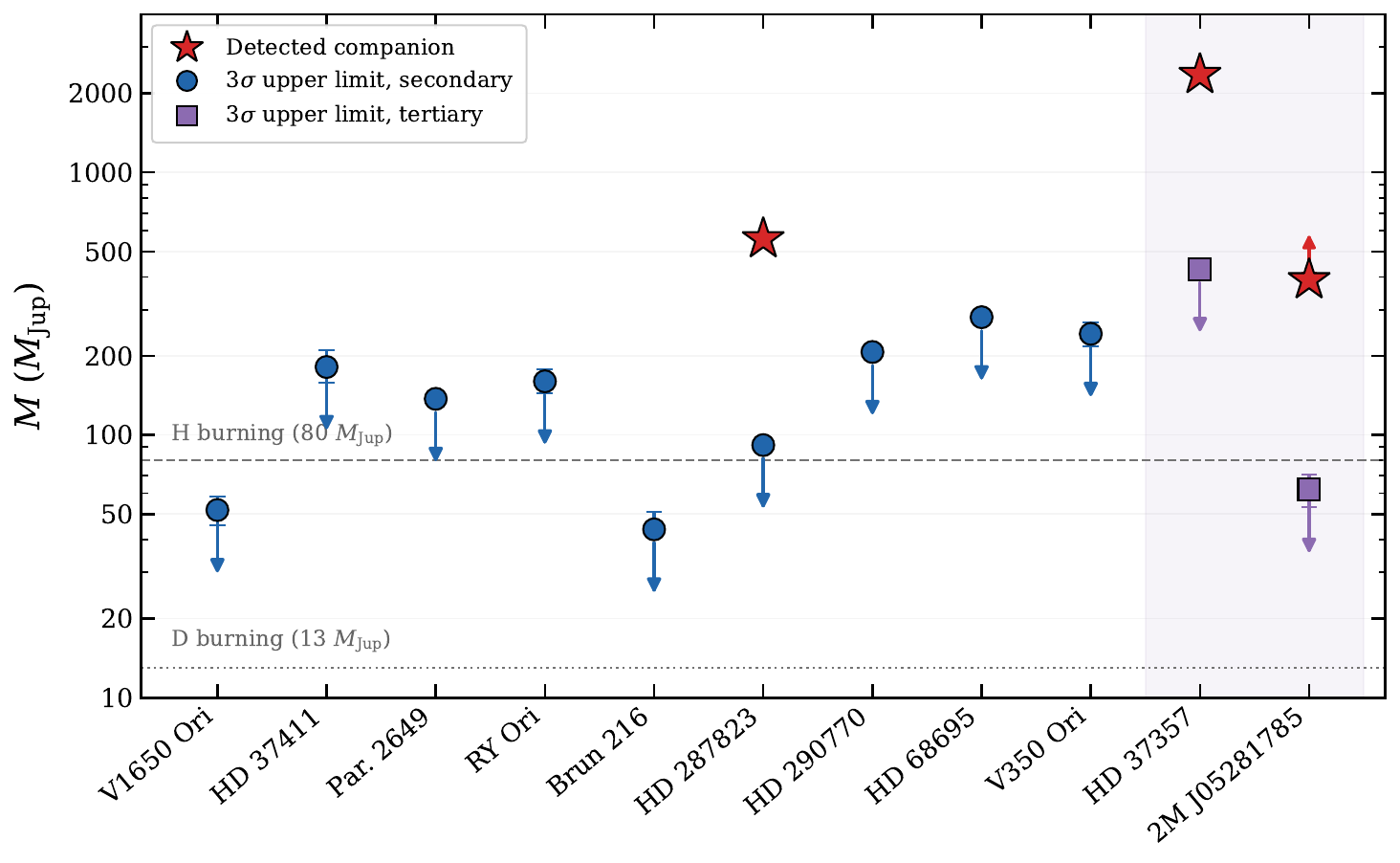}
\caption{Companion masses and $3\sigma$ upper limits for the 11 GRAVITY targets, on a logarithmic scale. \rev{Red stars mark the three detected companions: HD~37357~B and 2MASS~J05281785~B resolved interferometrically, HD~287823~B detected in the acquisition-camera images.} The upward arrow on 2MASS~J05281785~B indicates that fibre attenuation makes its mass a lower limit. Circles and squares with downward arrows give the upper limits on any further companion, applying to a secondary for the single stars and to a tertiary for the two interferometric binaries (shaded region); \rev{the three targets with detections} also carry such a limit. Each limit is evaluated at the isochronal age of its own host from \citet{Stapper2026}, and the error bars propagate the $1\sigma$ age uncertainty of that host. The dashed and dotted lines mark the hydrogen-burning limit ($80\,M_\mathrm{Jup}$) and the deuterium-burning limit ($13\,M_\mathrm{Jup}$). The weakest limits belong to HD~68695 and HD~37357, while the tightest reach $44$--$62\,M_\mathrm{Jup}$ for Brun~216, V1650~Ori, and 2MASS~J05281785.}
\label{fig:mass_limits}
\end{figure*}

\rev{We detect three companions in total: two resolved interferometrically (Sect.~\ref{sec:results_binaries}) and the wide companion of HD~287823 in the acquisition-camera images (Sect.~\ref{sec:results_acq}).} For every target we also computed $3\sigma$ contrast curves to constrain companions below the detection threshold of the geometric fits. Table~\ref{tab:mass_limits} and Fig.~\ref{fig:mass_limits} give the results.

An isochrone gives mass as a function of absolute magnitude at a given age, so we need both the companion's absolute magnitude and the age of the system. We first isolated the companion's share of the system flux. The 2MASS photometry is unresolved: at separations below $0.2''$ a single measurement contains the primary, its disk, and the companion together. Our interferometric model separates these components, since it fits a flux fraction to each, so we used the fitted fractions to split the 2MASS magnitude. For HD~37357 the companion carries $0.188$ of the K-band flux, giving $K_B = 9.18$\,mag; for 2MASS~J05281785 it carries $0.044$. \rev{For HD~287823~B the measurement is already a direct contrast against the primary in H band, so we used $H_B = H_\mathrm{2MASS} + \Delta H$.} We then corrected for distance and extinction, $M = m_B - \mathrm{DM} - A_\lambda$, where DM is the distance modulus and $A_\lambda$ the extinction in the relevant band, using the distances of Table~\ref{tab:stellar} and $A_K = 0.117\,A_V$, $A_H = 0.181\,A_V$ following \citet{Cardelli1989}. This assumes each companion lies behind the same column of dust as its primary; a more embedded companion would be more massive than we derive. Finally we read the mass off an isochrone at the age of the host star. The isochronal ages of \citet{Stapper2026} are available for all thirteen targets and span $1.5$ to $15.8$\,Myr, so we evaluated each isochrone at the age of its own host rather than adopting a single value, and propagated the $1\sigma$ age uncertainty of each host into the quoted mass.

We used the BHAC15 models \citep{Baraffe2015} throughout, except for the companion to HD~37357. That grid stops near $1.4\,M_\odot$, and at $M_K = 0.84$\,mag this companion is brighter than its brightest entry, so we used the PARSEC v2.0 isochrones instead \citep{Nguyen2022}, retrieved in the 2MASS system. Pre-main-sequence isochrones fold back on themselves at the bright end, so a single magnitude can correspond to more than one mass. We therefore located the fold explicitly on a fine age grid, $\Delta\log(t/\mathrm{yr}) = 0.01$, across the $1\sigma$ age range of the host. At the adopted age the relation is single-valued and gives $M_B = 2.25 \pm 0.05\,M_\odot$, but the fold crosses the companion's magnitude at $\log(t/\mathrm{yr}) \approx 6.44$, within the upper $1\sigma$ bound, above which solutions near $3.1$ and $3.3\,M_\odot$ also appear. We adopt the contracting-branch mass, $2.25 \pm 0.05\,M_\odot$, as it is the only solution present across the lower half of the age range. The alternative is not excluded: if the system is older than $\sim2.8$\,Myr, which its $1\sigma$ age range permits, the companion instead falls on the brighter branch near $3.1$ or $3.3\,M_\odot$. The mass is therefore better described as $2.25\,M_\odot$ or $\sim3\,M_\odot$ depending on the age, and the quoted uncertainty reflects only the first of these. We do not quote an isochronal mass for the primary, which falls inside the folded region.

\rev{All three detected companions are stellar rather than substellar. Two are M dwarfs: $0.533^{+0.024}_{-0.022}\,M_\odot$ for HD~287823~B and $>0.372 \pm 0.024\,M_\odot$ for 2MASS~J05281785~B.} The companion to HD~37357 is far more massive, $2.25 \pm 0.05\,M_\odot$ on the contracting branch or $\sim3.2\,M_\odot$ on the brighter one, and is the only one comparable to its primary. The 2MASS~J05281785 value is a lower limit, because its companion sits at $154$\,mas, a large fraction of the GRAVITY fibre field of view, where the transmission drops and the measured flux is suppressed.

The median $3\sigma$ contrast limits for the GRAVITY targets range from $\Delta K = 4.60$\,mag (HD~37357) to $6.67$\,mag (V1650~Ori). Evaluated at the age of each host, the corresponding upper limits on secondary companions range from $44\,M_\mathrm{Jup}$ (Brun~216) to $281\,M_\mathrm{Jup}$ (HD~68695); for the two interferometric binaries the limits apply to a tertiary component, at $62\,M_\mathrm{Jup}$ for 2MASS~J05281785 and $429\,M_\mathrm{Jup}$ for HD~37357. Eight of the eleven limits lie above the hydrogen-burning limit, so for most of the sample we exclude only stellar companions; only Brun~216, V1650~Ori, and 2MASS~J05281785 reach into the brown-dwarf regime. Both contrast and age set these values: the weakest limits belong to the targets with the smallest achievable $\Delta K$, and because pre-main-sequence objects fade as they contract, a fixed contrast corresponds to a higher mass in an older system. V350~Ori, the oldest target at $15.8$\,Myr, has a limit of $243\,M_\mathrm{Jup}$ despite a mid-range contrast. The tertiary search around HD~37357 is the least sensitive of all, because we fitted its four epochs with a single fixed companion position and the residual orbital motion raises the $\chi^{2}$ floor. Extinction matters for the most reddened targets: for Parenago~2649, with $A_V = 4.08$, the correction of $A_K = 0.48$\,mag shifts the limit by more than $30$\%. We find no additional companion in any target, and none of the limits reaches the planetary-mass regime ($<13\,M_\mathrm{Jup}$).

For the two CHARA targets the achievable contrast is limited to $\Delta K = 3.40$\,mag (HD~275877) and $3.52$\,mag (HIP~3401). At these levels the implied companion absolute magnitudes lie brighter than the ceiling of the BHAC15 grid, so a mass conversion is not meaningful and we report flux ratio limits instead: no companion exceeding $4.4$\% of the primary flux for HD~275877 within $0.4$--$11$\,au, and none exceeding $3.9$\% for HIP~3401 within $0.6$--$16$\,au. We show the individual detection limit maps at \url{https://doi.org/10.5281/zenodo.22284307}.

\begin{table*}
\caption{Detected companions and $3\sigma$ detection limits.}
\label{tab:mass_limits}
\centering
\begin{tabular}{lcccccl}
\hline\hline
Target & $d$ (pc) & Age (Myr) & $\Delta m$ (mag) & Mass & Sep. (au) & Notes \\
\hline
\multicolumn{7}{l}{\textit{Detected companions}} \\
HD 37357        & 465.1 & 2.70  & $1.02$ ($K$)         & $2.25 \pm 0.05$ or $\sim3.2\,M_\odot$$^{c}$ & 26.2 & interferometric; PARSEC v2.0 \\
2MASS J05281785 & 268.3 & 6.79  & $\lesssim3.24$ ($K$) & $>0.372 \pm 0.024\,M_\odot$     & 41.3 & interferometric; fibre-attenuated \\
HD 287823       & 343.3 & 10.21 & $3.45$ ($H$)         & $0.533^{+0.024}_{-0.022}\,M_\odot$ & \rev{808} & \rev{acquisition camera; \textit{Gaia} bound} \\
\hline
\multicolumn{7}{l}{\textit{$3\sigma$ upper limits} ($M_\mathrm{Jup}$)} \\
V1650 Ori       & 352.8 &  5.86 & 6.67 & $<51.8 \pm 6.4$          & 1.9--468 & Secondary \\
HD 37411        & 347.7 &  7.93 & 5.85 & $<181.5^{+29.3}_{-23.6}$ & 1.7--426 & Secondary \\
Parenago 2649   & 393.1 &  5.66 & 6.25 & $<137.3 \pm 1.7$         & 2.4--609 & Secondary \\
RY Ori          & 346.8 &  9.18 & 5.59 & $<160.1^{+17.3}_{-16.2}$ & 1.8--459 & Secondary \\
Brun 216        & 383.5 &  4.59 & 6.35 & $<43.7^{+7.4}_{-1.9}$    & 2.0--498 & Secondary \\
HD 287823       & 343.3 & 10.21 & 6.54 & $<91.5^{+6.2}_{-5.3}$    & 1.9--472 & Secondary$^{b}$ \\
HD 290770       & 394.1 &  3.69 & 5.90 & $<207.1 \pm 9.3$         & 2.1--522 & Secondary \\
HD 68695        & 375.0 &  7.93 & 4.96 & $<280.9^{+7.8}_{-8.4}$   & 2.0--497 & Secondary \\
V350 Ori        & 391.6 & 15.81 & 5.50 & $<242.8^{+26.1}_{-25.5}$ & 2.1--519 & Secondary \\
HD 37357        & 465.1 &  2.70 & 4.60 & $<428.9^{+29.4}_{-29.1}$ & 2.5--616 & Tertiary \\
2MASS J05281785 & 268.3 &  6.79 & 5.73 & $<61.9 \pm 8.6$          & 1.2--302 & Tertiary \\
\hline
HD 275877$^{a}$ & 419.5 & 1.23  & 3.40 & $<4.4$\% flux ratio & 0.4--11 & Secondary \\
HIP 3401$^{a}$  & 552.2 & 1.46  & 3.52 & $<3.9$\% flux ratio & 0.6--16 & Secondary \\
\hline
\end{tabular}
\tablefoot{$\Delta m$: measured contrast for the detections, median $3\sigma$ contrast limit for the non-detections; the band is given in parentheses for the detections and is $K$ throughout for the limits. Ages are the isochronal ages from \citet{Stapper2026} listed in Table~\ref{tab:stellar}, and each mass is evaluated at the age of its own host rather than over an assumed range. Quoted uncertainties propagate the $1\sigma$ age uncertainty of the host. Masses come from the BHAC15 isochrones \citep{Baraffe2015}, except for the companion to HD~37357, which is brighter than that grid's upper end and for which we used the PARSEC v2.0 isochrones \citep{Nguyen2022}. Dereddening follows \citet{Cardelli1989} with $A_K = 0.117\,A_V$ and $A_H = 0.181\,A_V$. The 2MASS~J05281785 companion lies at a large fraction of the fibre field of view, so its contrast is an upper limit and its mass a lower limit. For HD~37357 and 2MASS~J05281785 the tabulated limit applies to a tertiary companion, since the known secondary is already included in the reference model. Separations use the distances in Table~\ref{tab:stellar}. The outer limit of the search range is set by the bandwidth-smearing field of view, $\sim R\lambda/(2B_\mathrm{max})$, which is considerably smaller for the CHARA targets owing to their lower spectral resolution and longer baselines.
\tablefoottext{a}{For the two CHARA targets the achievable contrast places any companion at an absolute magnitude brighter than the ceiling of the BHAC15 grid, so we report flux ratio limits instead of masses.}
\tablefoottext{b}{\rev{HD~287823 appears twice in this table. Its wide companion lies well outside the interferometric field of view, so the tabulated limit constrains any additional companion interior to it.}}
\tablefoottext{c}{The PARSEC isochrone is multi-valued within the $1\sigma$ age range of the host. Both branches are permitted; see Sect.~\ref{sec:results_companions}.}}
\end{table*}

\subsection{\texorpdfstring{Br$\gamma$}{Brg} line emission}
\label{sec:results_brg}
\rev{Before modelling the interferometric signal, we inspected the extracted K-band flux spectra of all eleven GRAVITY targets at the Br$\gamma$ wavelength (Appendix~\ref{app:brg}). Br$\gamma$ is the only line we detect: we found no other feature, including He~I at $2.059\,\mu$m, the Na~I doublet at $2.206\,\mu$m and the CO bandheads beyond $2.29\,\mu$m, rising above the systematic uncertainty of the continuum normalisation. \revb{The correction then proceeds in two steps, following \citet{Gravity2024}. First, dividing each science spectrum by the calibrator spectrum of the same beam removes the instrumental feature described in Sect.~\ref{sec:brg_modeling}, but imprints on the result the photospheric Br$\gamma$ absorption of the calibrator itself, a K0 to K2 giant in every case; we remove it by multiplying by a PHOENIX template at the calibrator's $T_\mathrm{eff}$ and $\log g$, convolved to $R = 500$. Second, we correct for the photospheric Br$\gamma$ absorption of the target, which for an A or late-B star is comparable in strength to the circumstellar emission we are looking for \citep{Gray1998, Gravity2024}: we divide by a PHOENIX template at the stellar $T_\mathrm{eff}$, convolved to $R = 500$ and diluted by the stellar flux fraction of Table~\ref{tab:pmoired_fluxes}, so that only the photospheric share of the continuum carries the absorption. In practice both steps are applied as a single division by the ratio of the diluted target template to the calibrator template.} Seven targets show no net emission after this correction (2MASS~J05281785, Brun~216, HD~37411, HD~68695, HD~287823, Parenago~2649, and RY~Ori). Four show Br$\gamma$ in emission in every beam and every epoch: HD~290770 (equivalent width $-13.0 \pm 0.5$\,\AA), HD~37357 ($-6.7 \pm 0.5$\,\AA), V350~Ori ($-7.1 \pm 0.7$\,\AA) and V1650~Ori ($-6.2 \pm 0.8$\,\AA). The uncertainties combine the scatter between beams and epochs with the systematic effect of the photospheric template, estimated by varying $T_\mathrm{eff}$ by $\pm250$\,K and the stellar flux fraction by $\pm0.05$; the latter dominates. The detections are significant at $25\sigma$, $13\sigma$, $10\sigma$ and $7.5\sigma$ respectively, so even the two weaker lines are secure. All four profiles are symmetric to within the noise and confined to the central resolution element, so we do not resolve their kinematics; in particular, we do not detect any blueshifted absorption that would indicate a wind.}

\rev{We then searched for a spatially resolved Br$\gamma$ signal in the interferometric observables. Only two of the eleven targets show a significant departure of the squared visibilities from the continuum model across the line: HD~290770 and HD~37357, the two with the strongest emission. The other two emission-line targets, V350~Ori and V1650~Ori, and the seven without net emission show no measurable change in the visibilities across the line.}

In HD~290770, the Br$\gamma$ emission is marginally resolved, with a FWHM of $0.83^{+0.19}_{-0.58}$\,mas ($0.33^{+0.07}_{-0.23}$\,au), roughly eight times more compact than the dust continuum disk (FWHM $= 6.95$\,mas $= 2.74$\,au). The large asymmetric uncertainty, whose lower bound approaches zero, reflects that the emission is only marginally resolved. The line amplitude is $0.207 \pm 0.022$ relative to the continuum. The line is spectrally unresolved at our resolution, so we do not report a velocity width.

In HD~37357, the Br$\gamma$ emission is resolved, with a FWHM of $1.21^{+0.17}_{-0.19}$\,mas ($0.56$\,au), about half the size of the dust continuum disk (FWHM $= 2.61 \pm 0.11$\,mas $= 1.22$\,au), with a line amplitude of $0.544^{+0.032}_{-0.044}$. As for HD~290770, the line is spectrally unresolved. Since HD~37357 is a resolved binary (Sect.~\ref{sec:results_geometric}), we tested whether the Br$\gamma$ emission arises from the primary or the secondary by placing the line component on each in turn. Placing the line on the primary gives $\chi^{2}_\mathrm{red} = 21.13$ against $22.76$ for the secondary, and the secondary model returns an unphysical negative line amplitude. Allowing the line photocentre to vary freely places it at $0.06 \pm 0.54$\,mas in right ascension and $0.01 \pm 0.66$\,mas in declination relative to the primary, consistent with the primary position and inconsistent with the companion at $56$\,mas. We therefore associate the Br$\gamma$ emission with the primary.

Table~\ref{tab:brg_params} summarises the Br$\gamma$ parameters. In both targets, the line-emitting region is significantly more compact than the dust continuum; we show the spectra and the interferometric fits in Appendix~\ref{app:brg}. Expressed as half-flux radii for comparison with Table~\ref{tab:stellar}, the emission lies at $0.16$\,au for HD~290770 and $0.28$\,au for HD~37357. Propagating the uncertainties on both the measured size and the sublimation radius, HD~290770 lies inside $R_\mathrm{sub}$ at $R_\mathrm{Br\gamma}/R_\mathrm{sub} = 0.64$, with the ratio below unity in $99$\% of Monte Carlo realisations. For HD~37357 the ratio is $0.89$ with a $68$\% interval of $0.72$ to $1.09$, so the gas is consistent with lying at or just inside the sublimation radius but is not significantly interior to it; the large distance uncertainty for this target dominates. We discuss this in Sect.~\ref{sec:disc_brg}. The non-detection in the other nine targets does not mean Br$\gamma$ is absent, \rev{since the photospheric line is present in all their spectra and two of them show circumstellar emission}. It means that the line contribution does not alter the measured phases and amplitudes of the interferometric observables beyond their uncertainties. This can arise from insufficient line-to-continuum contrast, from insufficient angular resolution, or from a Br$\gamma$ emitting region whose spatial distribution produces observables close to those of the continuum at the spatial frequencies we sample.

\begin{table}
\caption{Br$\gamma$ line parameters.}
\label{tab:brg_params}
\centering
\begin{tabular}{lcc}
\hline\hline
Parameter & HD~290770 & HD~37357 \\
\hline
\rev{Spectral profile} & \rev{Emission} & \rev{Emission} \\
\rev{Equivalent width (\AA)} & \rev{$-13.0 \pm 0.5$} & \rev{$-6.7 \pm 0.5$} \\
Line amplitude & $0.21 \pm 0.02$ & $0.54^{+0.03}_{-0.04}$ \\
Spatial FWHM (mas) & $0.83^{+0.19}_{-0.58}$ & $1.21^{+0.17}_{-0.19}$ \\
Spatial FWHM (au) & $0.33^{+0.07}_{-0.23}$ & $0.56 \pm 0.09$ \\
Half-flux radius (au) & $0.16^{+0.04}_{-0.11}$ & $0.28 \pm 0.05$ \\
$R_\mathrm{sub}$ (au) & 0.25 & 0.32 \\
$R_\mathrm{Br\gamma}/R_\mathrm{sub}$ & $0.64^{+0.16}_{-0.44}$ & $0.89^{+0.20}_{-0.17}$ \\
Continuum FWHM (au) & 2.74 & 1.22 \\
Br$\gamma$/continuum size ratio & 0.12 & 0.46 \\
Br$\gamma$ location & Primary & Primary \\
\hline
\end{tabular}
\tablefoot{Line amplitude is relative to the continuum flux at line centre. The half-flux radius is FWHM$/2$, matching the convention used for the continuum sizes in Table~\ref{tab:pmoired_results}, and is the quantity to compare with the dust sublimation radius $R_\mathrm{sub}$ from Table~\ref{tab:stellar}. The ratio $R_\mathrm{Br\gamma}/R_\mathrm{sub}$ propagates the uncertainties on the measured size, the distance and the stellar luminosity by Monte Carlo; it lies below unity in $99$\% of realisations for HD~290770 and $71$\% for HD~37357, so only the former is significantly interior to the sublimation radius. The line is spectrally unresolved at the GRAVITY medium resolution ($R \approx 500$, channel spacing $2.198$\,nm), so no velocity width is reported. Both targets show Br$\gamma$ emission more compact than the dust continuum disk. \rev{Equivalent widths are measured on the spectra corrected for the calibrator and target photospheres (Sect.~\ref{sec:results_brg}); negative values denote emission, and the uncertainties include the photospheric-template systematics. V350~Ori and V1650~Ori also show Br$\gamma$ emission ($-7.1 \pm 0.7$ and $-6.2 \pm 0.8$\,\AA) but no resolved interferometric signal, and are not listed.}}
\end{table}

\subsection{V1650 Ori: an interferometric detection of \rev{inner-disk variability in a dipper}}
\label{sec:v1650ori}

\citet{Kasagi2022} identified V1650~Ori (TIC~34397579) as a dipper star from TESS photometry. They attributed the dimming to a dusty disk wind. We observed the target at four epochs over 98 days and find a large change in the K-band flux fractions at the third epoch\rev{, which contemporaneous photometry shows to be a brightening of the inner disk rather than an occultation of the star}.

We fitted each epoch separately. We fixed the disk geometry to the combined least-squares best-fit values (FWHM $= 2.808$\,mas, $i = 36.7^\circ$, PA $= -80.1^\circ$, SPX $= 3.78$; these differ slightly from the bootstrap medians quoted in Table~\ref{tab:pmoired_results}) and left only the disk and halo flux fractions free. The two MED epochs and the two SMALL epochs sample different spatial frequencies, so we compared epochs only within each configuration pair, over the range of spatial frequencies common to both. We normalised the flux fractions inside each of 200 bootstrap realisations, which carries the correlation between the disk and halo components into the uncertainties. Appendix~\ref{app:dipper} gives the per-epoch parameters.

The three quiescent epochs agree closely, with the stellar fraction near $0.89$ and the disk fraction near $0.09$ in each. The third epoch (2025 November 22, $+36$ days) departs from them: the disk fraction rises by a factor of $2.8$ to $0.239^{+0.020}_{-0.023}$ and the stellar fraction falls by $15$\% to $0.751^{+0.022}_{-0.020}$. We measure this change at $6.5\sigma$ against the other SMALL epoch, which uses the same telescope configuration. By 2026 January 23 ($+98$ days) the system has returned to its earlier values. Table~\ref{tab:v1650ori_epochs} gives the per-epoch values.

We checked three effects that could produce the same signal. First, the two SMALL epochs cover slightly different baseline lengths; we refitted them over the common range of spatial frequencies and the change remained. Second, we examined the observing conditions on both nights and found them comparable and excellent, so a difference in data quality cannot explain the higher disk fraction. Third, both epochs used the same calibrator star, so the change does not come from the calibration.

We also tested whether the data at the \rev{third} epoch can be described by the quiescent flux fractions. Refitting that epoch with $f_\mathrm{disk}$ fixed to its quiescent value raises the reduced $\chi^{2}$ from $2.36$ to $2.94$, and the residuals develop a clear trend with baseline length, running from $+2.6\sigma$ at $5$\,M$\lambda$ to $-2.0\sigma$ at $14$\,M$\lambda$. When we free $f_\mathrm{disk}$, the residuals flatten to within $1\sigma$ over almost the whole range. The data therefore require the flux change.

Because the flux fractions are normalised, the data constrain the disk-to-star flux ratio rather than either flux separately. \rev{On their own they} describe the event as a change in the normalised disk-to-star flux ratio, without asserting that the stellar flux fell or the disk brightened. We note two limits of the fit. The halo fraction is small and it moves between epochs, from $0.010$ to $0.030$, so we do not treat it as a stable component. The reduced $\chi^{2}$ stays near $2.3$ at every epoch, which tells us that our Gaussian disk with a halo is a simple description of the source rather than a complete one.

\rev{Two independent measurements break this ambiguity. First, the GRAVITY flux data provide relative K-band photometry: both Small-configuration epochs were calibrated against the same star, HD~31191, and the ratio of the science to calibrator spectra, averaged over the four telescopes and the continuum channels, gives the K-band magnitude of V1650~Ori relative to the calibrator at each epoch. At the third epoch V1650~Ori is $0.16 \pm 0.07$\,mag brighter than at the fourth. The two Medium-configuration epochs, taken on consecutive quiescent nights with the same calibrator, differ by $0.22$\,mag, so fibre-injection differences set a systematic floor of about $0.2$\,mag on this comparison; the sign of the change is nevertheless the one expected if the disk brightened with the star unchanged ($+0.19$\,mag for the measured change in $f_\mathrm{disk}$), and opposite to that expected if the star had dimmed behind a constant disk ($-0.15$\,mag). Second, ASAS-SN $g$-band photometry \citep{Shappee2014, Kochanek2017} covers all four epochs. At the third epoch the star sits at its quiescent level, $g = 10.76 \pm 0.04$ against a median of $10.80$ over the campaign, with no dimming within three days of the observation; the optical dips that mark this object as a dipper, of $0.3$ to $1.1$\,mag, occur on other dates during the same season. The optical photosphere was therefore unobscured when the K-band disk fraction rose. The event we detect is a brightening of the inner disk by a factor of $2.8$ in the K band, not an occultation of the star, and it is distinct from the optical dips.}

The event lasts less than 62 days, the gap between the \rev{brightening} epoch and the following one. This is shorter than the Keplerian period at the inner rim: for the stellar mass of $1.85\,M_{\odot}$ \citep{Stapper2026}, the period at $R_\mathrm{in} = 0.51$\,au is $P_\mathrm{Kep} \approx 98$ days. \rev{A brightening of the rim that lasts a fraction of one orbit is consistent with a local change in the rim, for instance a transient increase in its height or temperature driven by a change in the accretion rate, or an azimuthal structure rotating into view. Photometric light curves measure the total flux change but do not tell us where it happens. Our observations place this variability in the inner disk, at the scale of the dust rim, and show that the inner disk of a dipper can vary in brightness independently of the optical dips.}

\section{Discussion}
\label{sec:discussion}

Our survey resolves thirteen inner disks that had not been spatially resolved before, and the picture that emerges is not uniform. Five targets (V1650~Ori, HD~37411, Parenago~2649, RY~Ori, HD~290770) are well described by a centro-symmetric star, Gaussian disk and halo model, with $R_\mathrm{in}$ values of $0.46$--$1.63$\,au, halo fractions of $1$--$8$\% and spectral indices broadly consistent with the population characterised by \citet{Lazareff2017} and \citet{Perraut2019}. Two are candidates for inner-disk clearing (HD~287823, Brun~216), two are close binaries resolved interferometrically (HD~37357, 2MASS~J05281785), \rev{one has a bound wide companion recovered in the acquisition-camera images (HD~287823),} two show disk centroid offsets from the stellar position (HD~68695, V350~Ori), one is a dipper \rev{whose inner disk brightened between our epochs} (V1650~Ori), and one is disk-dominated with a flat near-infrared slope (HIP~3401). The morphological information available for each target is not uniform, since the baseline coverage varies from a single Medium configuration to four epochs spanning both configurations. A single configuration constrains a characteristic size but says little about inclination, position angle or departures from centro-symmetry. The configurations were in any case chosen to measure characteristic emission sizes rather than to resolve structure at the inner rim, so the groupings above reflect what each dataset can support as much as what each target is.
\label{sec:disc_classification}

The single feature that unites most of them is that the measured emission regions are larger than dust sublimation predicts. We therefore organise this discussion around that result. Section~\ref{sec:size_luminosity} places our targets on the size-luminosity plane and quantifies the offset. Section~\ref{sec:disc_large_sizes} asks what produces it. Section~\ref{sec:disc_accretion} examines how the sizes relate to accretion and to the Br$\gamma$ emission we resolve in two targets, Sect.~\ref{sec:disc_multiplicity} asks whether companions account for any of the morphologies we measure, and Sects.~\ref{sec:disc_dipper} to \ref{sec:disc_hip3401} treat the three individual targets that stand apart from the rest.

\subsection{Inner disk sizes and the size-luminosity relation}
\label{sec:size_luminosity}
\begin{figure*}
\centering
\includegraphics[width=\textwidth]{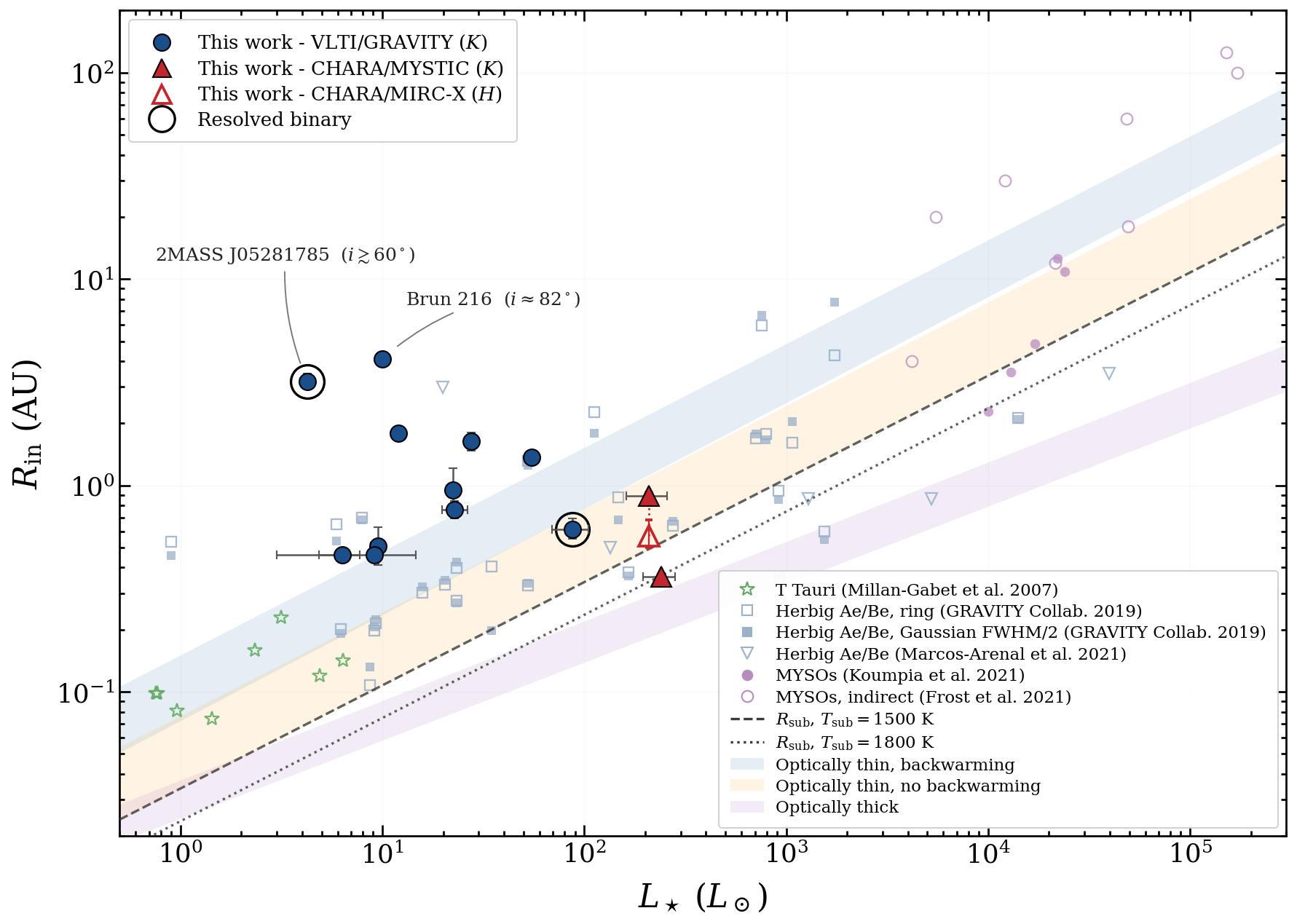}
\caption{Inner disk radius against stellar luminosity, for K-band measurements across the young stellar mass range. Our 13 targets are shown as filled symbols with error bars: blue circles for VLTI/GRAVITY and red triangles for CHARA/MYSTIC. Large open rings mark the two targets resolved as close binaries. The open red triangle is the H-band size of HD~275877, joined to its K-band size by a dotted line to show the chromatic size effect; it is the only H-band point in the figure. Background samples are T~Tauri stars \citep[green stars;][]{Millan-Gabet2007, Pinte2008}, Herbig stars from \citet{Perraut2019} \rev{(open squares: ring half-flux radii from their Table~3; filled squares: Gaussian half-light radii, FWHM$/2$, from their Table~C.1, the same convention as ours)} and \citet[open triangles]{MarcosArenal2021}, and massive young stellar objects measured directly \citep[filled circles;][]{Koumpia2021} and inferred from spectral energy distribution and mid-infrared modelling \citep[open circles;][]{Frost2021}. The dashed and dotted lines give the dust sublimation radius for $T_\mathrm{sub} = 1500$ and $1800$\,K following \citet{Monnier2002}. The three shaded bands give the predicted rim location for optically thin dust with backwarming \rev{(blue)}, optically thin dust without backwarming \rev{(orange)}, and an optically thick rim \rev{(purple)}, each spanning $T_\mathrm{sub} = 1000$--$1500$\,K; the comparison samples and the model bands are taken from the compilation of \citet{Koumpia2021}. \rev{Ten of our thirteen targets lie above the backwarming band, the outermost of the three predictions,} \rev{while HIP~3401 lies between the optically thin and optically thick predictions, close to the sublimation radius for $T_\mathrm{sub} = 1500$--$1800$\,K.} The two labelled outliers at low luminosity are \rev{highly inclined} systems, where projection inflates the fitted Gaussian. We define $R_\mathrm{in}$ as FWHM$/2$ of the Gaussian disk component\rev{, and as the half-light radius of the ring for Brun~216}.}
\label{fig:size_luminosity}
\end{figure*}

Figure~\ref{fig:size_luminosity} places our 13 targets on the size-luminosity plane, together with the K-band measurements available across the young stellar mass range: T~Tauri stars \citep{Millan-Gabet2007, Pinte2008}, Herbig stars from the GRAVITY Collaboration survey \citep[27 targets;][]{Perraut2019} and from \citet{MarcosArenal2021}, and massive young stellar objects measured directly \citep{Koumpia2021} and inferred from spectral energy distribution and mid-infrared modelling \citep{Frost2021}. We follow the compilation of \citet{Koumpia2021}, and restrict the comparison samples to K-band sizes so that all background points trace the same emission. The H-band PIONIER sample of \citet{Lazareff2017} is therefore not shown, since comparing sizes measured in different bands introduces a systematic we cannot reliably correct for. The only H-band point in the figure is our own CHARA/MIRC-X measurement of HD~275877, plotted as an open symbol and joined to its K-band value. Our sample spans $1.7$ decades in luminosity ($L \approx 4$--$240\,L_{\odot}$) and one decade in radius ($R_\mathrm{in} \approx 0.36$--\rev{$4.1$}\,au).

We also plot three theoretical predictions for the location of the dust rim, taken from \citet{Koumpia2021}, each spanning sublimation temperatures of $1000$ to $1500$\,K. They correspond to an optically thick rim, to optically thin dust without backwarming, which is the case the classical $R_\mathrm{sub} \propto L^{1/2}$ scaling describes, and to optically thin dust with backwarming. Together they bracket the range that grain physics alone can produce, from the most shielded configuration to the most exposed.

\rev{Most of our targets fall outside the range bracketed by these three rim predictions.} \rev{Ten of the thirteen lie above the backwarming band, the outermost of the three predictions, although three of them (V350~Ori, HD~37411 and V1650~Ori) sit within $10$\% of its upper edge; the three below it are HD~37357, HD~275877 and HIP~3401.} The offsets are large: the ratio $R_\mathrm{in}/R_\mathrm{sub}$ spans $0.7$ to $45$ with a median of $5.4$, against the median of $2.0$ that \citet{Lazareff2017} report for their sample. Part of this follows from the measurement convention. The geometric size we quote is FWHM$/2$ of a Gaussian, which traces the half-light radius of the whole near-infrared emission region rather than the position of the inner edge. A Gaussian has broad wings, so emission beyond the rim is absorbed into a wider profile rather than appearing as a separate component. The convention alone does not create an offset, since a Gaussian fitted to a bare ring returns a half-width slightly smaller than the ring radius. It is instead the channel through which any extended emission inflates the quoted size. A second convention issue affects the comparison with earlier surveys: \citet{Lazareff2017} and \citet{Perraut2019} fit ring models and quote ring radii, whereas we quote the half-flux radius of a Gaussian. These are not the same quantity for the same source, so part of the offset in Fig.~\ref{fig:size_luminosity} could in principle be definitional rather than physical. \rev{\citet{Perraut2019} also list Gaussian fits for their sample (their Table~C.1), which allows a like-for-like comparison. Converting their FWHM values to half-light radii with their Gaia distances, and computing $R_\mathrm{sub}$ from their luminosities with the same prescription as in Table~\ref{tab:stellar}, gives a median $R_\mathrm{hl}/R_\mathrm{sub}$ of $2.0$ for their 27 targets, and $2.3$ for the 11 with $\log(L/L_\odot) < 1.5$. Our median of $5.4$ is therefore not a product of the Gaussian convention: at matched luminosity and matched model, our targets are larger by a factor of about $2.5$.} Below $\sim30\,L_{\odot}$, where our sample is concentrated, we measure emission regions of $0.5$--$3$\,au where sublimation predicts $0.1$--$0.2$\,au.

One caveat applies to the two resolved binaries. The luminosities of \citet{Stapper2026} come from unresolved photometry, so for HD~37357 and 2MASS~J05281785 they include the companion. Decomposing the light using the measured K-band flux ratios would lower the primary luminosity of HD~37357 by at most $0.14$\,dex and raise its $R_\mathrm{in}/R_\mathrm{sub}$ from $1.9$ to about $2.3$; for 2MASS~J05281785 the change is negligible. Neither shifts a target between the regimes discussed below.

Within our own sample the radii do not increase with luminosity. The two largest emission regions belong to the two least luminous targets, and the most compact belongs to the most luminous. Our sample alone therefore does not reproduce the $L^{1/2}$ scaling. We do not read this as evidence against the relation: our luminosity range is narrow, our sample is small, and \rev{it was selected by luminosity and distance, not by apparent brightness, so it need not resemble the earlier samples in its inner-disk properties}. \citet{MarcosArenal2021} also note that both axes of this diagram carry a distance dependence, since $L_\star$ scales as $d^2$ and $R_\mathrm{in}$ as $d$, and that this cannot be statistically excluded as a contributor to the correlation in samples spanning a wide range of distances. Our targets span $268$ to $552$\,pc, a factor of two, so this effect is limited within our own sample. Across the full range spanned by Fig.~\ref{fig:size_luminosity}, from T~Tauri stars to MYSOs, the sequence follows the expected scaling over five decades in luminosity, and our targets sit systematically above it.

\subsection{What produces the large characteristic sizes?}
\label{sec:disc_large_sizes}
Several effects can place the measured half-light radius well outside the sublimation radius, and they divide into \rev{three} kinds. In the first, the rim sits where theory predicts and the interferometric size is inflated by flux from elsewhere. In the second, the emission is genuinely extended because the rim is not a sharp wall. \rev{In the third, the dust rim itself lies beyond the sublimation radius, because the inner disk has been cleared by a companion, a planet, or photoevaporation; \citet{Hofmann2022} found this for FS~CMa, where the K-band ring sits well outside the sublimation radius and the gap is filled with gas.}

Scattered light belongs to the first kind, and its importance depends on stellar temperature. \citet{Pinte2008} showed with radiative transfer models that neglecting it overestimates the inferred inner radius by a factor of two to three for T~Tauri stars, while leaving Herbig sizes largely unaffected. The effect scales with temperature rather than with classification, since the scattered component matters most when the thermal rim emission is faint. \citet{Anthonioz2015} confirmed the prediction observationally with VLTI/PIONIER, detecting a rapid drop-off in visibility at short baselines in most of their resolved T~Tauri disks and showing it to be compatible with scattered light. Once they modelled both thermal emission and scattering, their inner radii agreed with the expected sublimation radii. Four of our targets have $T_\mathrm{eff}$ between $5770$ and $6250$\,K, in the regime where this correction applies, and two of them, \rev{2MASS~J05281785 and Brun~216,} show the largest offsets in our sample.

\rev{An over-resolved halo acts differently. A Gaussian fitted without a halo must absorb any extended scattered light into its own wings, and so overestimates the rim size. A Gaussian plus halo model can in principle separate the two, because the halo is set by the visibility drop at the shortest baselines and the Gaussian by the curvature at longer ones. The separation only works, however, if the shortest baselines are short enough to see the halo as a distinct drop: for our sample this means $B \lesssim 20$\,m, which only the Small AT configuration provides. Without that leverage the two parameters trade off against each other. The bootstrap distributions make this explicit: the disk FWHM and halo fraction anticorrelate at a median of $-75$\% across the sample, so a target fitted with a fainter halo would return a correspondingly larger size. Our models require a halo for most targets (Table~\ref{tab:pmoired_fluxes}), and the bootstraps bear out the role of the short baselines: the four halo targets with Small-configuration data have a median FWHM--halo correlation of $-0.64$, against $-0.81$ for the four observed on the Medium configuration alone, and the two strongest degeneracies in the sample (HD~290770 at $-0.88$ and HD~68695 at $-0.91$) are both Medium-only targets.}

\revb{The comparison with the photospheric flux fraction in Sect.~\ref{sec:results_geometric} bears on all of these, but it does not decide among them. For eight of the nine single GRAVITY targets, a model in which the unresolved flux is the photosphere alone does not reproduce the visibilities at our longest baselines, and the mismatch amounts to $19$\% to $62$\% of the K-band flux. As discussed there, at least four effects can produce this signature, and the present data do not separate them. If the excess is real, the two most natural sources are the inner rim itself, hot enough and small enough to remain unresolved at $\sim 100$\,m baselines ($\lesssim 1$\,mas or $\lesssim 0.4$\,au, the scale of the sublimation radii of $0.09$--$0.25$\,au in Table~\ref{tab:stellar}), and emission from inside the rim, by gas \citep{Tannirkulam2008} or by very refractory grains \citep{Benisty2010}, both invoked for HD~163296 to explain K-band visibilities that remain high at long baselines. In that case the half-light radius of the Gaussian component would measure the extended part of the emission rather than the rim, which would also explain why our sizes exceed the sublimation predictions by a larger factor than the fits of \citet{Lazareff2017} and \citet{Perraut2019}, who constrained the circumstellar fraction with a prior from the photometric SED and so attributed any compact flux to a small, bright disk. The same signature, however, follows from a systematic overestimate of $V^2$, from calibrator diameters or seeing-dependent coherence loss on the ATs; from an error in $f_\mathrm{SED}$, which depends on the adopted luminosity, extinction, and distance; or from the shape of the geometric model itself, since a ring or a model with a separate inner component partitions the flux between the unresolved and resolved parts differently from a Gaussian, and the fitted $f_\star$ changes accordingly. RY~Ori, where the photospheric fraction is compatible with the data, argues against a bias common to the whole sample, but does not exclude the other explanations. We therefore treat the mismatch as a limitation of the present model and baseline coverage rather than as evidence for a compact component, and note that the fitted sizes of the targets not fully resolved at our longest baseline carry a model-dependent systematic. Longer baselines, which separate the stellar and circumstellar flux directly, are the way to settle it (Sect.~\ref{sec:obs}).}

The rim geometry belongs to the second kind. A puffed-up inner rim \citep{Dullemond2001} is not a sharp vertical wall. \citet{Isella2005} showed that the strong vertical density gradient in the disk, combined with the dependence of grain evaporation temperature on gas density, makes the bright side of the rim curved rather than vertical. \citet{Tannirkulam2007} reached the same geometry by a different route, finding that grain growth and settling curve the evaporation front from a cylindrical radius of about $0.5$\,au at the midplane to $1.2$\,au in the upper layers for an A0 star. In either case the emission arises over a range of radii rather than at a single edge, and a half-light radius measured from such a structure sits well outside its inner boundary. These effects act in the same direction and are not mutually exclusive, but none is individually large enough to produce a factor of five.

Inclination explains the two most extreme cases. 2MASS~J05281785 ($R_\mathrm{in} = 3.19$\,au at $L = 4.3\,L_{\odot}$, ratio $45$) and Brun~216 (\rev{$4.07$\,au} at $10.0\,L_{\odot}$, ratio \rev{$38$}) are both \rev{highly inclined ($i \gtrsim 60^\circ$ and $82^\circ$)}. For such systems the projected extent along the major axis dominates the fitted Gaussian and inflates it beyond the intrinsic emission scale. Both are also among the four coolest targets, so scattered light and projection compound in these two objects. Removing the two \rev{highly inclined} systems leaves a median \rev{$R_\mathrm{in}/R_\mathrm{sub}$} of $4.9$, so projection does not account for the general offset, which persists among the face-on and moderately inclined targets.

Two targets are candidates for genuine inner clearing. Brun~216 is the clearer case: it is resolved as a \rev{highly inclined} ring ($i = 82.4^\circ$) with a well-defined inner cavity of \rev{at least} $2.98$\,au \rev{(ring radius $4.0$\,au; Sect.~\ref{sec:results_geometric})}, far larger than its expected sublimation radius of $\approx 0.11$\,au, so the cavity is measured rather than inferred. HD~287823 (ratio $15$) is only moderately inclined and cannot be explained by projection. It is the only system in the sample where the disk flux exceeds the stellar flux in the K-band ($f_\mathrm{disk} = 0.48$), it has the steepest fitted spectral index in the sample (SPX $= 10.9$, though conditional on the stellar flux we fix from the $J-K$ photometry; Sect.~\ref{sec:results_geometric}), and it has a large $R_\mathrm{in}$ of $1.79$\,au at a near face-on inclination of $26.5^\circ$. This combination is consistent with a transition disk in which the K-band emission arises mainly from the inner wall of the outer disk rather than from a compact inner rim, although our interferometry does not resolve a cavity directly. \rev{Both targets could be cleared by planet formation or photoevaporation. HD~287823 also has a bound companion at $\sim 800$\,au (Sect.~\ref{sec:results_acq}), but at that separation its truncation radius lies at hundreds of au, far outside the region probed here, so it cannot be responsible for clearing the inner disk, and any dynamical explanation would require a closer, undetected companion.}

The two most luminous targets behave differently. HIP~3401 has the most compact disk in the sample, $R_\mathrm{in} = 0.36$\,au, which places it at $R_\mathrm{in}/R_\mathrm{sub} = 0.69$, inside the classical sublimation radius and \rev{between the optically thin and optically thick predictions, close to $R_\mathrm{sub}$ for $1500$--$1800$\,K}. \rev{This is consistent with a partly self-shielded rim}, and with the disk-dominated inner region and the high accretion rate we find for this target (Sects.~\ref{sec:disc_accretion} and \ref{sec:disc_hip3401}). HD~275877 lies at a ratio of $1.8$, close to the classical prediction and typical of a passively irradiated Herbig disk. Its H- and K-band sizes differ, $R_\mathrm{in,H} = 0.57$\,au against $R_\mathrm{in,K} = 0.89$\,au. We are cautious about reading this as a chromatic size effect. \citet{Setterholm2018} measured H/K size ratios of $1.03 \pm 0.03$ for HD~163296 and $0.94 \pm 0.10$ for HD~190073 with CHARA, consistent with unity in both cases, and argued that this points to a single emission mechanism across the inner au rather than a radial temperature gradient traced differently by the two bands. Our H-band size also depends on the assumed halo scaling (Sect.~\ref{sec:pmoired_continuum}), which was chosen partly because it returns an H-band size smaller than the K-band one. We therefore report the two sizes without drawing a physical conclusion from their ratio.

A comparable offset appears at the top of the diagram. \citet{Frost2021} find that the inner hole sizes they infer for MYSOs correlate with luminosity but exceed the sublimation prediction, and attribute this to photoevaporation or to dynamical clearing by companions rather than to grain physics. Their sizes come from spectral energy distribution and mid-infrared modelling rather than direct K-band measurement, so the comparison is indicative rather than like for like. It is nonetheless suggestive that the objects furthest above the theoretical bands, at both ends of the luminosity range, are those where inner clearing has been proposed independently.

The offset itself is the result worth emphasising. Previous K-band surveys concentrated on the brighter and better-studied Herbig population, where the measured sizes fall closer to the theoretical bands. We selected our targets precisely because they had not been \rev{observed} before, and their near-infrared emission is considerably more extended than any sublimation model predicts. \rev{Distinguishing among scattered light, halo contamination, rim geometry, an unresolved rim or gas component, and genuine inner clearing will require longer baselines, image reconstruction, or multi-wavelength modelling, none of which our data support.}

\subsection{Inner disk size, accretion, and \texorpdfstring{Br$\gamma$}{Brg} emission}
\label{sec:disc_accretion}
\begin{figure*}
\centering
\includegraphics[width=\textwidth]{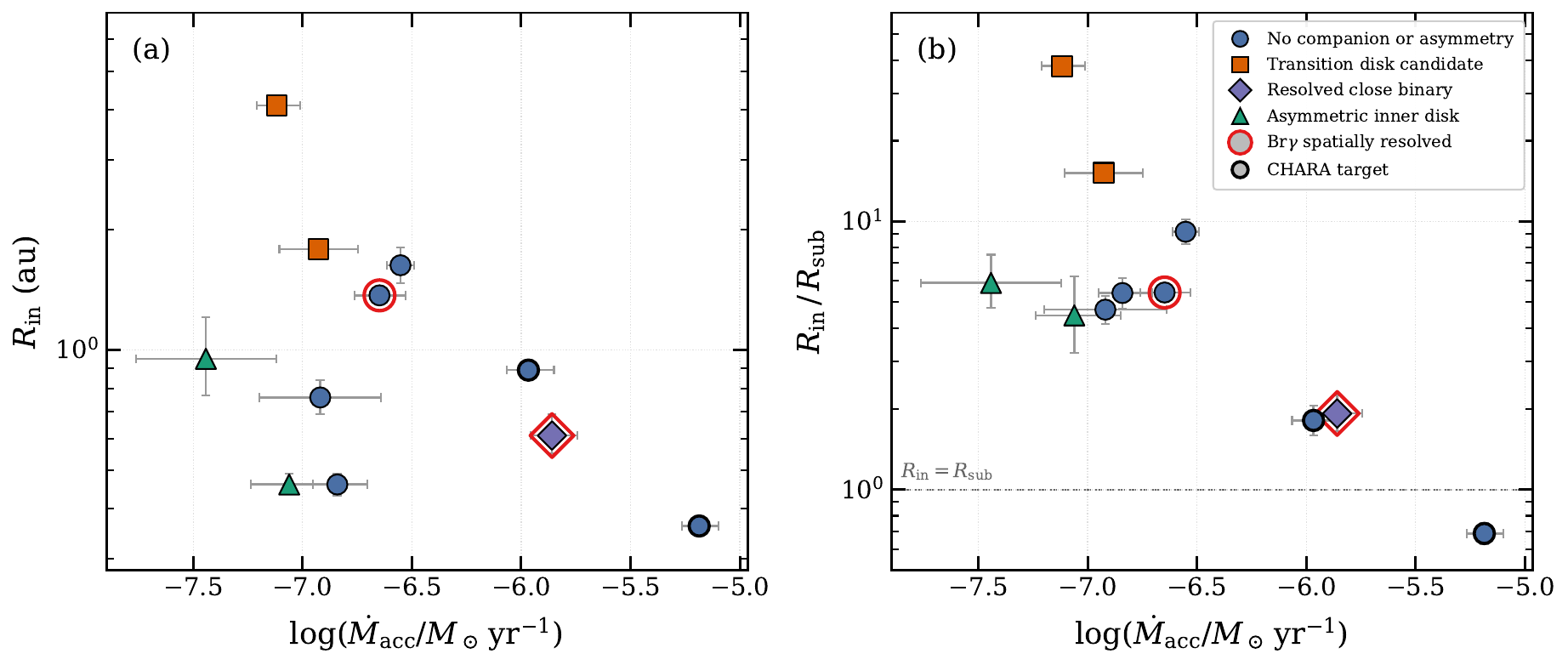}
\caption{Inner disk size against mass accretion rate for the eleven targets with accretion measurements in \citet{Stapper2026}. Panel (a) shows the measured $R_\mathrm{in}$ in au; panel (b) shows the same radius divided by the dust sublimation radius predicted for the stellar luminosity, which removes the luminosity scaling common to both axes. Symbol shape and colour give the morphological grouping of Sect.~\ref{sec:disc_classification}. Red rings mark the two targets in which we spatially resolve Br$\gamma$ emission, and thick black outlines the two CHARA targets. The dashed line in panel (b) marks $R_\mathrm{in} = R_\mathrm{sub}$, where the emission would coincide with the sublimation radius. Error bars give the $1\sigma$ uncertainties. All targets except HIP~3401 lie above the sublimation radius, and the strongest accretors lie closest to it. A Spearman rank test on these eleven points returns $\rho = -0.66$ with $p = 0.026$, though the significance depends on HIP~3401: without it, $\rho = -0.55$ and $p = 0.10$.}
\label{fig:rin_vs_macc}
\end{figure*}

Accretion offers an independent axis along which to view the sample, and one that bears directly on the sizes discussed above. The catalogue of \citet{Stapper2026} provides mass accretion rates for eleven of our targets, which lets us ask whether the inner disk sizes we measure relate to how actively the star is accreting. Figure~\ref{fig:rin_vs_macc} shows this comparison in two forms: the measured $R_\mathrm{in}$ in au, and that radius divided by the dust sublimation radius predicted for the stellar luminosity. The second panel is the more informative of the two. The measured radius alone scales with luminosity, so a luminous star shows a large radius simply because it is luminous, whereas the ratio isolates how far each disk departs from the sublimation prediction.

The accretion rates span $\log(\dot{M}_\mathrm{acc}/M_{\odot}\,\mathrm{yr}^{-1}) = -7.44$ to $-5.19$, a factor of $180$, with a median of $-6.92$. In both panels the strongest accretors have the smallest offsets from the sublimation radius. HIP~3401, the most rapidly accreting target, is the only object in the sample that falls below the sublimation radius, at $R_\mathrm{in}/R_\mathrm{sub} = 0.69$; HD~37357 and HD~275877 follow at $\approx 1.9$, while the three weakest accretors sit between $5$ and \rev{$38$}. A Spearman rank test on these eleven points gives $\rho = -0.66$ with $p = 0.026$. The correlation depends on HIP~3401, however: removing it returns $\rho = -0.55$ with $p = 0.10$. With eleven points and a single object driving the significance, we describe this as a tendency rather than a firm detection.

A physical reading is available if the trend is real. A higher accretion rate implies a hotter and more actively supplied inner region, which would let gas and dust survive closer to the star and bring the emitting region inward. We are cautious about this reading for two reasons. First, $R_\mathrm{sub}$ scales as $L_\star^{1/2}$, and $\dot{M}_\mathrm{acc}$ itself correlates with $L_\star$ in Herbig samples, so dividing by $R_\mathrm{sub}$ does not fully decouple the two axes and some of the apparent trend may be luminosity re-entering through the denominator. Testing this would require a partial correlation controlling for luminosity, which eleven points cannot support. Second, the accretion rates come from heterogeneous sources and carry uncertainties of $0.1$ to $0.3$\,dex. \citet{MarcosArenal2021} searched for a relation between the position of Herbig stars in the size-luminosity plane and their accretion diagnostics, including near-ultraviolet Balmer excess, H$\alpha$ luminosity, accretion luminosity, and mass accretion rate, and found no clear trend. Our marginal result is consistent with theirs rather than contradicting it.

The morphological groups fall in the order the physical picture would suggest, which is worth noting even though the sample is too small for the ordering to be significant. The two Br$\gamma$ detections, HD~37357 and HD~290770, are among the strongest accretors. The two candidates for inner clearing accrete at or below the sample median, at $-6.93$ for HD~287823 and $-7.12$ for Brun~216, as expected if their inner regions are partially cleared, and they also have the two largest values of $R_\mathrm{in}/R_\mathrm{sub}$. The weakest accretor in the sample, HD~68695 at $-7.44$, is one of the two targets showing a disk centroid offset. A larger sample with homogeneous accretion measurements would be needed to test whether these associations hold.

\label{sec:disc_brg}
The Br$\gamma$ line provides a more direct probe of the same physics, since it traces the hot gas interior to the dust rim. The detection of spatially resolved Br$\gamma$ emission in HD~290770 and HD~37357 places the line-emitting gas at the scale of the dust sublimation radius. In both targets, the Br$\gamma$ emitting region is significantly more compact than the dust continuum disk (size ratios of $0.12$ and $0.46$, respectively; Table~\ref{tab:brg_params}), confirming that the line emission traces a distinct physical region interior to the bulk of the continuum emission. This conclusion rests on the assumption that the visibility change across the line is spatial in origin. \rev{As noted in Sect.~\ref{sec:brg_modeling}, the unmodelled photospheric absorption could contribute to it, so the sizes should be read as indicative of compact line emission rather than as precise measurements of the emitting region.}

That we resolve Br$\gamma$ in these two targets and not in the other nine follows their accretion rates. HD~37357 and HD~290770 have the highest mass accretion rates among the GRAVITY targets, $\log(\dot{M}_\mathrm{acc}/M_{\odot}\,\mathrm{yr}^{-1}) = -5.86$ and $-6.65$ respectively \citep{Stapper2026}, against a median of $-6.92$ for the eleven targets with measured values (Table~\ref{tab:stellar}). Only the CHARA targets accrete faster, and neither was observed at a spectral resolution that would allow the line to be modelled. The two detections are therefore the strongest accretors in the sub-sample where the measurement is possible, which supports reading the line as an accretion tracer rather than a chance property of these systems.

At our medium spectral resolution the line is unresolved, so we constrain the emitting region spatially rather than kinematically. Comparing half-flux radii, the Br$\gamma$ emission lies at $0.16$\,au for HD~290770 and $0.28$\,au for HD~37357, against sublimation radii of $0.25$ and $0.32$\,au (Table~\ref{tab:stellar}). For HD~290770 the gas sits inside the dust sublimation radius, at $R_\mathrm{Br\gamma}/R_\mathrm{sub} = 0.64$, placing it in the dust-free inner region where gas alone survives. For HD~37357 the ratio is $0.89$ but the uncertainty spans unity, so the gas is consistent with lying at the sublimation radius rather than clearly interior to it. The emission is nonetheless well outside the expected magnetospheric truncation radius ($R_\mathrm{mag} \sim 0.03$--$0.08$\,au), which argues against a purely magnetospheric origin and favours an inner gaseous disk or a wind launched near the dust rim. \rev{The line profiles themselves are symmetric and unresolved at our spectral resolution (Sect.~\ref{sec:results_brg}), so they do not discriminate between these possibilities. Without kinematic information we cannot distinguish between accretion and ejection, and the emission is most likely a blend of both.}

The separation between the gas and the dust in these systems matters beyond the accretion flow itself. \citet{Mendigutia2024} compared the orbits of hot Jupiters around intermediate-mass main-sequence stars with the inner dust and gas radii of their Herbig precursors, and found the orbits to lie closer to the star than the dust-destruction radius and to be consistent instead with the small magnetospheric radii of Herbig stars. They argue on this basis that the inner gas disk, rather than the dust rim, halts inward planetary migration. Their argument rests on radii inferred for the population as a whole; our measurements resolve both components directly in the same two systems, and confirm that they are well separated, with the gas lying inside the dust rim but still outside the magnetosphere.

We note that \citet{MarcosArenal2021} tested whether the presence of gas inside the dust destruction radius explains where Herbig stars fall in the size-luminosity diagram, and found no general relation. Our two detections are consistent with that: they lie at $R_\mathrm{in}/R_\mathrm{sub} = 1.9$ and $5.4$, \rev{one well below and one at the sample median}, so resolving inner gas does not by itself predict the position of a target in that diagram. The confirmation that the Br$\gamma$ emission is associated with the primary component of HD~37357 shows that the accretion activity is concentrated on the more massive star, consistent with preferential accretion in unequal-mass young binaries. Resolving the line profile, and so testing whether the gas is in Keplerian rotation at these radii, would require the GRAVITY high-resolution mode ($R \approx 4000$).

\rev{Br$\gamma$ emission appears in the corrected spectra of four GRAVITY targets, but in two of them, V350~Ori and V1650~Ori, and in the seven targets without net emission, the line produces no measurable change in the phases and amplitudes of the interferometric observables.} This does not mean the line is absent, only that its contribution does not alter those observables beyond their uncertainties. Three effects can produce that outcome: insufficient line-to-continuum contrast, insufficient angular resolution, or a line-emitting region whose spatial distribution resembles that of the continuum closely enough that the two are indistinguishable at our spatial frequencies. Detection sensitivity depends on the line-to-continuum contrast, which is diluted when the dust continuum disk is bright: for targets with high disk flux fractions, such as HD~287823 with $f_\mathrm{disk} = 0.48$, resolvable line emission may be present but hidden. The seven non-detections with measured accretion rates all accrete more slowly than the two detections, so weaker intrinsic line emission and continuum dilution act in the same direction and we cannot separate them with these data. Higher spectral resolution would be needed to characterise the line in these targets.

These results add to the growing body of evidence that hydrogen recombination emission in Herbig stars arises on sub-au scales, at or inside the dust sublimation radius \citep{Eisner2007, Kraus2008, Perraut2019}. That we resolve the gas emission as more compact than the continuum in both targets is consistent with models in which an inner gaseous disk, or a wind launched from it, mediates the accretion flow onto the star. Distinguishing between these requires the line kinematics, which our data do not provide.

\subsection{Multiplicity and inner disk structure}
\label{sec:disc_multiplicity}
Companions offer a possible explanation for several of the morphologies we measure, so the multiplicity of the sample bears on the interpretation of the sizes and asymmetries as much as it does on binary statistics. Our observations probe two complementary separation regimes, the interferometric data at milliarcsecond separations and the acquisition-camera images at arcsecond separations. Two targets are close binaries resolved interferometrically, HD~37357 ($\Delta K = 1.02$\,mag, separation $26.2$\,au) and 2MASS~J05281785 ($\Delta K \lesssim 3.24$\,mag, separation $41.3$\,au). \rev{In the acquisition-camera images we recover the bound \textit{Gaia} companion of HD~287823 at $808$\,au, with no overlap between the two sets; the only other field source, next to HD~290770, is a background star by its \textit{Gaia} parallax. Confirmed multiples therefore number three of the thirteen.}

Whether companions account for the structures we measure depends on the target. For HD~68695 and V350~Ori, which show disk centroid offsets of $0.22$\,au, the companion search excludes companions brighter than $\Delta K \approx 5.0$ and $5.5$\,mag over the probed separation range, so a bright companion is an unlikely explanation for the closure-phase signal and the residual is consistent with an intrinsic asymmetry in the circumstellar emission. For V1650~Ori the limit of $52\,M_\mathrm{Jup}$ excludes any stellar or massive substellar perturber as the driver of the \rev{inner-disk variability} (Sect.~\ref{sec:disc_dipper}). \rev{For HD~287823 the bound companion at $808$\,au is too distant to clear the inner disk (Sect.~\ref{sec:disc_large_sizes}), so its inner clearing would need a closer, undetected companion or another mechanism.} In no case do our data establish a companion as the cause of a measured morphology; they establish where one can be excluded.

\rev{Our multiplicity fraction is $3/13$ ($23$\%) for confirmed systems. This value is a lower limit, because our detections} combine only two techniques over limited separation and contrast ranges, and companions closer than the resolution limit or fainter than the $3\sigma$ threshold would remain undetected. Previous surveys of Herbig multiplicity report binary fractions of $30$--$70$\% when combining interferometric, spectroscopic, and imaging methods \citep{Baines2006, Wheelwright2010}, so further companions likely remain undetected in our sample.

\rev{Two of the three companions are M dwarfs, at $0.37$ and $0.53\,M_\odot$, and only HD~37357~B forms a near-equal-mass pair with its primary.} The mass limits for the remaining targets lie above the hydrogen-burning limit in eight of eleven cases, so for most of the sample we exclude only stellar companions. Two effects set this sensitivity. The contrast limits themselves span $\Delta K = 4.6$--$6.7$\,mag, and the isochronal ages of \citet{Stapper2026} place most of our targets at $5$--$10$\,Myr rather than the $1$--$3$\,Myr typical of the youngest Orion members. An older star of the same brightness implies a more massive companion, so our sensitivity in mass is lower than the contrast alone would suggest. Reaching planetary masses at the distances of our targets ($268$--$552$\,pc) would require substantially deeper contrast, $\Delta K > 8$\,mag.

\subsection{V1650 Ori: \rev{inner-disk variability in a dipper}}
\label{sec:disc_dipper}
Photometric surveys with K2 and TESS show that dipper behaviour is common among young stars, occurring in $\sim20$--$40$\% of pre-main-sequence objects \citep{Alencar2010, Cody2014, Bodman2017, CodyHillenbrand2018}. Dust structures at or near the co-rotation radius cause the dimming as they pass across the stellar photosphere. Several mechanisms have been proposed to lift this dust above the disk plane: a dusty disk wind \citep{Ansdell2016}, an accretion-driven warp in the inner disk \citep{Bouvier1999}, or unstable accretion columns. \citet{Empey2025} analysed 16 irregular dippers with X-Shooter and found that the dips require processed grains, with maximum sizes up to $20\,\mu$m and in many cases near-grey extinction, obscuring the photosphere or the disk. They could not single out one lifting mechanism, which reflects how difficult the question is with spectroscopy and photometry alone.

\citet{Kasagi2022} identified V1650~Ori as a dipper from TESS photometry and proposed a dusty disk wind, based on the H$\alpha$ line profile. Our GRAVITY observations (Sect.~\ref{sec:v1650ori}) add \rev{three} constraints that neither photometry nor spectroscopy provides.

First, we place the variability at the scale of the inner dust rim ($R_\mathrm{in} = 0.51$\,au). The event lasts less than 62 days, the gap between the \rev{brightening} epoch and the following one. For the stellar mass of $1.85\,M_{\odot}$ \citep{Stapper2026}, the Keplerian period at $R_\mathrm{in}$ is $P_\mathrm{Kep} \approx 98$ days. \rev{A change in the rim emission that lasts a fraction of one orbit points to a local change at the rim, either a transient increase in its height or temperature, as expected if the accretion rate varied, or an azimuthal structure rotating into view.} Our epochs are too sparse to distinguish \rev{between these}, so we cannot separate the mechanisms.

Second, a single disk geometry fitted to all four epochs describes each of them equally well ($\chi^{2}_\mathrm{red} = 2.27$--$2.38$). Since we fixed the geometry rather than fitting it per epoch, this shows that a common geometry is sufficient, not that the geometry has been independently shown to be stable. Within that limitation we find no requirement for a structural change such as the disk warping invoked by some models.

\rev{Third, the event is not an occultation of the star. The contemporaneous ASAS-SN photometry shows the optical photosphere at its quiescent level at the epoch of the K-band change, and the GRAVITY flux ratios favour a brightening of the disk over a dimming of the star (Sect.~\ref{sec:v1650ori}). The optical dips that define V1650~Ori as a dipper occurred on other dates in the same season, none within three days of a GRAVITY epoch. The inner rim therefore varies in brightness on timescales of weeks independently of the dips. Whether the two are physically linked, for instance through accretion-rate changes that both heat the rim and lift dust above it, cannot be decided from four epochs, but the result shows that the inner disk of a dipper is itself variable at the rim scale, and that interferometry can separate this from the occultation signal that dominates the light curve.}

A companion could in principle drive \rev{either kind of variability}, either by perturbing the inner disk or by carrying material of its own. Our detection limit for V1650~Ori is the second tightest in the sample, excluding any companion above $52\,M_\mathrm{Jup}$ within $1.9$--$468$\,au (Table~\ref{tab:mass_limits}), so no stellar or massive substellar object is present at these separations. A lower-mass perturber remains possible and our data cannot exclude one.

\rev{Interferometric monitoring of a larger dipper sample, with denser time sampling and simultaneous optical photometry, would show how often the inner rim varies independently of the optical dips, and whether the two kinds of variability are linked.}

\subsection{Comparison with scattered-light imaging}
\label{sec:disc_sphere}
Two of our targets, HD~287823 and HD~290770, appear in the VLT/SPHERE polarimetric survey of \citet{Garufi2022}. That survey selected disks that look faint in scattered light, and concluded that they are self-shadowed: the inner rim intercepts much of the starlight and leaves the outer disk in penumbra. Our observations resolve the inner rim that this picture invokes, so the two datasets are complementary.

For HD~287823, \citet{Garufi2022} resolve compact scattered light out to $0.09''$ ($31$\,au) but measure a degree of unresolved polarisation consistent with zero. They read this as either a low amount of polarising material within $\sim20$\,au, or material that is uniformly distributed and seen at low inclination. We measure an inner disk inclination of $26.5^{+1.3}_{-1.8}$$^{\circ}$, which is not face-on, so the second explanation is the less likely of the two. For HD~290770 they find no resolved signal but a high unresolved polarisation, which they attribute to polarising material confined within $\sim25$\,au. We resolve that material at $R_\mathrm{in} = 1.37$\,au and find an inclination of $38.4^{+6.4}_{-1.2}$$^{\circ}$.

The relative alignment of the inner and outer disk determines the shadow pattern, and misalignments of only a few degrees can produce an azimuthally confined shadow \citep{Nealon2019, MuroArena2020}. The origin of such warps has recently been connected to the wider environment: from a census of 268 disk-bearing young stars, \citet{Garufi2026} find that ambient material is detected around more than $20$\% of young sources, and that its presence correlates with spirals and shadows in the disk as well as with stellar variability, near-infrared excess, and accretion rate. They propose that late infall from the surrounding medium induces both the spirals and the warps responsible for shadows. Our inner-disk orientations, PA $= -18.3 \pm 1.8^{\circ}$ for HD~287823 and PA $= 9.3^{+6.2}_{-3.6}$$^{\circ}$ for HD~290770, supply one half of the comparison needed to test this. Measuring the misalignment needs the outer-disk orientation from resolved millimetre imaging. Neither system has been observed at millimetre wavelengths at an angular resolution sufficient to constrain its outer-disk geometry, so this comparison must wait for higher-resolution data.

\subsection{HIP 3401: an FUor-like Herbig star}
\label{sec:disc_hip3401}
HIP~3401 occupies an unusual position among our targets. It is the only star whose fit requires no separate unresolved stellar component (Sect.~\ref{sec:results_geometric}), and its near-infrared spectral slope ($\alpha = -0.55$, measured from $J$ to $M$ band) is flat compared to typical Herbig disks. Both properties point to a strong near-infrared excess in which the inner disk, rather than the photosphere, dominates the K-band flux.

\rev{The flat slope is reminiscent of FUor objects: \citet{Connelley2018} measured comparable values, $\alpha = -0.8$ for V883~Ori and $\alpha = -0.7$ for V2494~Cyg. A slope alone does not make a FUor, however. \citet{Connelley2018} define the class by near-infrared spectral features, in particular deep CO bandhead absorption, strong water-vapour absorption giving a triangular H-band continuum, and the absence of Br$\gamma$ emission, and none of these are available for HIP~3401 at the resolution of our MYSTIC data ($R \sim 57$). We therefore use the slope and the compact size as circumstantial evidence, and a near-infrared spectrum at $R \gtrsim 1000$ is needed to settle the classification.} HIP~3401 differs from classical FUors in one key respect, however: its stellar photosphere remains visible in the optical, with an implied temperature consistent with $T_\mathrm{eff} \approx 11750$\,K. In classical FUors such as FU~Ori itself, the accretion disk outshines the star at all wavelengths, including the optical, and the spectrum resembles a supergiant rather than a pre-main-sequence star. HIP~3401 is therefore better described as a Herbig Be star \rev{whose near-infrared emission has FUor-like characteristics}, where the disk dominates, while the star remains visible at shorter wavelengths.

The accretion rate supports this reading. At $\log(\dot{M}_\mathrm{acc}/M_{\odot}\,\mathrm{yr}^{-1}) = -5.19$ \citep{Stapper2026} it is the strongest accretor in our sample, an order of magnitude above the median, though still well below the $\sim10^{-4}\,M_{\odot}\,\mathrm{yr}^{-1}$ of classical FUors in outburst. At $3.60 \pm 0.14\,M_{\odot}$ it is also among the most massive targets in the sample, which matters for how the material reaches the star. Herbig stars above $\sim3$--$4\,M_{\odot}$ are not expected to sustain the strong magnetic fields that channel accretion in lower-mass systems \citep{Mendigutia2024}, so the accretion flow must instead pass through a boundary layer where the disk meets the stellar surface. \citet{Carvalho2024} detected exactly such a shock in FU~Ori itself, finding far-ultraviolet emission four orders of magnitude above the prediction of a viscous accretion disk and a shock temperature of $\sim16\,000$\,K at the star-disk boundary. If HIP~3401 accretes in the same way, its inner disk should reach the stellar surface without a magnetospheric cavity, which is consistent with the compact emission we measure.

Consistent with this picture, HIP~3401 has the most compact inner disk in our sample ($R_\mathrm{in} = 0.36$\,au) and is the only target to lie inside the dust sublimation radius expected for its luminosity, at $R_\mathrm{in}/R_\mathrm{sub} = 0.69$ (Fig.~\ref{fig:size_luminosity}). \rev{Its halo fraction ($f_\mathrm{halo} = 0.13$), three times the sample median, indicates extended emission, as is commonly seen in FUor-type objects.}

\rev{A compact K-band size below the sublimation radius, together with a flat near-infrared slope, is the signature expected when an optically thick accretion disk dominates the emission, as found by interferometry of confirmed FUors \citep{Labdon2021, Lykou2022, Bourdarot2023, Lykou2025}. Whether this combination can serve as a general flag for FUor-like objects among Herbig stars cannot be established from a single target, and would need to be tested on a sample. For HIP~3401 it motivates spectroscopic follow-up, through the CO bandheads and the H$\alpha$ line profile, to test whether enhanced inner-disk accretion drives its unusual spectral energy distribution.}

\section{Conclusions}
\label{sec:conclusions}

We have presented \rev{the first K-band interferometric survey of 13 Herbig stars not observed by earlier surveys}, observed with VLTI/GRAVITY (11 targets, most projected towards the Orion star-forming region) and CHARA/MIRCX-MYSTIC (2 targets). Using geometric modelling with \texttt{PMOIRED}, we characterised the inner disk structure, searched for close and wide companions, and analysed the Br$\gamma$ line emission. Our main results are as follows.

\begin{enumerate}

\item All 13 targets are spatially resolved, with characteristic near-infrared half-flux radii $R_\mathrm{in}$ from $0.36$\,au (HIP~3401) to \rev{$4.07$\,au (Brun~216)}. This is a half-flux radius of the K-band emission rather than the physical location of the dust rim, and it is measured with a Gaussian rather than the ring models used by earlier surveys, so part of any offset is definitional.\revb{The fitted sizes also depend on the stellar flux fraction, which our baselines do not fix independently of the model (Sect.~\ref{sec:results_geometric}).}Most targets have characteristic emission sizes larger than the nominal dust sublimation scale, by factors of $3$--$20$, with the largest relative offsets among the lowest-luminosity targets, \rev{both of which are highly inclined.} Below $\sim30\,L_{\odot}$ we measure emission regions of $0.5$--$3$\,au where sublimation predicts $0.1$--$0.2$\,au. These measurements extend K-band interferometry to objects that previous surveys did not observe, though at luminosities typical of the Herbig population as a whole.

\item Within our own sample the sizes do not follow the $L^{1/2}$ scaling: the two largest emission regions belong to the two least luminous targets, and the most compact to the most luminous. Our luminosity range is narrow and the sample small, so this does not test the relation, but it shows that the scatter about it dominates over a factor of $50$ in luminosity.

\item We resolved two close binary systems: HD~37357 (separation $56.3$\,mas $= 26.2$\,au, $\Delta K = 1.02$\,mag) and 2MASS~J05281785 (separation $154.1$\,mas $= 41.3$\,au, $\Delta K \lesssim 3.24$\,mag). The preferred contracting-branch solution gives $2.25 \pm 0.05\,M_\odot$ for HD~37357~B, although solutions near $3.1$--$3.3\,M_\odot$ cannot be excluded within the age uncertainty. The mass of 2MASS~J05281785~B, $>0.372 \pm 0.024\,M_\odot$, is a lower limit, since fibre attenuation suppresses the measured companion flux. Companion mass upper limits for the remaining targets span $44$--$429\,M_\mathrm{Jup}$, evaluated at the individual age of each host. Eight of the eleven GRAVITY limits lie above the hydrogen-burning limit, so for most of the sample we exclude only stellar companions, and none reaches the planetary-mass regime.

\item \rev{In the GRAVITY acquisition-camera images we recover the bound \textit{Gaia} DR3 companion of HD~287823 at $2.35''$ ($808$\,au) and measure its H-band contrast, $\Delta H = 3.45 \pm 0.11$\,mag, which gives a mass of $0.533^{+0.024}_{-0.022}\,M_\odot$. The only other field source, $6.0''$ from HD~290770, is a background star by its \textit{Gaia} parallax. Three systems in the sample are therefore confirmed multiples: two close binaries and one wide binary.}

\item \rev{We detect Br$\gamma$ emission in four targets and resolve it in two:} HD~290770 (marginally resolved, half-flux radius $0.16$\,au) and HD~37357 (resolved at $0.28$\,au, associated with the primary component of the binary). In both, the line-emitting gas is more compact than the dust continuum. For HD~290770 it lies inside the dust sublimation radius; for HD~37357 it is consistent with lying at that radius, the distance uncertainty being too large to place it clearly interior. In both cases the emission is well outside the expected magnetospheric radius, so the gas lies in the region where accretion flows and disk winds both operate. The line is spectrally unresolved at our resolution, so we cannot distinguish between these mechanisms. Both targets are among the strongest accretors in the GRAVITY sample\rev{; the other two emitters, V350~Ori and V1650~Ori, show no resolved interferometric signal}.

\item Across the eleven targets with measured accretion rates, the offset from the sublimation radius decreases with increasing accretion rate (Spearman $\rho = -0.66$, $p = 0.026$). The significance rests on HIP~3401, and without it the trend is no longer formally significant, so we regard this as a tendency worth testing on a larger sample.

\item Brun~216 is resolved as a highly inclined ring ($i = 82^\circ$) \rev{of radius $4.0$\,au, with an inner cavity of at least $2.98$\,au that does not depend on the assumed ring profile}, giving direct evidence for inner clearing. HD~287823 has the largest circumstellar K-band flux fraction and the steepest fitted spectral index in the sample, together with a large characteristic emission radius of $1.79$\,au at a near face-on inclination that rules out projection. It is therefore a candidate for inner-disk clearing, although the present interferometry does not resolve a cavity directly. Both accrete at or below the sample median.

\item Two targets, HD~68695 and V350~Ori, show disk centroid offsets of $\sim0.2$\,au from the stellar position. The companion search excludes companions brighter than $\Delta K \approx 5.0$ and $5.5$\,mag over the probed separation range, so the signals are consistent with an intrinsic asymmetry in the circumstellar emission rather than with an unseen binary.

\item V1650~Ori shows an interferometric detection of \rev{inner-disk variability in a dipper}, at the inner disk rim scale. A single disk geometry describes all four epochs spanning 98 days, while the normalised K-band disk-to-star flux ratio rises by a factor of $2.8$ at one epoch\rev{. Contemporaneous ASAS-SN photometry shows the optical photosphere unobscured at that epoch, and the GRAVITY flux ratios favour a brightening of the disk, so the event is a transient brightening of the inner rim rather than an occultation of the star, and it is distinct from the optical dips.} No companion above $52\,M_\mathrm{Jup}$ is present to drive it.

\item HIP~3401 is a Herbig Be star whose fit requires no separate unresolved stellar component, with the most compact inner disk in the sample ($R_\mathrm{in} = 0.36$\,au) and a flat near-infrared spectral slope ($\alpha = -0.55$) reminiscent of FUor objects. It is the only target to fall inside its sublimation radius, at $R_\mathrm{in}/R_\mathrm{sub} = 0.69$, \rev{and the only one close to the sublimation radius, consistent with a partly self-shielded rim.} It is also the most rapidly accreting star in the sample and among the most massive. These properties motivate spectroscopic follow-up to test whether enhanced inner-disk accretion contributes to its unusual spectral energy distribution.

\end{enumerate}

This survey shows that near-infrared interferometry of previously \rev{unobserved} Herbig stars reveals a rich diversity of inner disk morphologies, multiplicity, accretion signatures, and variability. A recurring feature is that the characteristic K-band emission scales exceed simple dust sublimation predictions. \revb{For the targets not fully resolved at our longest baseline, the stellar and circumstellar flux fractions remain degenerate within our model, so the sizes carry a model-dependent systematic. Establishing how much of the offset is physical will require longer baselines, which separate the two contributions directly.} \rev{We defer this to future observations}, alongside extending the sample to the remaining proposed targets, which span a wider luminosity range than those observed so far, multi-epoch monitoring to characterise variability across the sample, and comparison of the interferometric inner disk geometries with outer disk structures resolved by ALMA.

\section*{Data availability}

\rev{The bootstrap distributions} and companion detection limit maps for all 13 targets are available at \url{https://doi.org/10.5281/zenodo.22284307}.

\begin{acknowledgements}
A.D. acknowledges support from ANID through the Beca de Doctorado Nacional, Folio 21260921. A.D. also acknowledges the support from the Millennium Nucleus on Young Exoplanets and their Moons (YEMS), ANID---Center Code $NCN 2021080$ and $NCN 2024001$. This work is based on observations collected at the European Southern Observatory under ESO programme 116.28Z9. This work is based upon observations obtained with the Georgia State University Center for High Angular Resolution Astronomy Array at Mount Wilson Observatory. The CHARA Array is supported by the National Science Foundation under Grant No. AST-2034336 and AST-2407956. Institutional support has been provided from the GSU College of Arts and Sciences, Office of the Provost, and Office of the Vice President for Research and Economic Development. S.K. acknowledges funding for MIRC-X received from the European Research Council (ERC) under the European Union's Horizon 2020 research and innovation programme (Starting Grant No. 639889 and Consolidated Grant No. 101003096). J.D.M. acknowledges funding for the development of MIRC-X (NASA-XRP NNX16AD43G, NSF-AST 2009489) and MYSTIC (NSF-ATI 1506540, NSF-AST 1909165). This research has made use of the Jean-Marie Mariotti Center \texttt{SearchCal} service, and of the SIMBAD and VizieR databases, operated at CDS, Strasbourg, France. This work has made use of data from the European Space Agency (ESA) mission {\it Gaia} (\url{https://www.cosmos.esa.int/gaia}), processed by the {\it Gaia} Data Processing and Analysis Consortium (DPAC, \url{https://www.cosmos.esa.int/web/gaia/dpac/consortium}). Funding for the DPAC has been provided by national institutions, in particular the institutions participating in the {\it Gaia} Multilateral Agreement. This publication makes use of data products from the Two Micron All Sky Survey, which is a joint project of the University of Massachusetts and the Infrared Processing and Analysis Center/California Institute of Technology, funded by the National Aeronautics and Space Administration and the National Science Foundation. This research has made use of the VOSA tool, developed under the Spanish Virtual Observatory project. We thank A. M\'erand for the development of \texttt{PMOIRED}.
\end{acknowledgements}

\bibliographystyle{bibtex/aa}
\bibliography{bibtex/references}
\clearpage
\onecolumn
\appendix
\section{Observation log}
\label{app:obslog}
\rev{Table~\ref{tab:obslog} lists every interferometric observation used in this paper.}

\begin{table*}
\caption{\rev{Log of the individual interferometric observations.}}
\label{tab:obslog}
\centering
\small
\rev{
\begin{tabular}{llllcccl}
\hline\hline
Target & TPL START (UT) & Configuration & Calibrator & Seeing ($''$) & $\tau_0$ (ms) & Airmass & Exposure \\
\hline
V1650 Ori       & 2025-10-17 05:19 & A0-B5-D0-G1 & HD 32995           & 0.68 & 4.9  & 1.50 & 30\,s$\times$12 \\
                & 2025-10-18 05:16 & A0-B5-D0-G1 & HD 32995           & 0.66 & 5.3  & 1.49 & 30\,s$\times$12 \\
                & 2025-11-22 03:16 & A0-B2-D0-C1 & HD 31191           & 0.49 & 12.2 & 1.39 & 30\,s$\times$12 \\
                & 2026-01-23 03:15 & A0-B2-D0-C1 & HD 31191           & 0.64 & 7.8  & 1.11 & 30\,s$\times$12 \\
HD 37411        & 2026-01-21 03:27 & A0-B5-D0-G1 & HD 35928, HD 36984 & 0.42 & 10.4 & 1.11 & 10\,s$\times$32 \\
Parenago 2649   & 2025-11-22 07:37 & A0-B2-D0-C1 & HD 32995           & 0.27 & 13.6 & 1.12 & 30\,s$\times$12 \\
RY Ori          & 2025-10-18 06:06 & A0-B5-D0-G1 & TYC 85-63-1        & 0.63 & 6.0  & 1.30 & 30\,s$\times$12 \\
                & 2025-10-19 06:34 & A0-B5-D0-G1 & TYC 85-63-1        & 0.49 & 11.9 & 1.20 & 30\,s$\times$12 \\
                & 2025-11-17 07:35 & A0-B2-D0-C1 & HD 37409           & 0.78 & 5.7  & 1.13 & 30\,s$\times$12$^{(a)}$ \\
                & 2025-11-18 05:36 & A0-B2-D0-C1 & HD 37409           & 0.83 & 3.8  & 1.10 & 30\,s$\times$12 \\
Brun 216        & 2025-10-17 07:24 & A0-B5-D0-G1 & HD 31191           & 0.74 & 5.0  & 1.10 & 30\,s$\times$12 \\
HD 287823       & 2025-11-14 05:32 & A0-B2-D0-C1 & TYC 85-63-1        & 0.55 & 4.2  & 1.16 & 30\,s$\times$12 \\
                & 2025-11-14 07:02 & A0-B2-D0-C1 & TYC 85-63-1        & 0.61 & 3.4  & 1.14 & 30\,s$\times$12 \\
HD 290770       & 2025-10-18 07:02 & A0-B5-D0-G1 & HD 32995, HD 38119 & 0.48 & 4.6  & 1.17 & 10\,s$\times$32 \\
HD 68695        & 2025-11-25 06:14 & A0-B5-D0-G1 & HD 67000           & 0.35 & 6.7  & 1.21 & 30\,s$\times$12 \\
V350 Ori        & 2025-10-16 06:09 & A0-B5-D0-G1 & HD 43629           & 0.51 & 9.9  & 1.28 & 30\,s$\times$12 \\
                & 2025-10-20 07:00 & A0-B5-D0-G1 & HD 43629           & 0.63 & 8.5  & 1.10 & 30\,s$\times$12 \\
HD 37357        & 2025-10-20 05:17 & A0-B5-D0-G1 & HD 36984           & 0.29 & 15.5 & 1.48 & 10\,s$\times$32 \\
                & 2025-11-18 07:19 & A0-B2-D0-C1 & HD 36984           & 0.89 & 6.2  & 1.08 & 10\,s$\times$32 \\
                & 2026-01-21 02:42 & A0-B5-D0-G1 & HD 35928           & 0.53 & 6.9  & 1.06 & 10\,s$\times$32 \\
                & 2026-01-27 03:03 & A0-B2-D0-C1 & HD 35928           & 0.69 & 10.5 & 1.10 & 10\,s$\times$32 \\
2MASS J05281785 & 2025-10-18 08:08 & A0-B5-D0-G1 & HD 241352          & 0.42 & 8.0  & 1.11 & 30\,s$\times$12 \\
                & 2025-10-19 07:32 & A0-B5-D0-G1 & HD 241352          & 0.60 & 10.6 & 1.13 & 30\,s$\times$12 \\
                & 2026-01-27 01:34 & A0-B2-D0-C1 & HD 241352          & 0.79 & 8.9  & 1.11 & 30\,s$\times$12 \\
                & 2026-01-27 02:38 & A0-B2-D0-C1 & HD 241352          & 0.66 & 8.6  & 1.15 & 30\,s$\times$12 \\
\hline
HD 275877       & 2024-10-01 & S1-S2-E1-E2-W1-W2 & SAO 38272, HD 31534 & \dots & \dots & \dots & 10 files$^{(b)}$ \\
HIP 3401        & 2024-10-01 & S1-S2-E1-E2-W1-W2 & SAO 38272           & \dots & \dots & \dots & 8 files \\
\hline
\end{tabular}
\tablefoot{GRAVITY observations (upper block) were taken in single-field, combined-polarisation mode at medium spectral resolution ($R \approx 500$) under programme 116.28Z9; TPL START is the start time of the observing template (header keyword ESO TPL START) and identifies each observation uniquely in the ESO archive; A0-B5-D0-G1 and A0-B2-D0-C1 are the Medium and Small AT configurations, and seeing, coherence time, and airmass are the means of the start and end values recorded in the headers. CHARA observations (lower block) were taken on a single night under programme 2024B-675058 with all six telescopes, MIRC-X in the H band and MYSTIC in the K band (prism, $R \approx 49$); the CHARA data products do not record seeing or coherence time. Calibrator angular diameters are given in Table~\ref{tab:obs_log}. $^{(a)}$ Excluded from the analysis: the fibre was positioned on the nearby star HD~241352 (Sect.~\ref{sec:results_geometric}). $^{(b)}$ MIRC-X (H band) and MYSTIC (K band).}
}
\end{table*}

\section{\texorpdfstring{Br$\gamma$}{Brg} line spectra and fits}
\label{app:brg}

\begin{figure}[!h]
\centering
\includegraphics[width=\columnwidth]{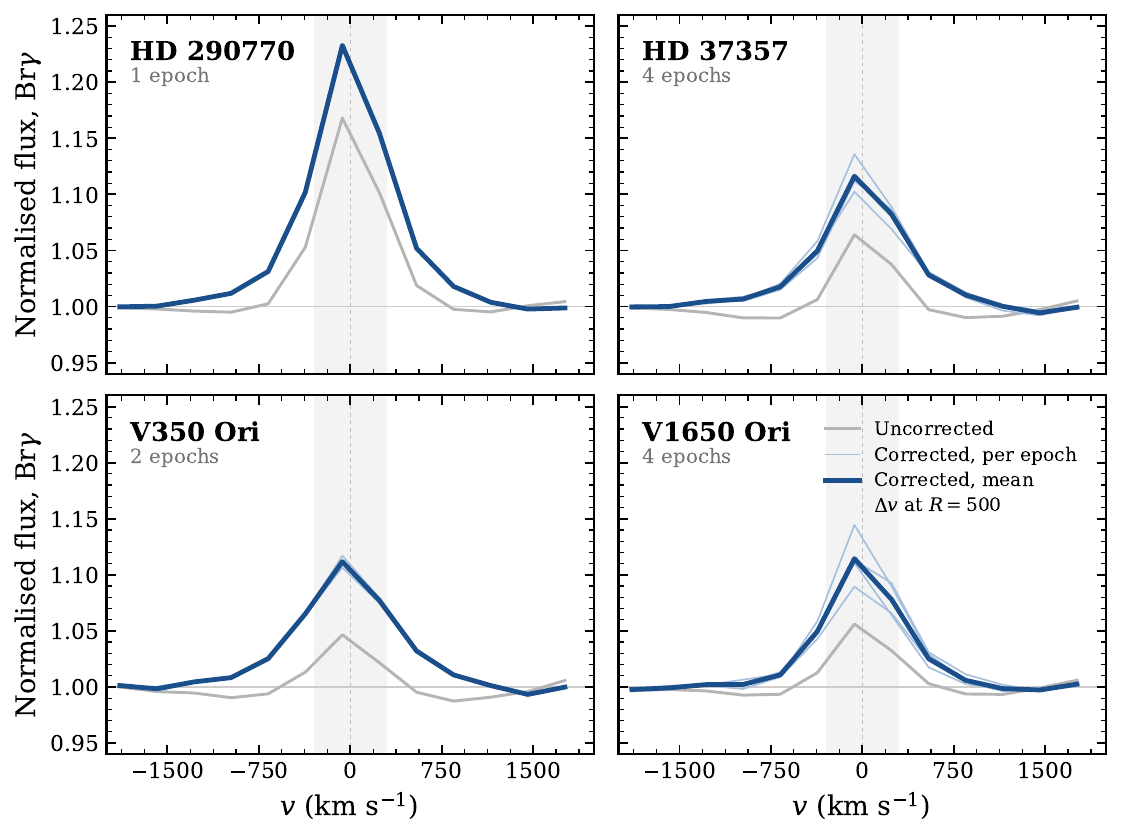}
\caption{\rev{K-band flux spectra around Br$\gamma$ for the four targets with net line emission, on a velocity axis. Grey: science spectrum divided by the calibrator spectrum of the same beam, averaged over beams and epochs. Light blue: the same after correction for the stellar photosphere (PHOENIX template at the stellar $T_\mathrm{eff}$, convolved to $R = 500$ and weighted by the stellar flux fraction), one line per epoch. Dark blue: mean of the corrected epochs. The shaded band marks one spectral resolution element. Each spectrum is normalised to a second-order polynomial fitted to the continuum at $|v| > 1500$\,km\,s$^{-1}$. The emission is confined to the central resolution element in all four targets and is present in every beam and epoch.}}
\label{fig:brg_spectra}
\end{figure}

\begin{figure}
\centering
\includegraphics[width=\columnwidth]{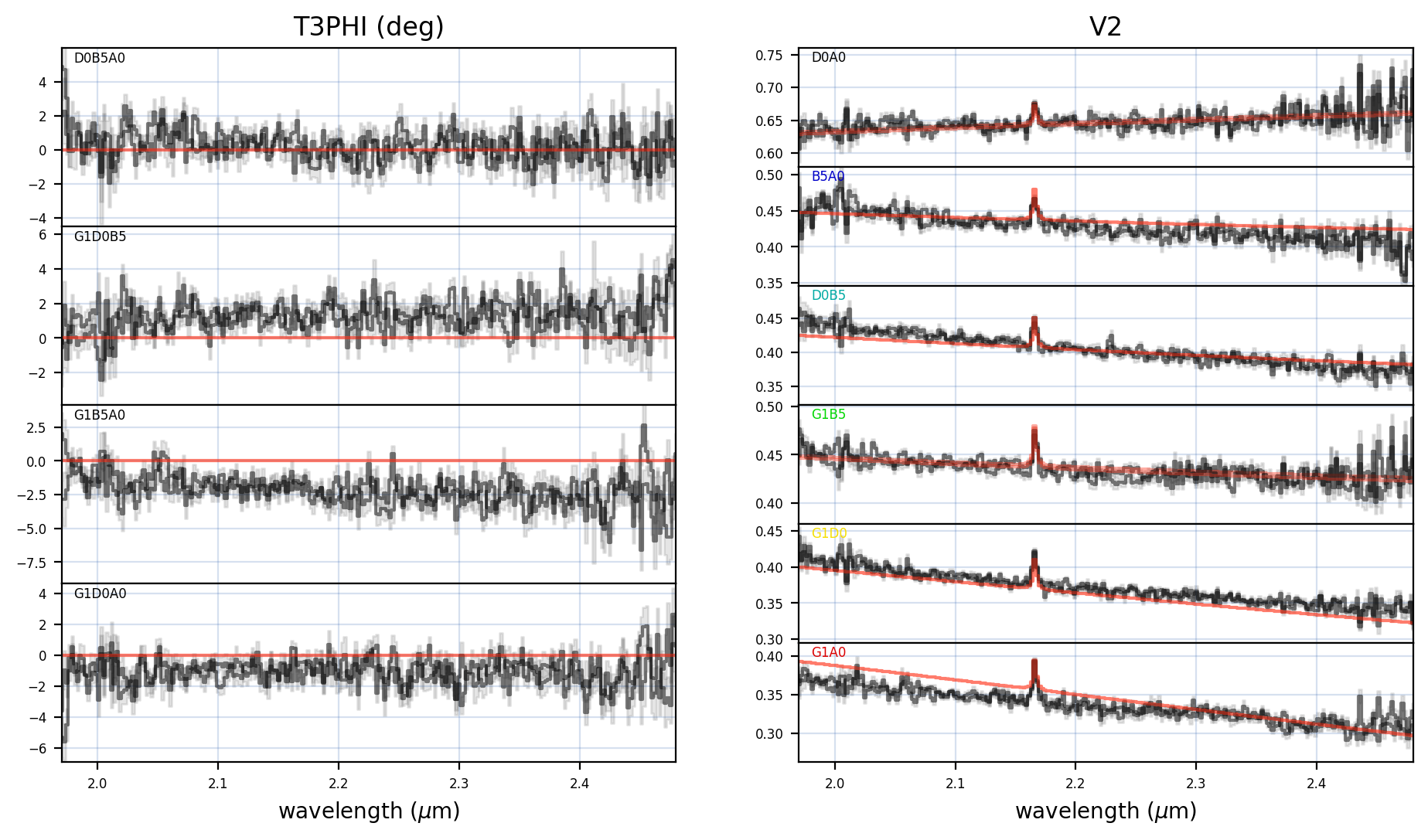}
\caption{Br$\gamma$ line modelling for HD~290770. Closure phases (left) and squared visibilities (right) against wavelength; black lines are the data, red the best-fit model. The line produces a clear increase in $V^{2}$ relative to the continuum, indicating that the line-emitting region ($0.33$\,au) is more compact than the dust continuum disk ($2.74$\,au).}
\label{fig:brg_hd290770}
\end{figure}

\begin{figure*}
\centering
\includegraphics[width=0.92\textwidth]{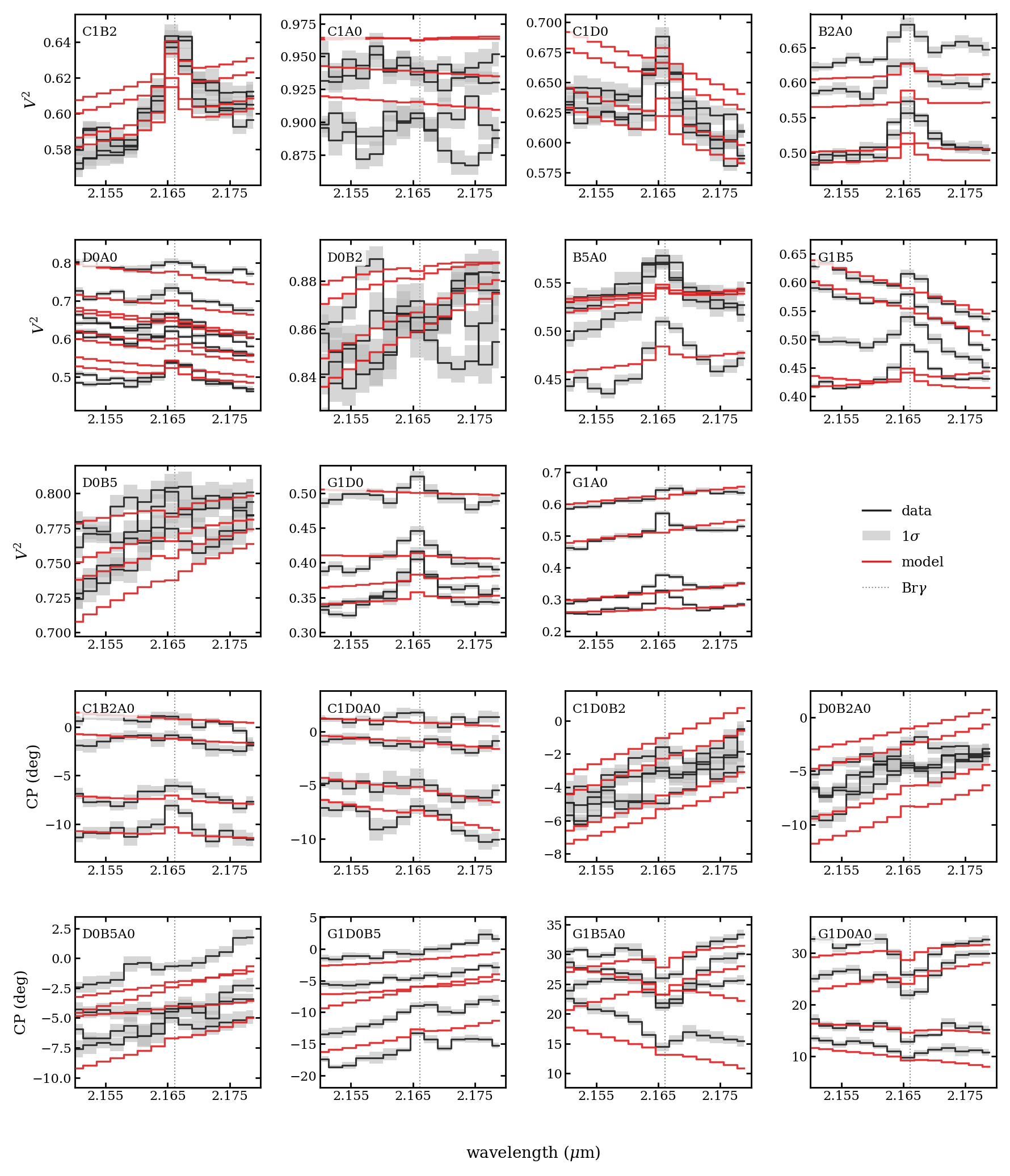}
\caption{Br$\gamma$ line fit for HD~37357 over the $2.15$--$2.18\,\mu$m window used in the fit. \revb{Each panel shows one baseline (squared visibilities, top three rows) or one closure triangle (closure phases, bottom two rows), with all four epochs overlaid; panels are labelled by the station names.} Data are shown in black with their $1\sigma$ range in grey, the best-fit model in red, and the dotted line marks the Br$\gamma$ wavelength. The line raises $V^2$ on every baseline and leaves the closure phases nearly unchanged, as expected for a line component centred on the primary; placing it on the secondary gives a worse fit and an unphysical negative line amplitude (Sect.~\ref{sec:results_brg}).}
\label{fig:brg_hd37357}
\end{figure*}

\rev{Figure~\ref{fig:brg_spectra} shows the K-band flux spectra around Br$\gamma$ of the four targets with net line emission, after calibrator division and photospheric correction (Sect.~\ref{sec:results_brg}).} Figures~\ref{fig:brg_hd290770} and \ref{fig:brg_hd37357} show the interferometric observables across the line for the two targets in which the emission is spatially resolved, together with the best-fit model described in Sect.~\ref{sec:brg_modeling}. The fitted parameters are given in Table~\ref{tab:brg_params}.

\section{V1650 Ori \rev{inner-disk brightening event}}
\label{app:dipper}

\begin{figure*}
\centering
\includegraphics[width=0.48\textwidth]{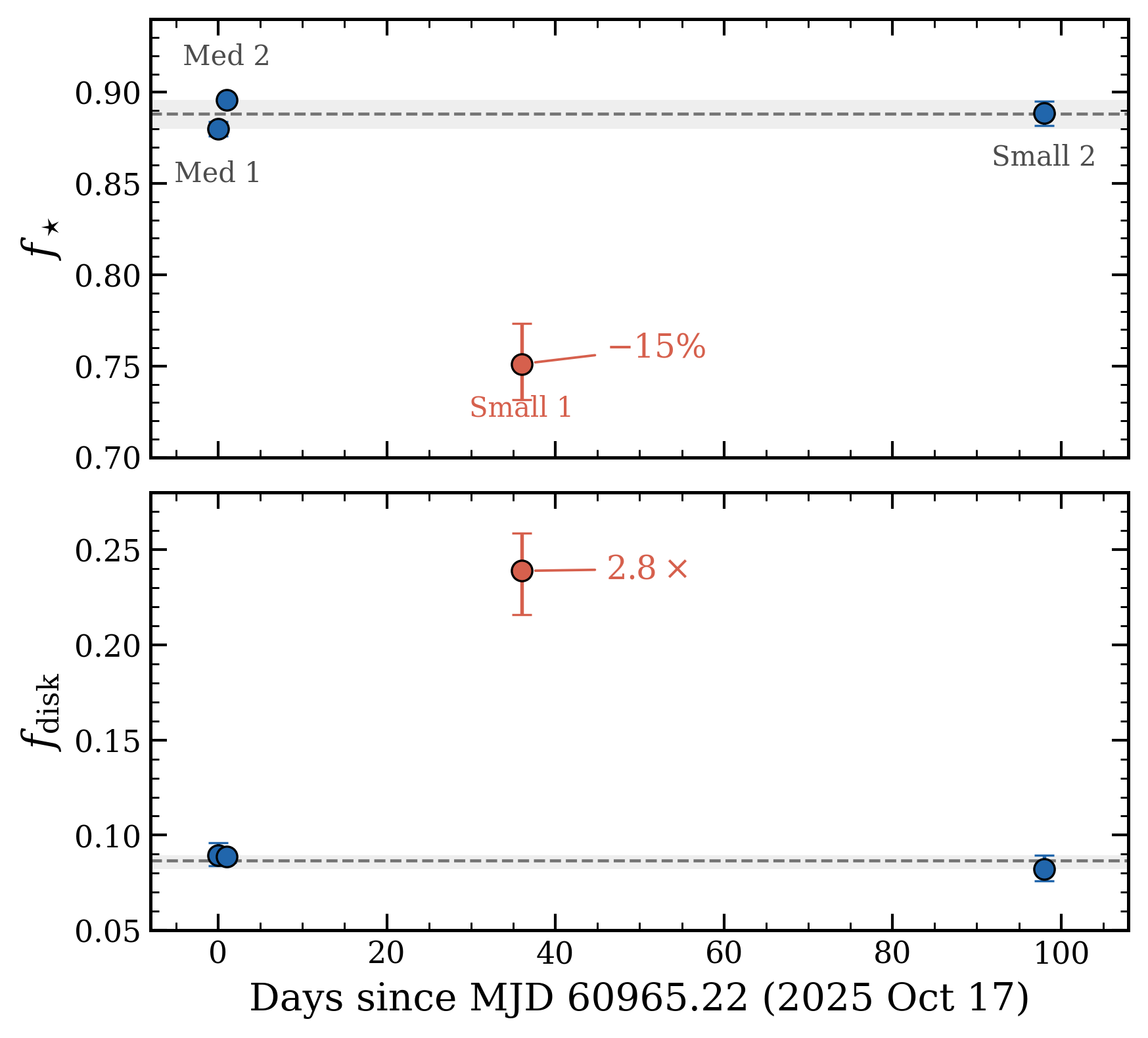}
\hfill
\includegraphics[width=0.48\textwidth]{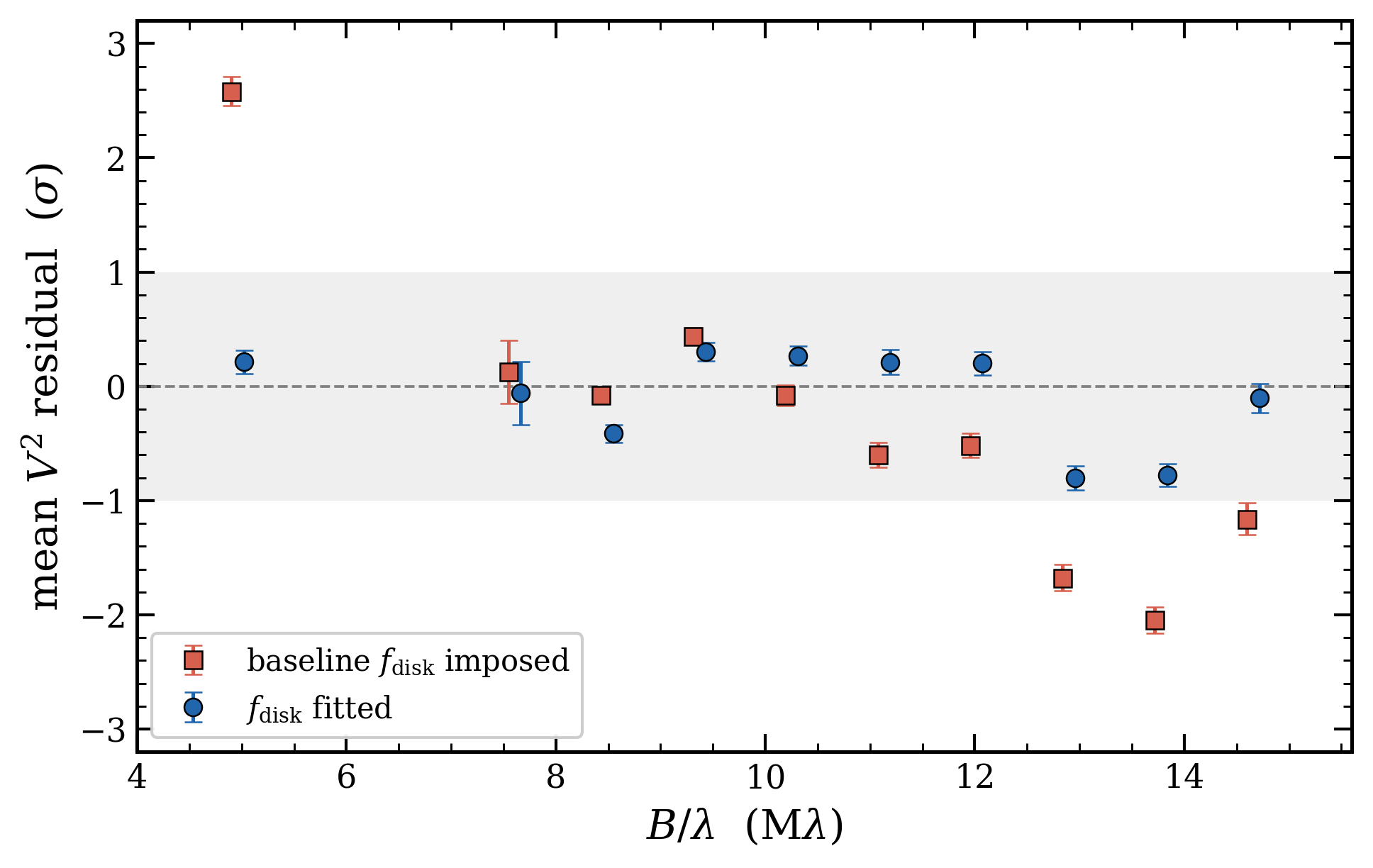}
\caption{Left: interferometric detection of \rev{an inner-disk brightening event} in V1650~Ori, showing the normalised K-band stellar flux fraction $f_{\star}$ (top) and disk flux fraction $f_\mathrm{disk}$ (bottom) against time. The dashed line marks the mean of the three quiescent epochs and the grey band their spread. At $+36$ days the \rev{normalised} stellar fraction drops by $15$\% and the disk fraction rises by a factor of $2.8$, returning to its earlier values by $+98$ days. Right: test of whether the quiescent flux fractions can describe the \rev{brightening} epoch, showing the mean $V^{2}$ residual in units of the measurement uncertainty, binned in spatial frequency. Red squares are the fit with $f_\mathrm{disk}$ fixed to its quiescent value, running from $+2.6\sigma$ to $-2.0\sigma$; blue circles are the fit with $f_\mathrm{disk}$ free, staying within the grey $\pm1\sigma$ band. The reduced $\chi^{2}$ falls from $2.94$ to $2.36$.}
\label{fig:v1650ori_dipper}
\end{figure*}

Table~\ref{tab:v1650ori_epochs} lists the epoch-by-epoch fit parameters for the \rev{brightening} event in V1650~Ori described in Sect.~\ref{sec:v1650ori}, and Fig.~\ref{fig:v1650ori_dipper} shows the flux fractions against time together with the test of whether the quiescent fractions can describe the \rev{brightening} epoch.

\begin{table}
\caption{V1650~Ori per-epoch flux fractions.}
\label{tab:v1650ori_epochs}
\centering
\small
\setlength{\tabcolsep}{3pt}
\begin{tabular}{lccccc}
\hline\hline
Epoch & $\Delta t$ & $f_{\star}$ & $f_\mathrm{disk}$ & $f_\mathrm{halo}$ & $\chi^{2}_\mathrm{r}$ \\
 & (d) & & & & \\
\hline
Med 1   &   0 & $0.880\pm0.004$ & $0.089^{+0.007}_{-0.005}$ & $0.030\pm0.002$ & 2.27 \\[2pt]
Med 2   &  +1 & $0.896\pm0.002$ & $0.089^{+0.002}_{-0.003}$ & $0.016\pm0.002$ & 2.38 \\[2pt]
Small 1 & +36 & $0.751^{+0.022}_{-0.020}$ & $0.239^{+0.020}_{-0.023}$ & $0.010\pm0.002$ & 2.36 \\[2pt]
Small 2 & +98 & $0.889\pm0.007$ & $0.082^{+0.008}_{-0.006}$ & $0.029\pm0.001$ & 2.33 \\
\hline
\end{tabular}
\tablefoot{Epochs are 2025-10-17, 2025-10-18, 2025-11-22 and 2026-01-23; $\Delta t$ is measured from the first. Disk geometry fixed to the combined best-fit values (FWHM $= 2.808$\,mas, $i = 36.7^\circ$, PA $= -80.1^\circ$, SPX $= 3.78$); only the disk and halo flux fractions were free. Within each configuration pair the epochs were restricted to a common range of spatial frequencies ($8.68$--$38.57$\,M$\lambda$ for MED, $4.52$--$15.12$\,M$\lambda$ for SMALL). Uncertainties are the 16th and 84th percentiles of 200 bootstrap realisations, normalised so that $f_{\star} + f_\mathrm{disk} + f_\mathrm{halo} = 1$ in each realisation. The Small~1 epoch shows the \rev{brightening} event.}
\end{table}

\section{Individual PMOIRED fits}
\label{app:individual}

\begin{figure*}[!hb]
\centering
\includegraphics[width=0.62\textwidth]{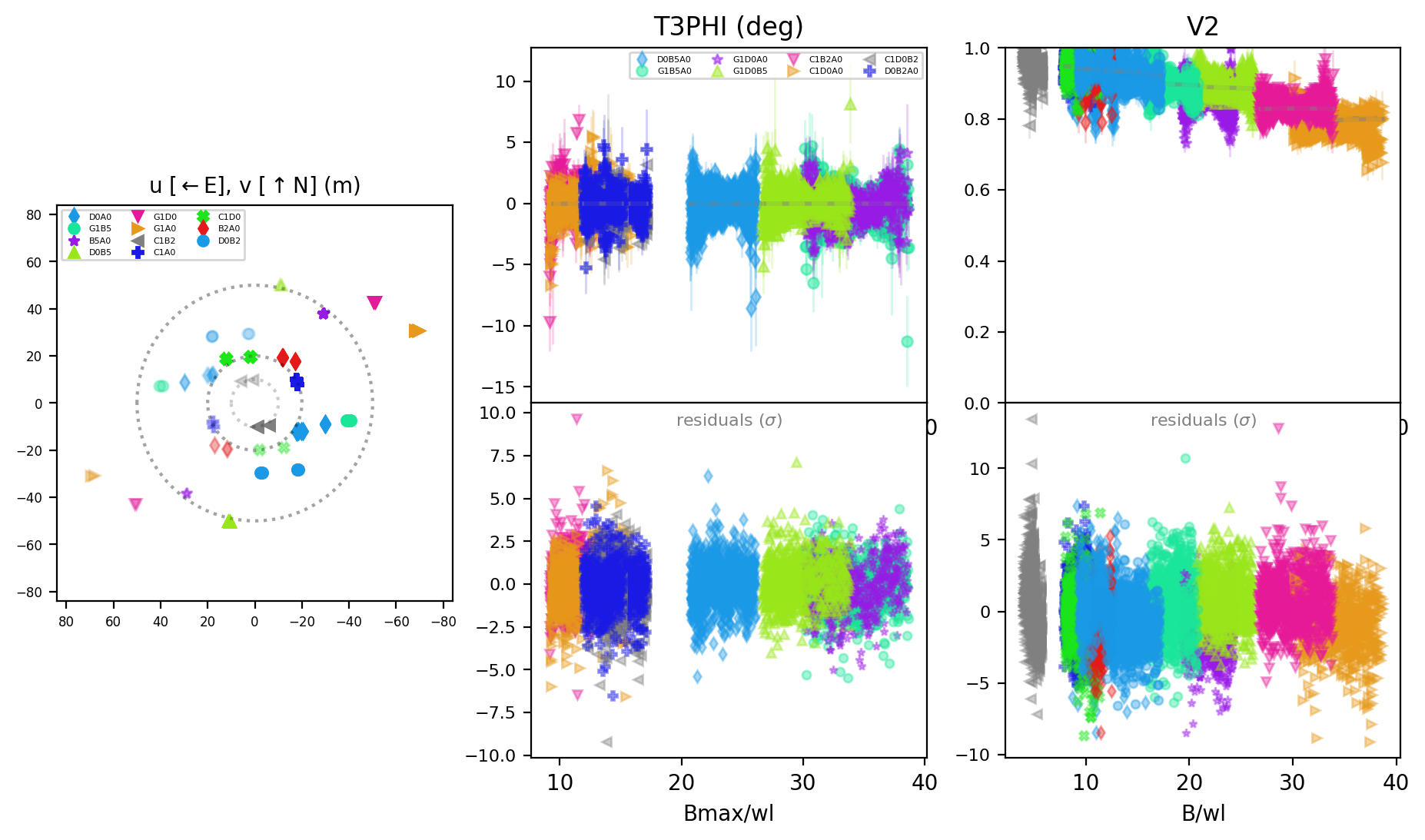}
\hfill
\includegraphics[width=0.36\textwidth]{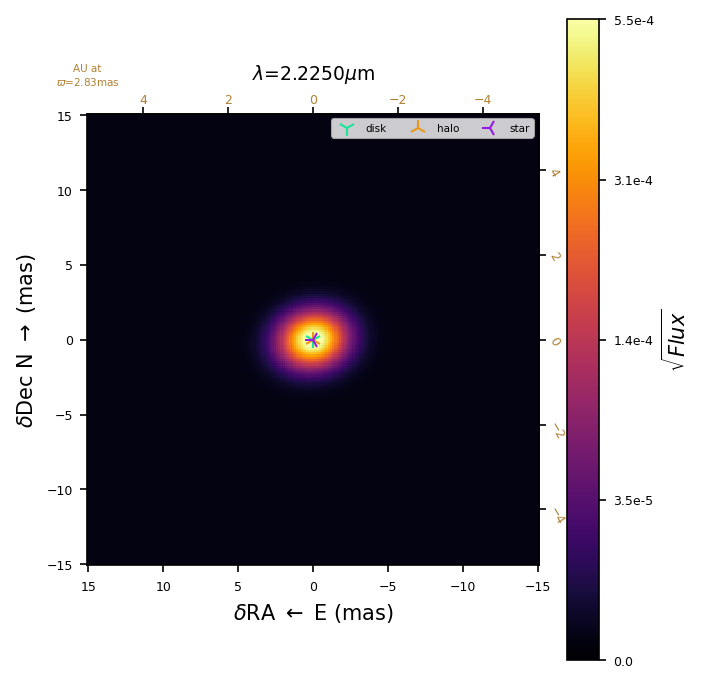}
\caption{V1650~Ori (Gauss+SPX+halo, all four epochs combined). See Appendix~\ref{app:dipper} for the per-epoch analysis of the \rev{brightening event}.}
\label{fig:app_v1650ori}
\end{figure*}

\begin{figure*}
\centering
\includegraphics[width=0.62\textwidth]{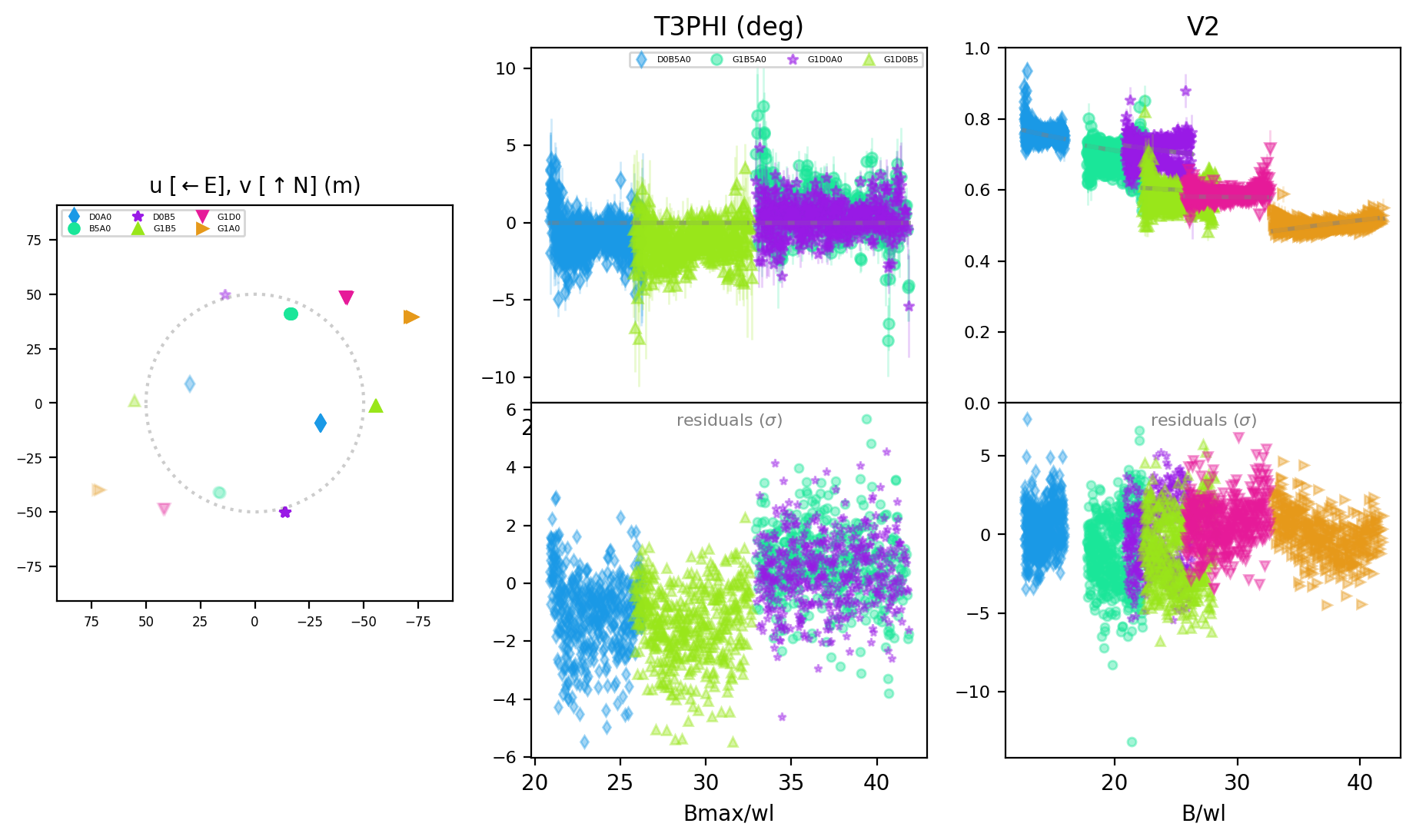}
\hfill
\includegraphics[width=0.36\textwidth]{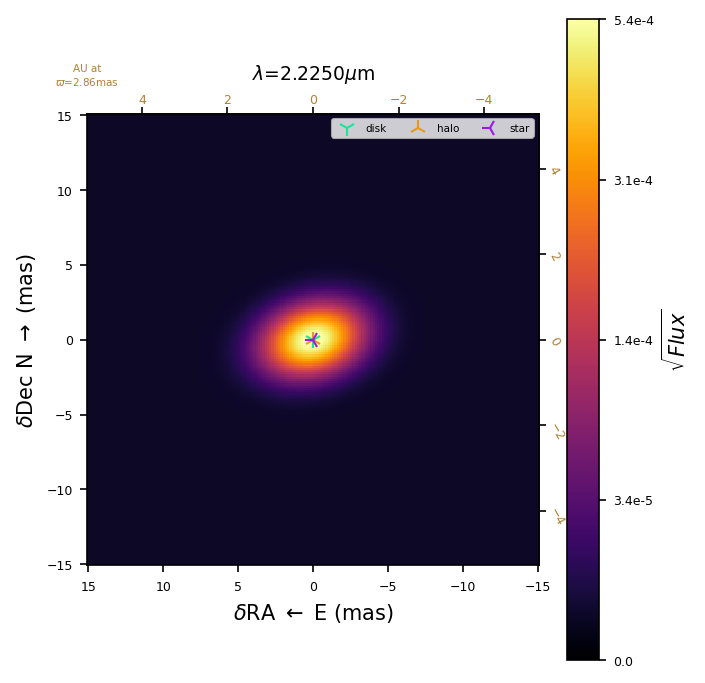}
\caption{HD~37411 (Gauss+SPX+halo).}
\label{fig:app_hd37411}
\end{figure*}

\begin{figure*}
\centering
\includegraphics[width=0.62\textwidth]{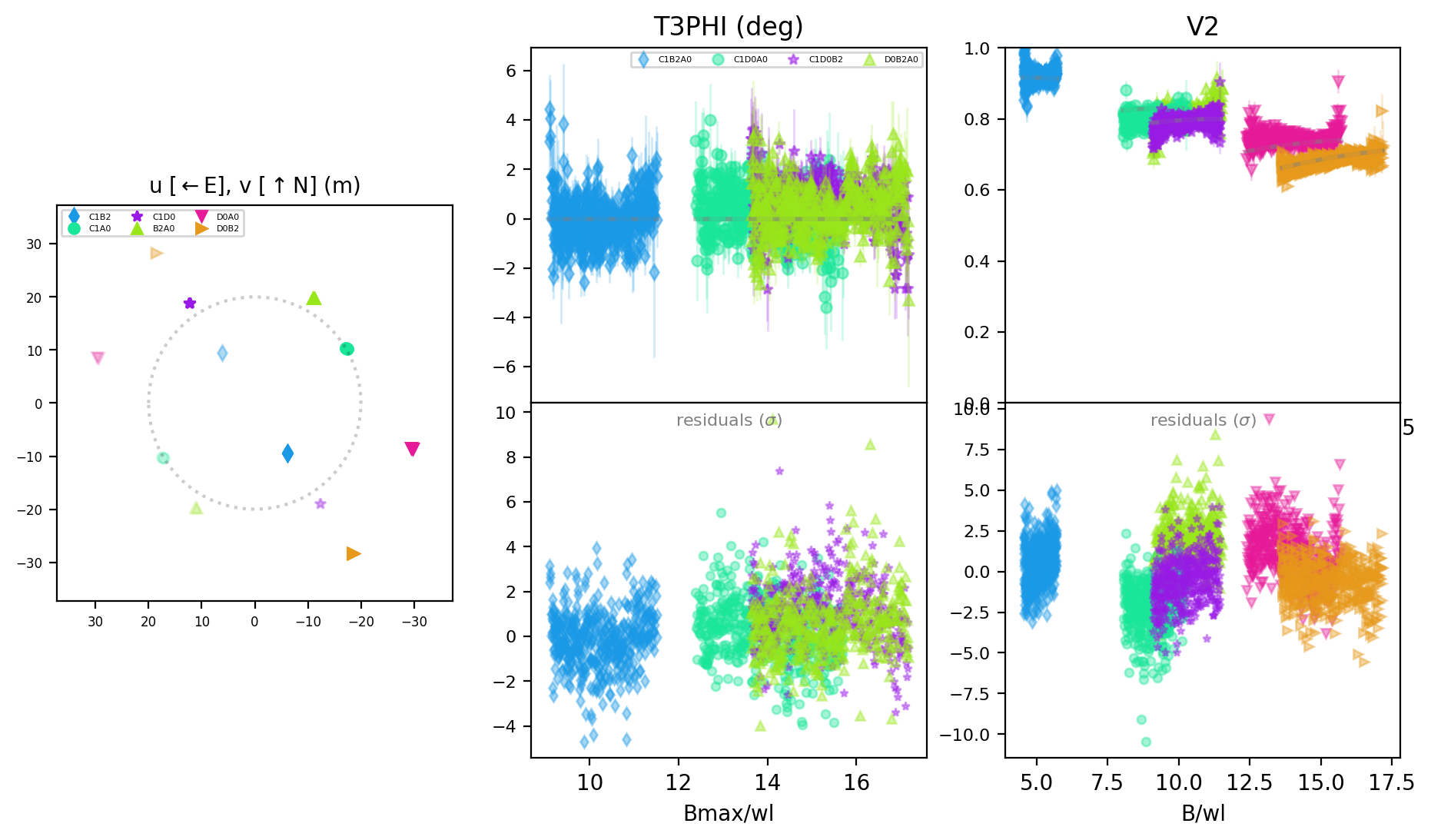}
\hfill
\includegraphics[width=0.36\textwidth]{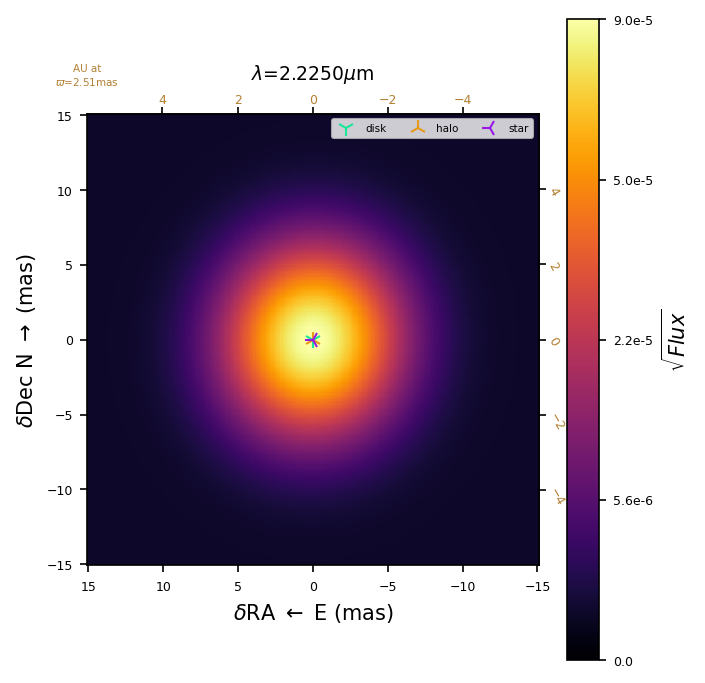}
\caption{Parenago~2649 (Gauss+SPX+halo).}
\label{fig:app_parenago2649}
\end{figure*}

\begin{figure*}
\centering
\includegraphics[width=0.62\textwidth]{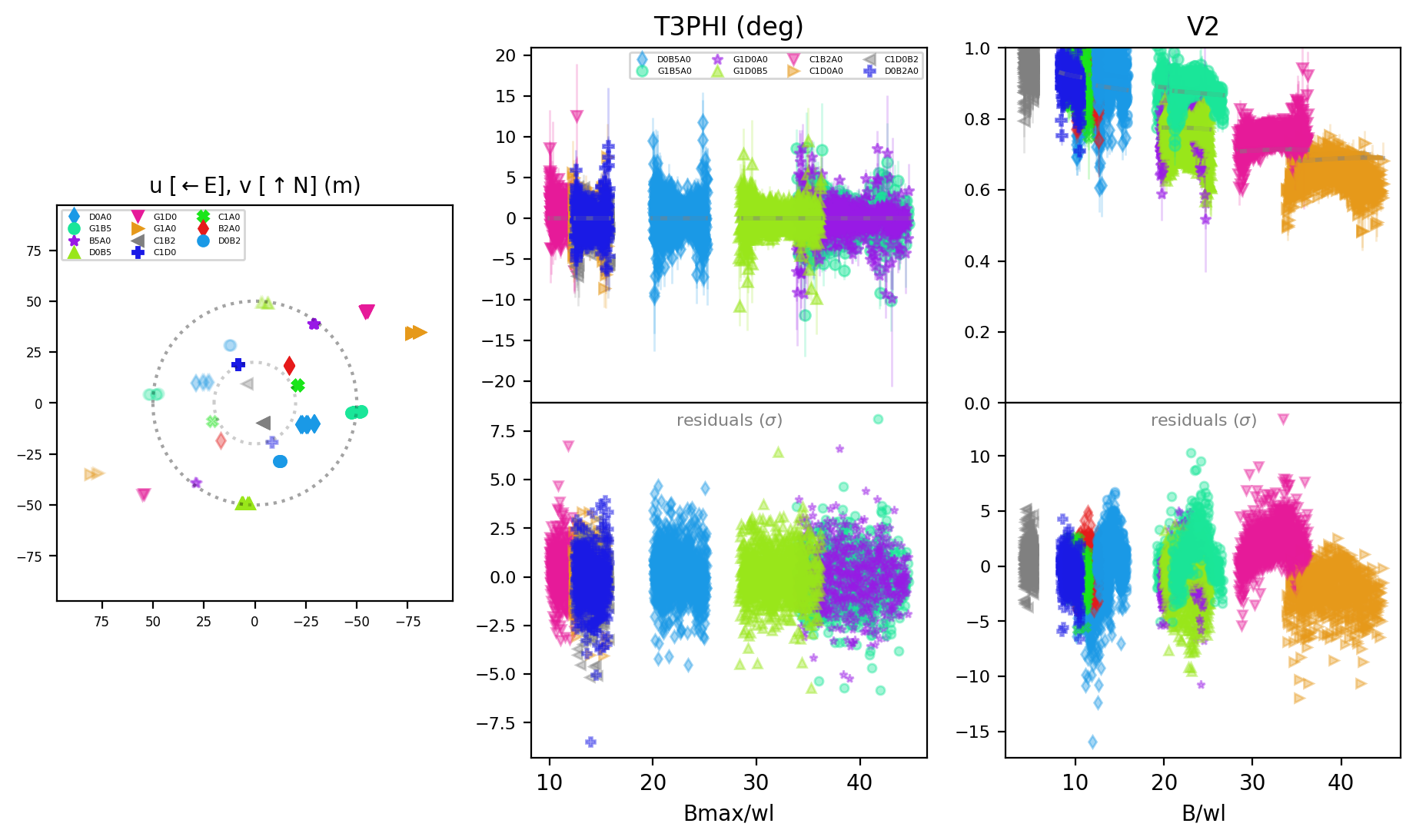}
\hfill
\includegraphics[width=0.36\textwidth]{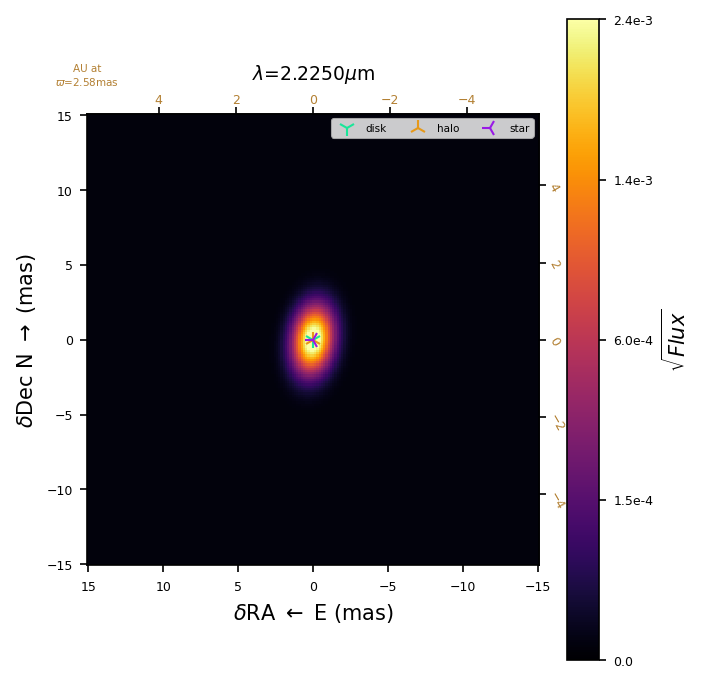}
\caption{RY~Ori (Gauss+SPX+halo, SPX fixed at 6).}
\label{fig:app_ryori}
\end{figure*}

\begin{figure*}
\centering
\includegraphics[width=0.62\textwidth]{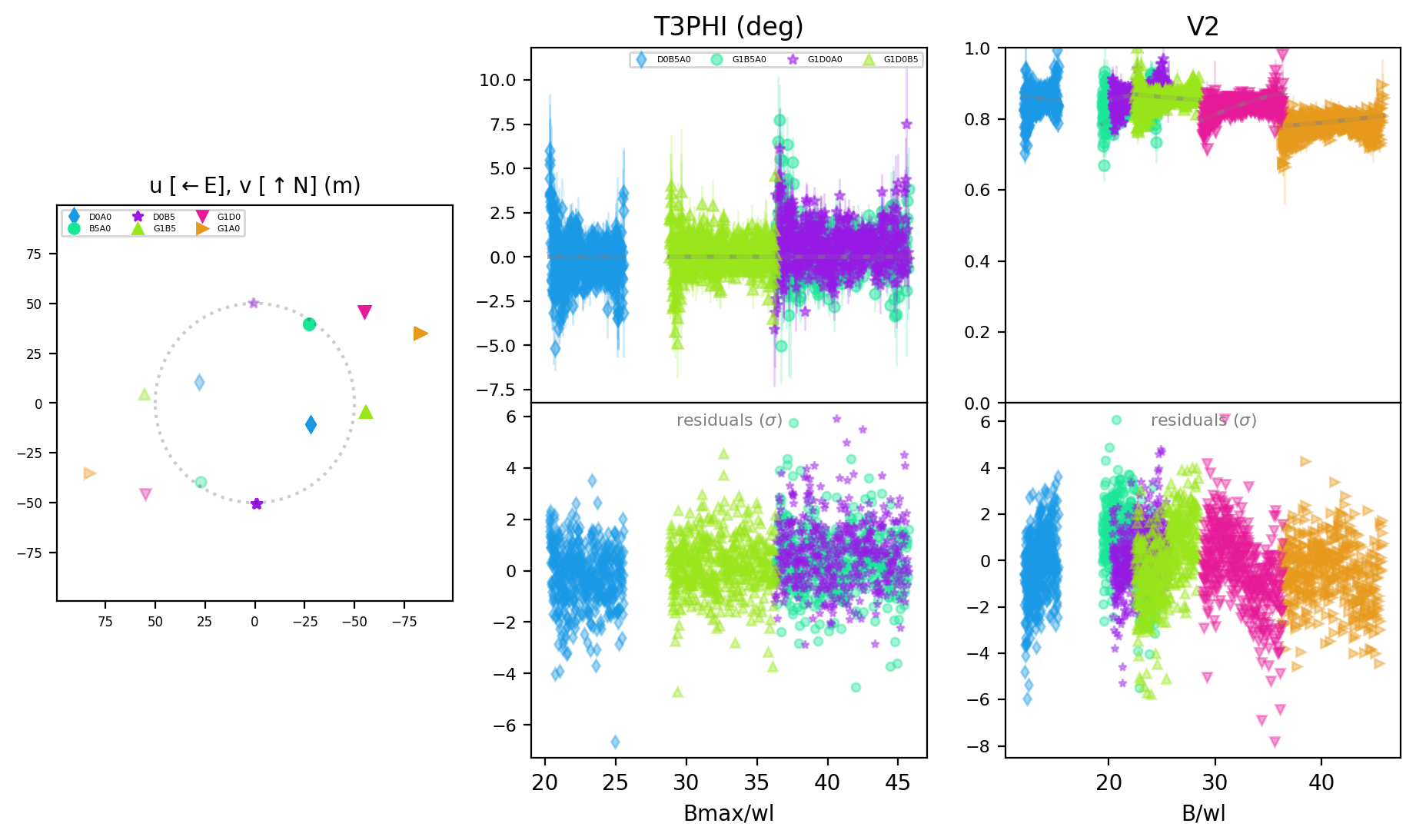}
\hfill
\includegraphics[width=0.36\textwidth]{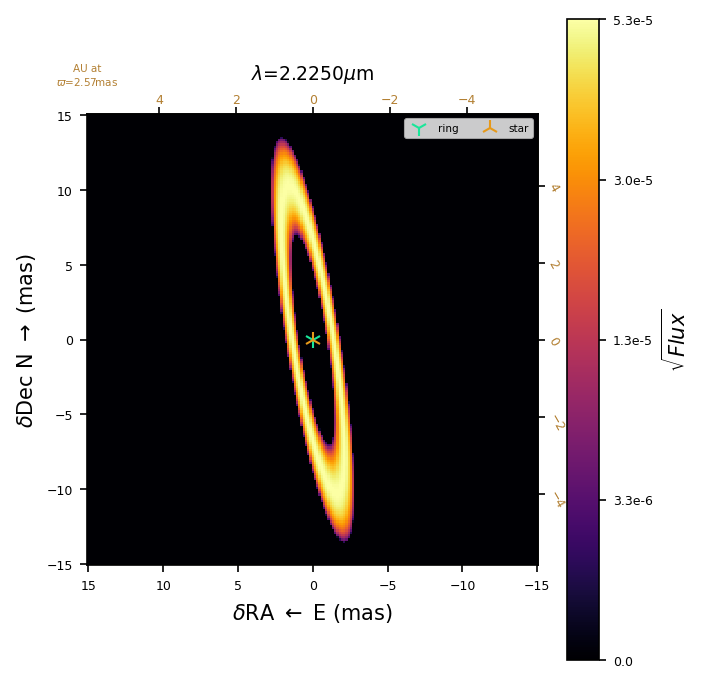}
\caption{Brun~216 (Ring+SPX, $i = 82.4^\circ$).}
\label{fig:app_brun216}
\end{figure*}

\begin{figure*}
\centering
\includegraphics[width=0.62\textwidth]{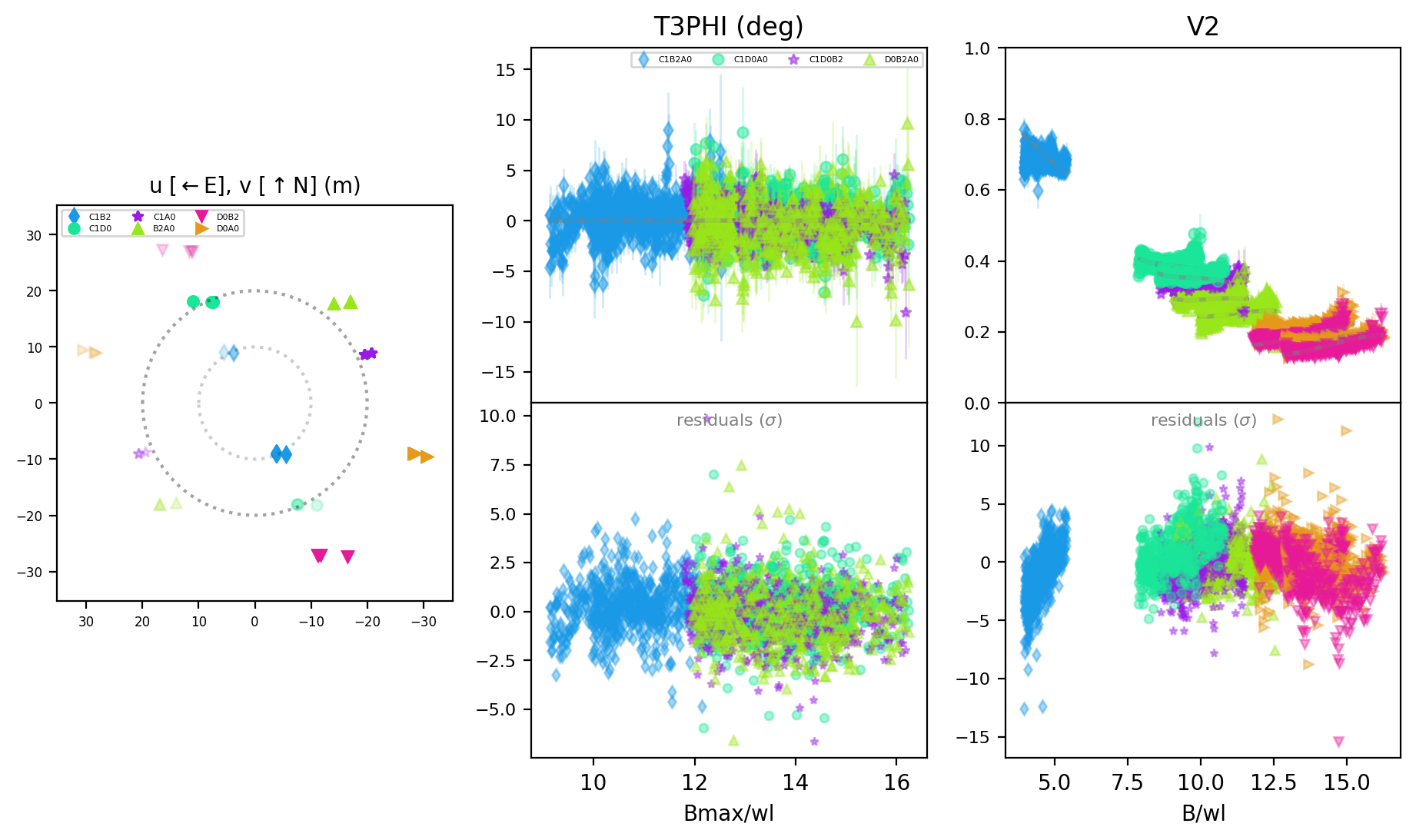}
\hfill
\includegraphics[width=0.36\textwidth]{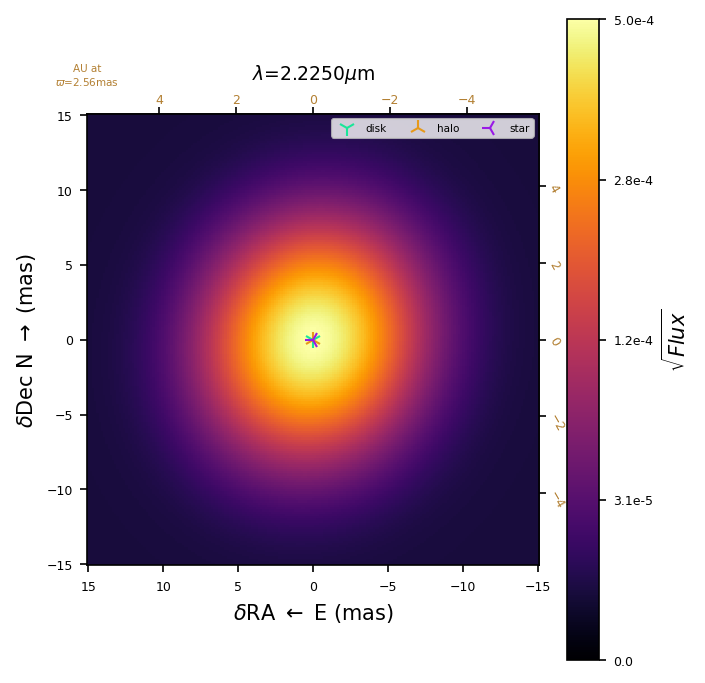}
\caption{HD~287823 (Gauss+SPX+halo, $f_{\star}$ fixed from $J$--$K$ SED).}
\label{fig:app_hd287823}
\end{figure*}

\begin{figure*}
\centering
\includegraphics[width=0.62\textwidth]{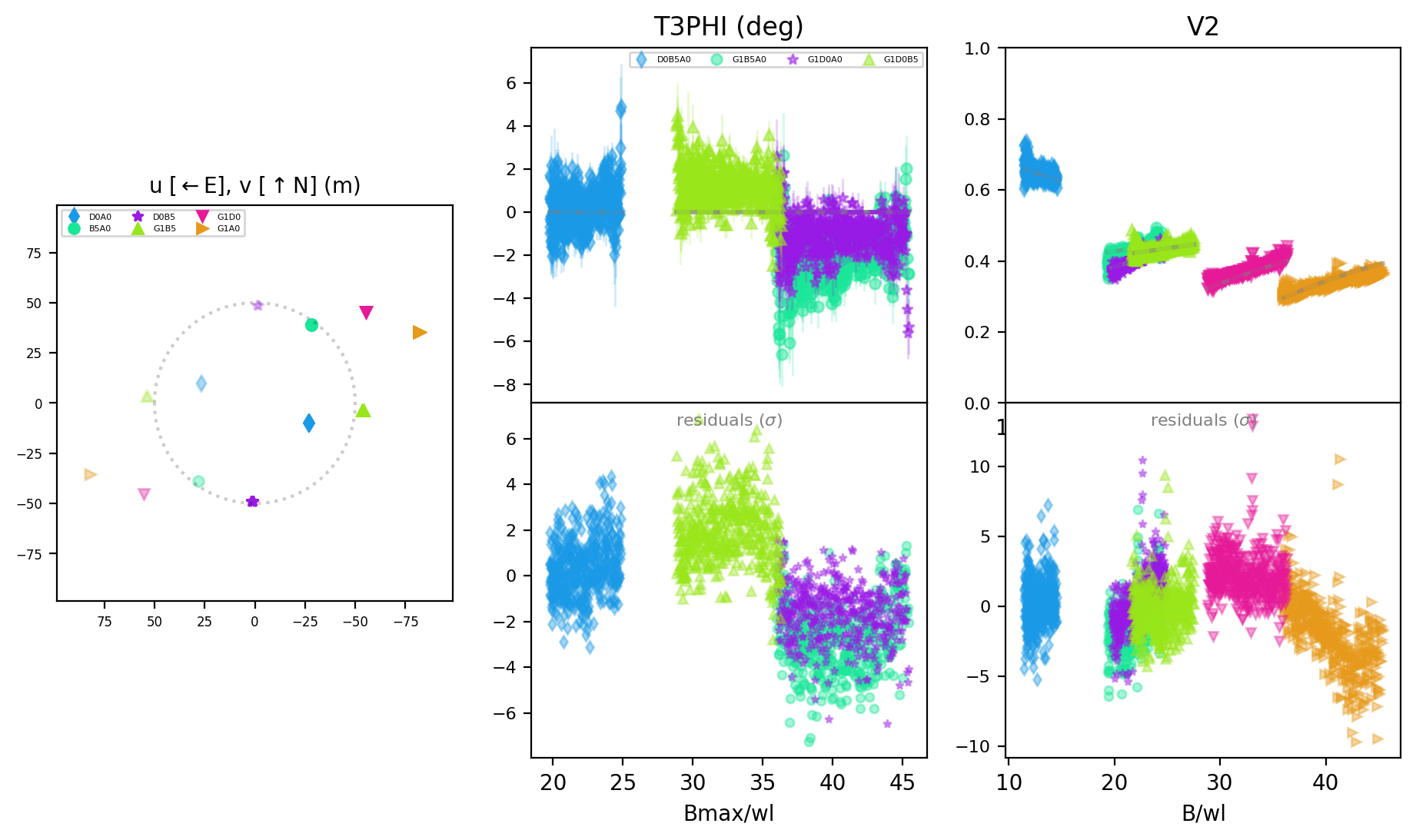}
\hfill
\includegraphics[width=0.36\textwidth]{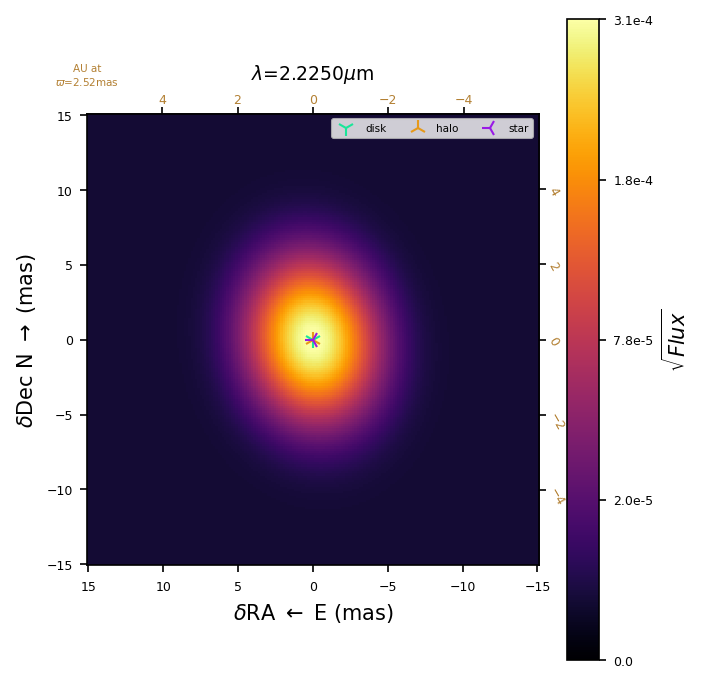}
\caption{HD~290770 (Gauss+SPX+halo). See Appendix~\ref{app:brg} for the Br$\gamma$ analysis.}
\label{fig:app_hd290770}
\end{figure*}

\begin{figure*}
\centering
\includegraphics[width=0.62\textwidth]{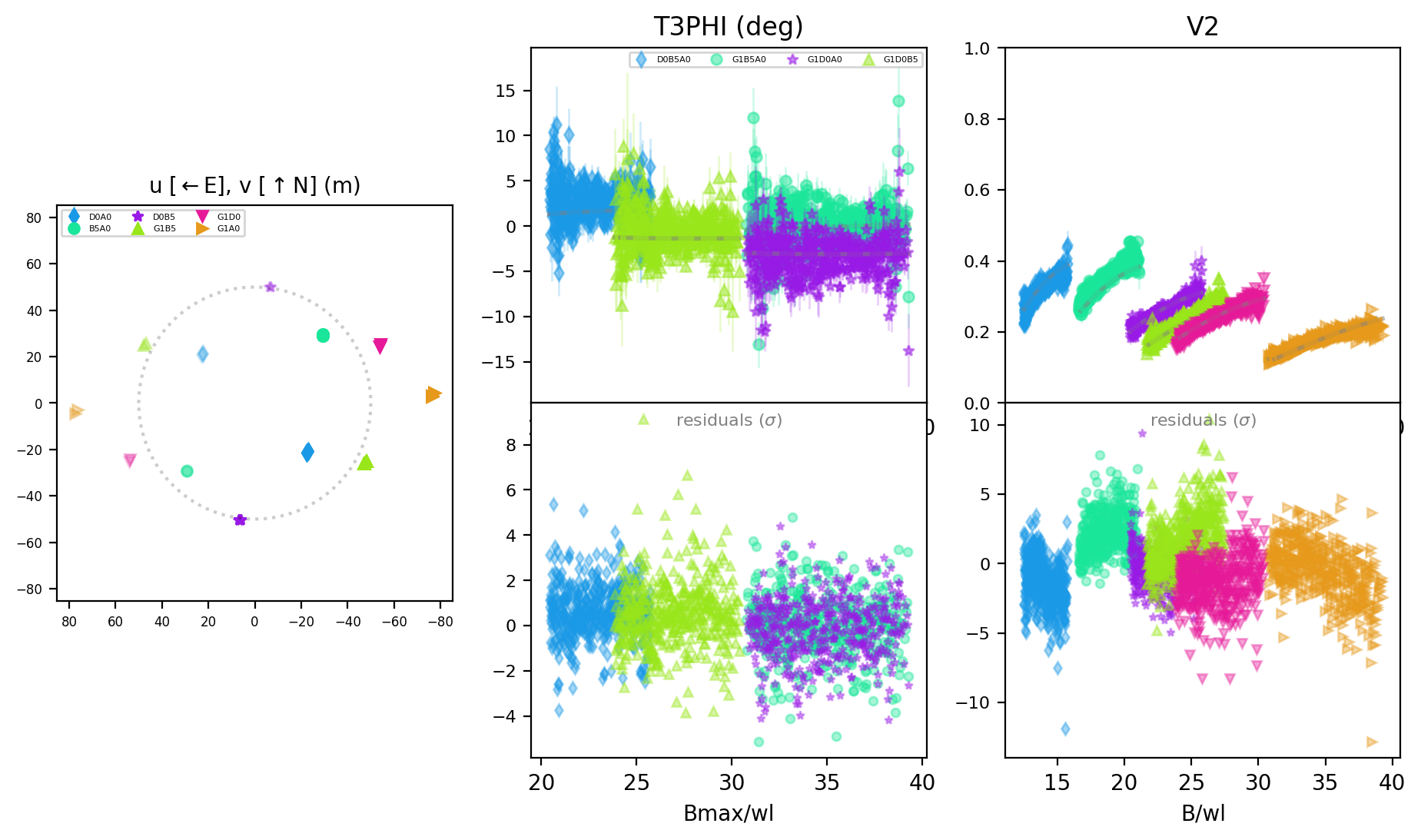}
\hfill
\includegraphics[width=0.36\textwidth]{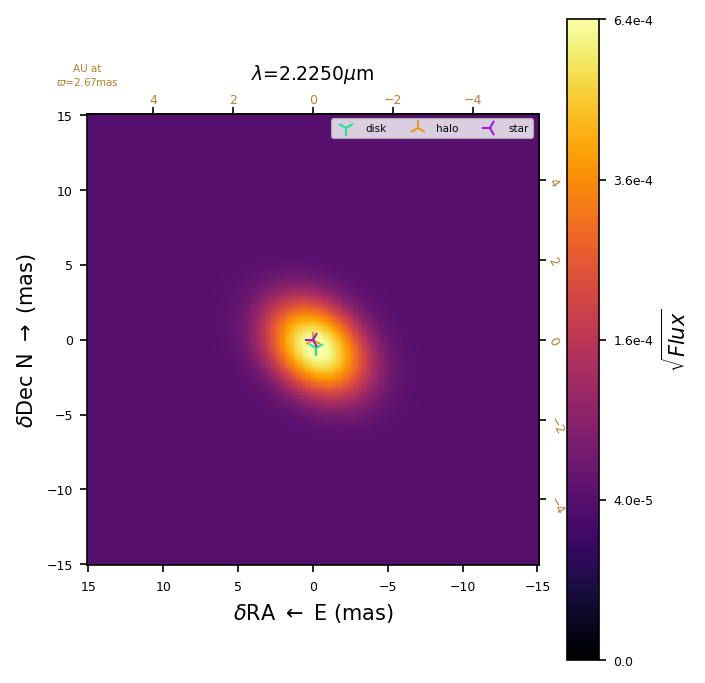}
\caption{HD~68695 (Gauss+SPX+halo+offset, disk centroid offset $0.59$\,mas).}
\label{fig:app_hd68695}
\end{figure*}

\begin{figure*}
\centering
\includegraphics[width=0.62\textwidth]{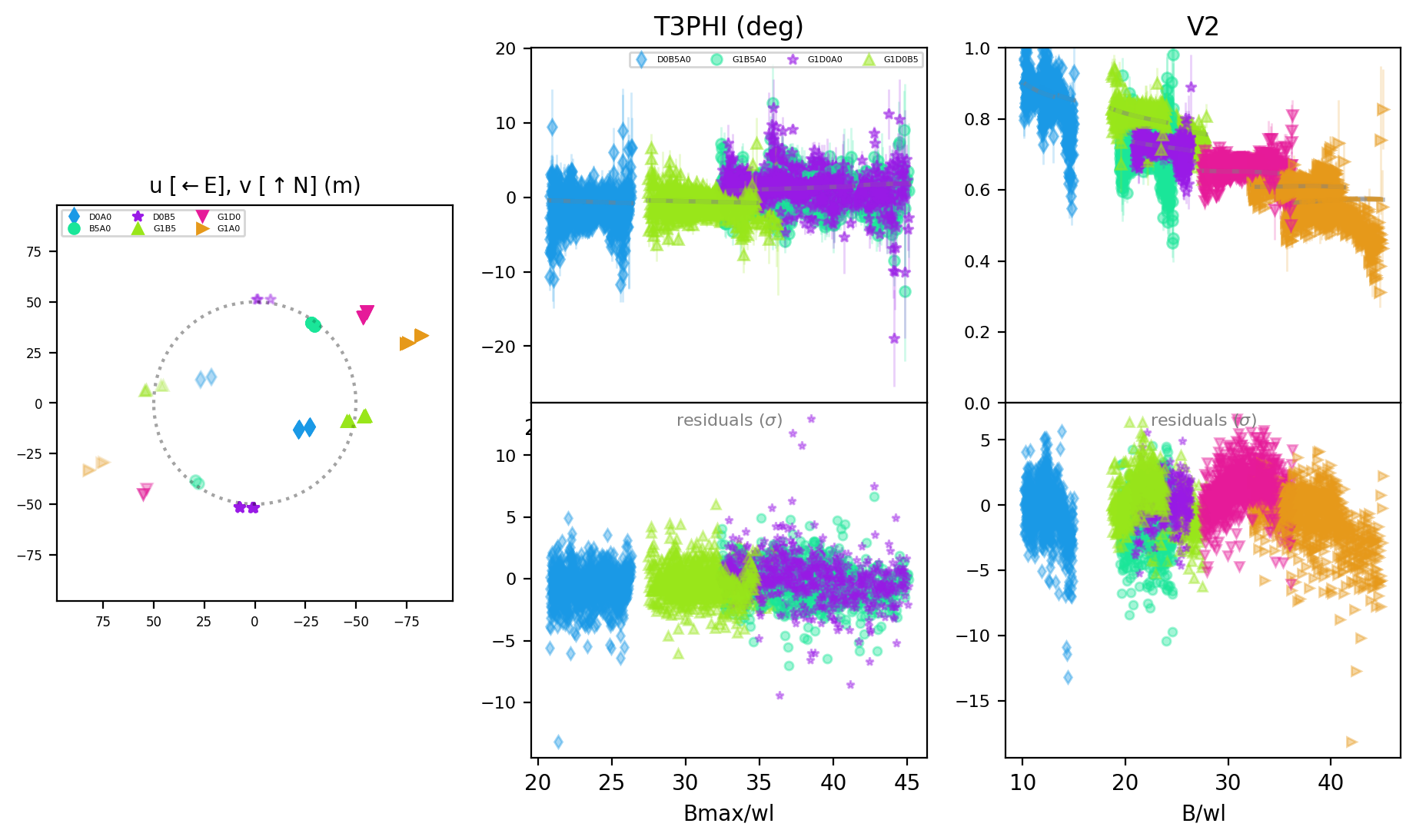}
\hfill
\includegraphics[width=0.36\textwidth]{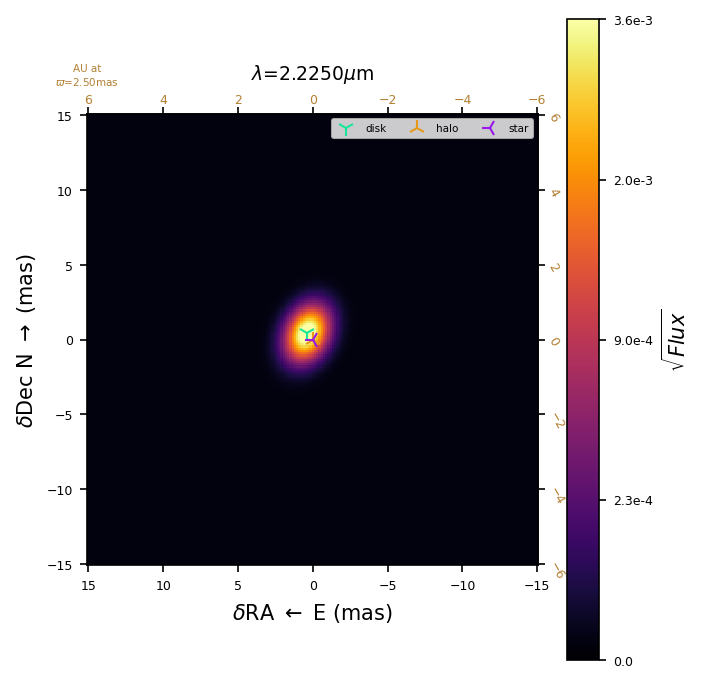}
\caption{V350~Ori (Gauss+SPX+halo+offset, disk centroid offset $0.56$\,mas).}
\label{fig:app_v350ori}
\end{figure*}

\begin{figure*}
\centering
\includegraphics[width=0.62\textwidth]{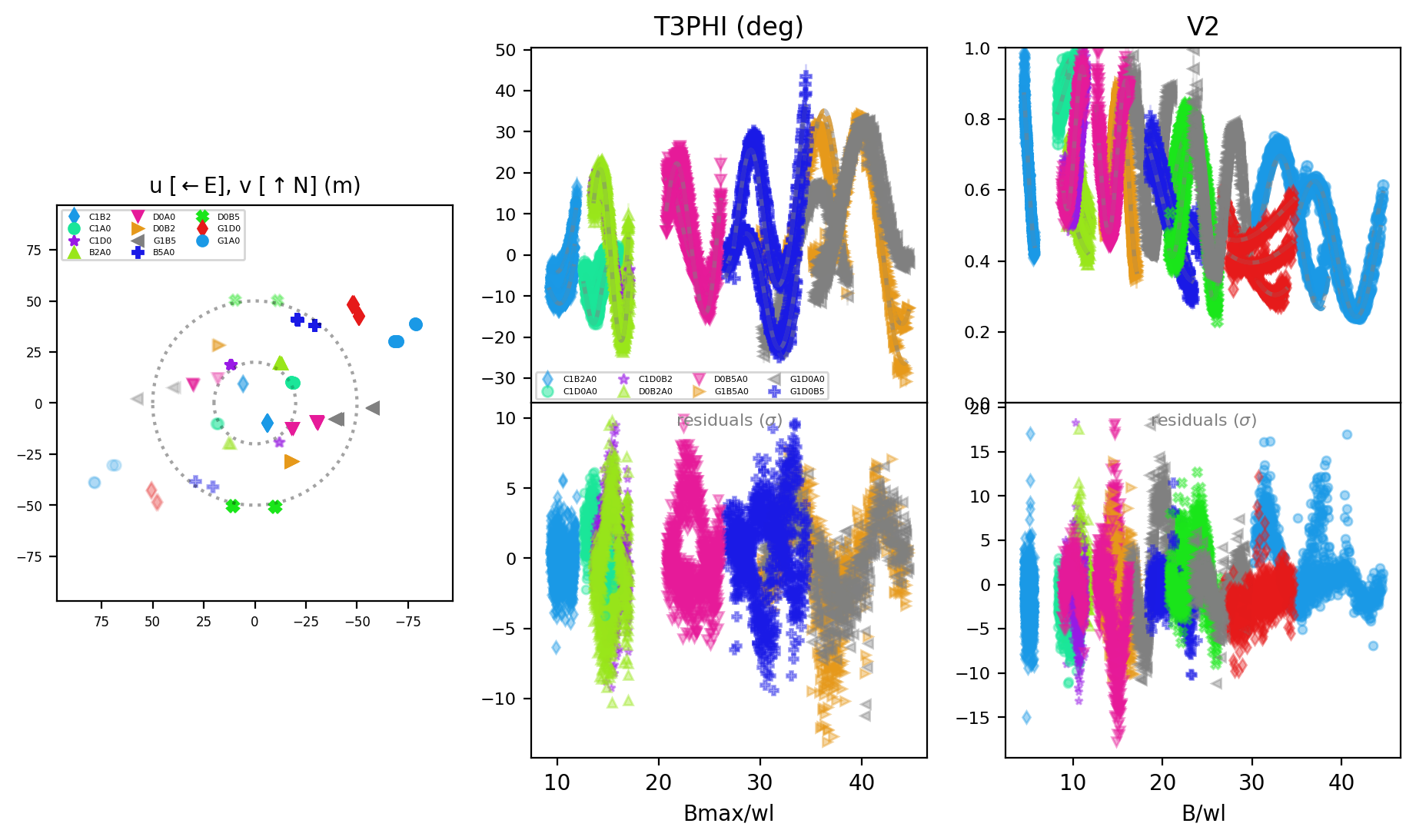}
\hfill
\includegraphics[width=0.36\textwidth]{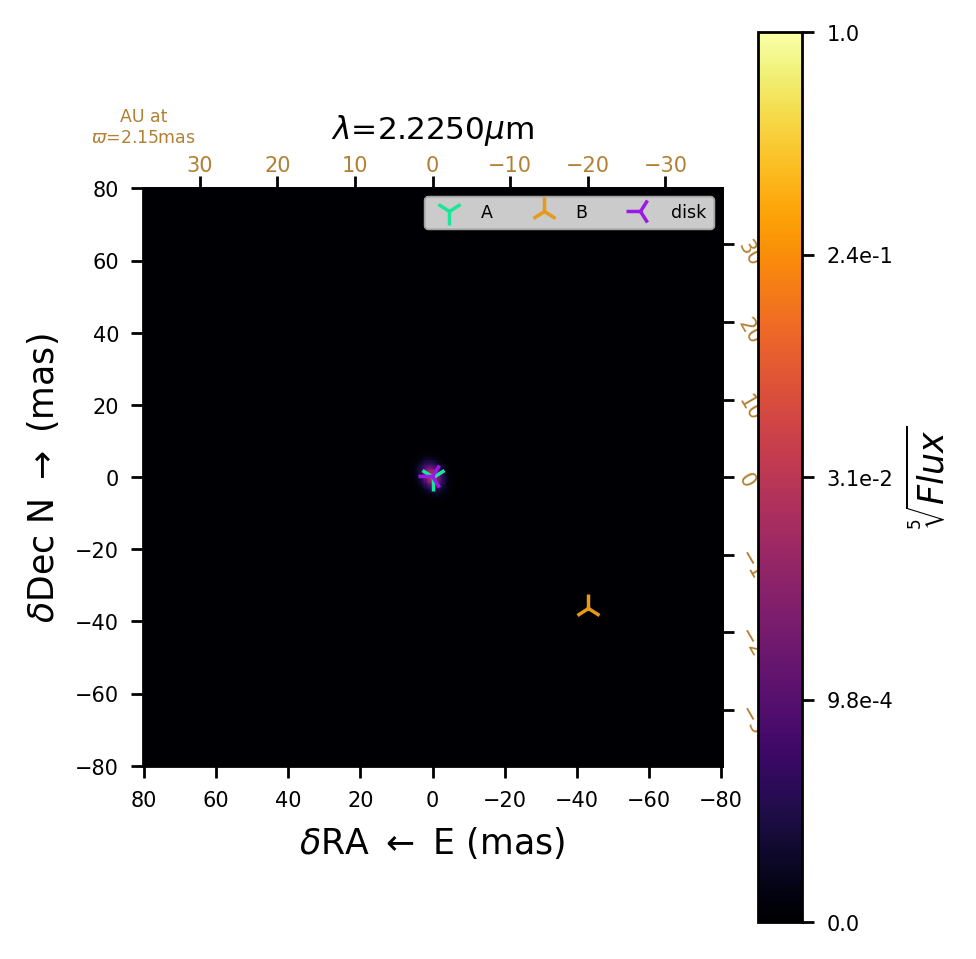}
\caption{HD~37357 (Star+Disk+Binary, companion at $56.3$\,mas). See Appendix~\ref{app:brg} for the Br$\gamma$ analysis.}
\label{fig:app_hd37357}
\end{figure*}

\begin{figure*}
\centering
\includegraphics[width=0.62\textwidth]{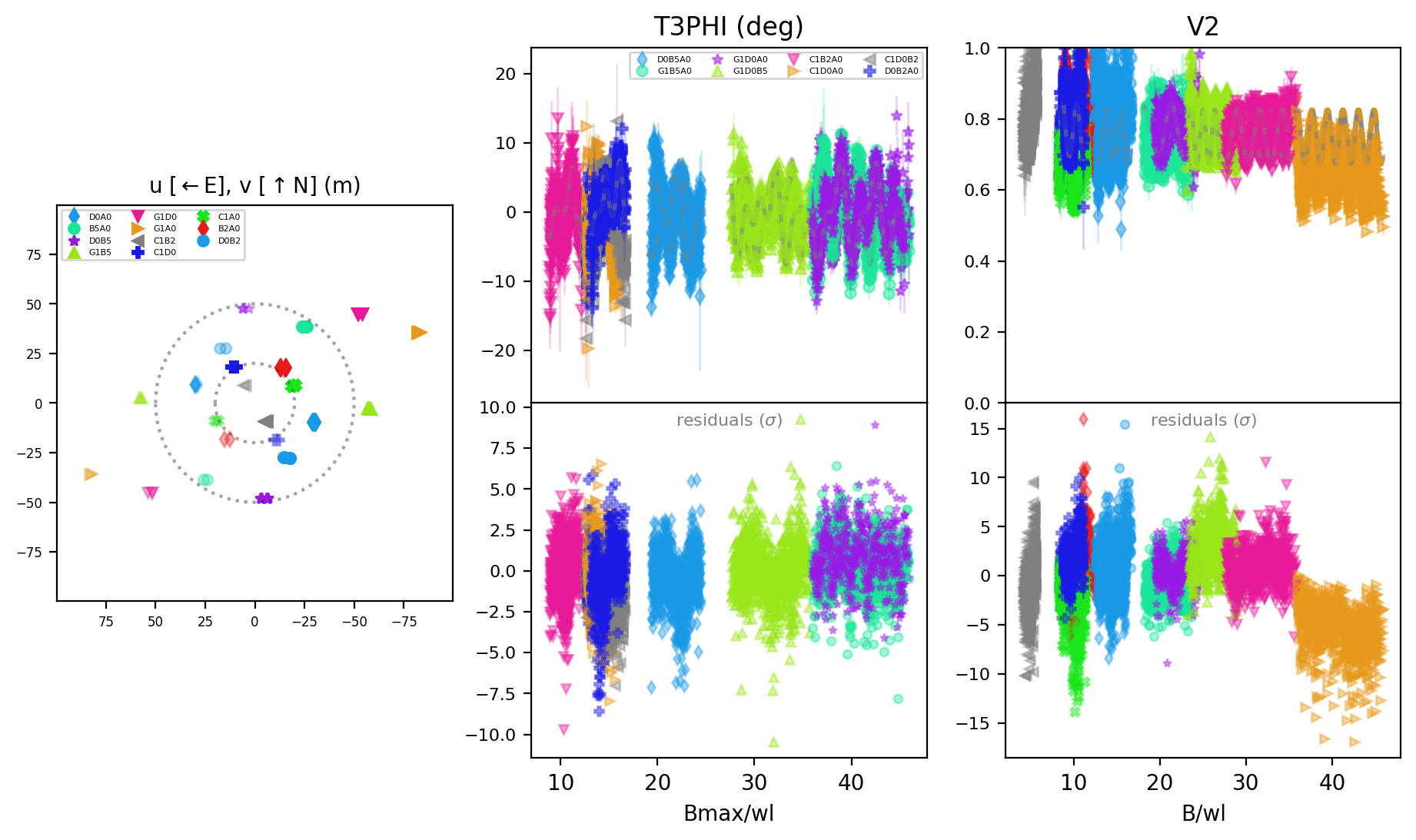}
\hfill
\includegraphics[width=0.36\textwidth]{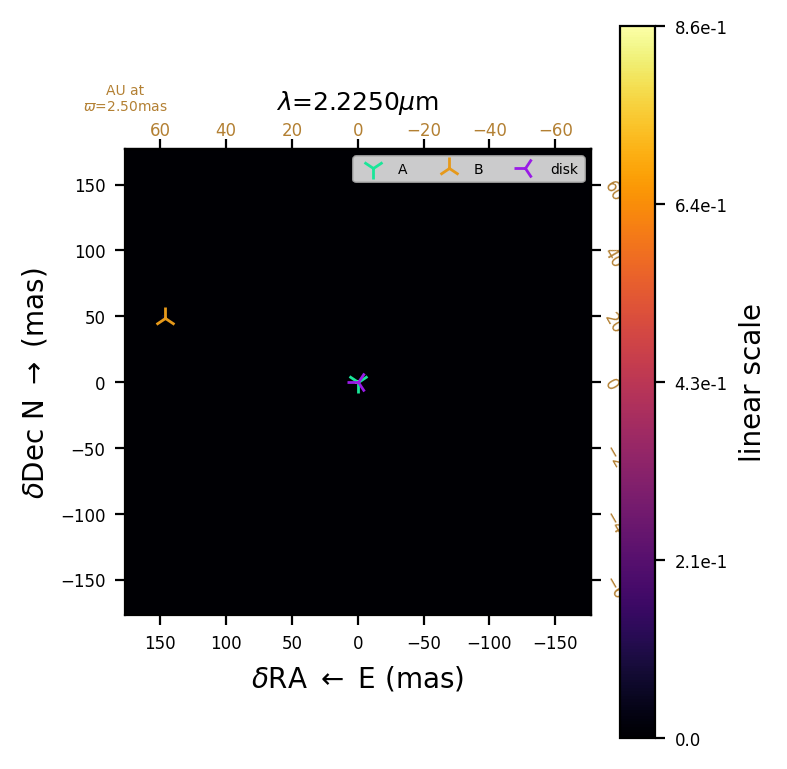}
\caption{2MASS~J05281785 (Star+Disk+Binary, \rev{$i \gtrsim 60^\circ$}, companion at $154$\,mas).}
\label{fig:app_2mass}
\end{figure*}

\begin{figure*}
\centering
\includegraphics[width=0.62\textwidth]{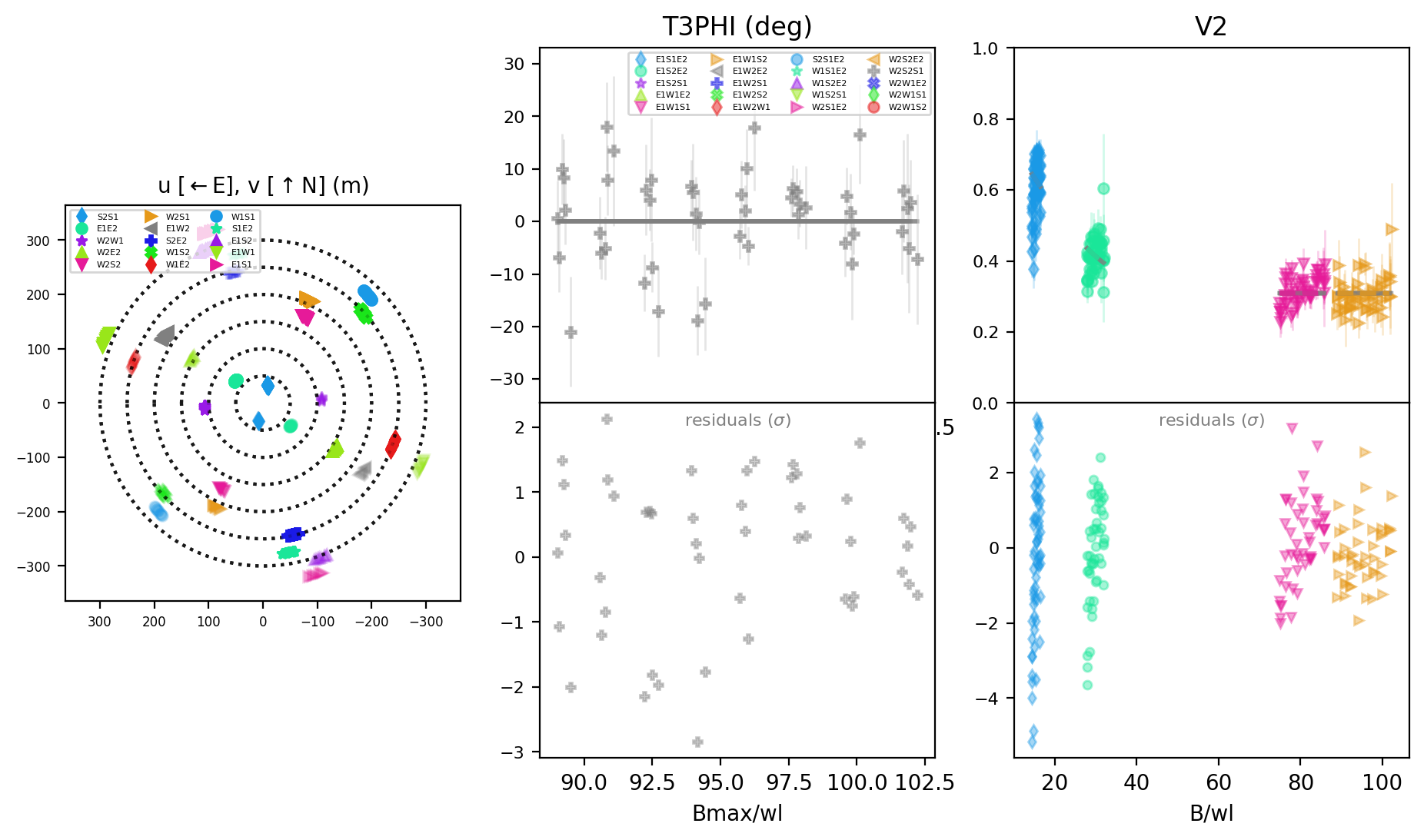}
\hfill
\includegraphics[width=0.36\textwidth]{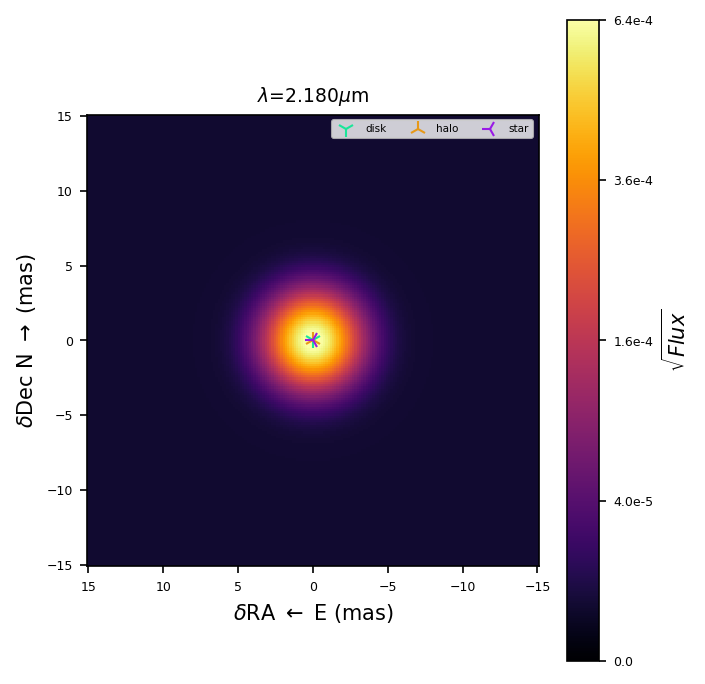}
\\[0.5em]
\includegraphics[width=0.62\textwidth]{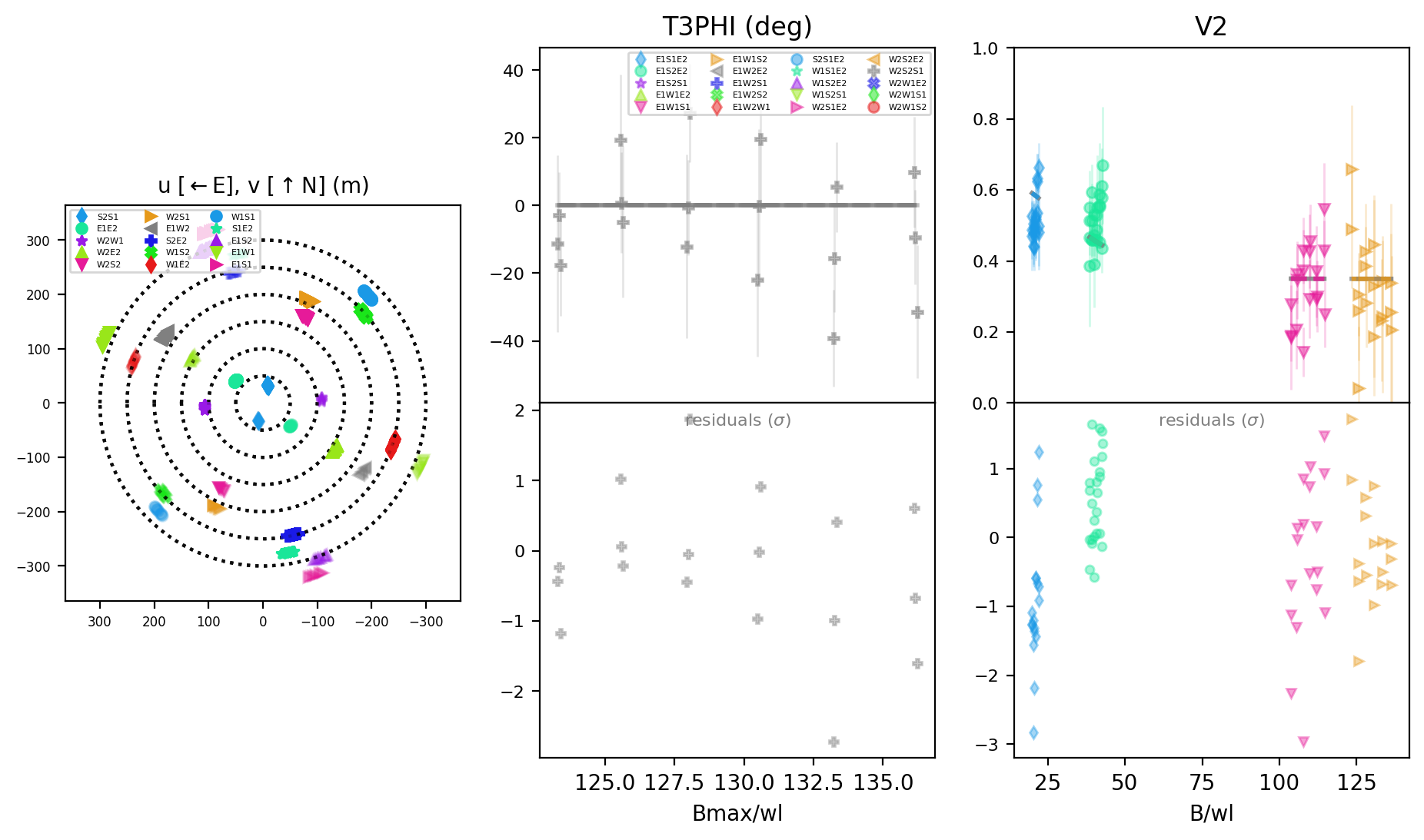}
\hfill
\includegraphics[width=0.36\textwidth]{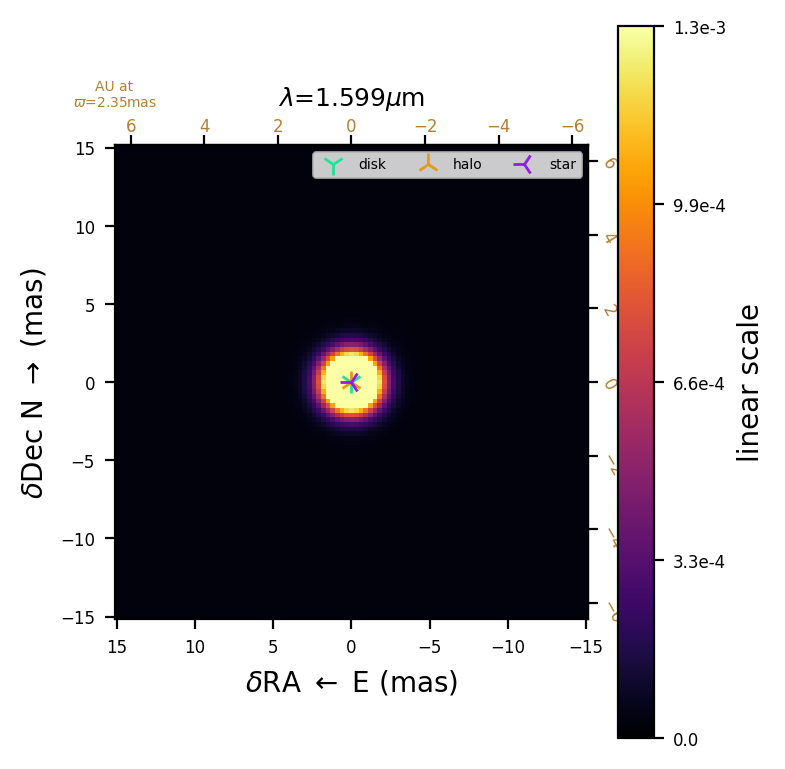}
\caption{HD~275877 / XY~Per (CHARA, Gauss+halo). Top: K-band (MYSTIC, FWHM $= 4.24$\,mas). Bottom: H-band (MIRCX, FWHM $= 2.73$\,mas, halo fixed via $\alpha = 1.5$ scaling). \rev{Only baselines with unflagged data appear in the $V^{2}$ and closure-phase panels (Sect.~\ref{sec:chara_obs}).}}
\label{fig:app_hd275877}
\end{figure*}

\begin{figure*}
\centering
\includegraphics[width=0.62\textwidth]{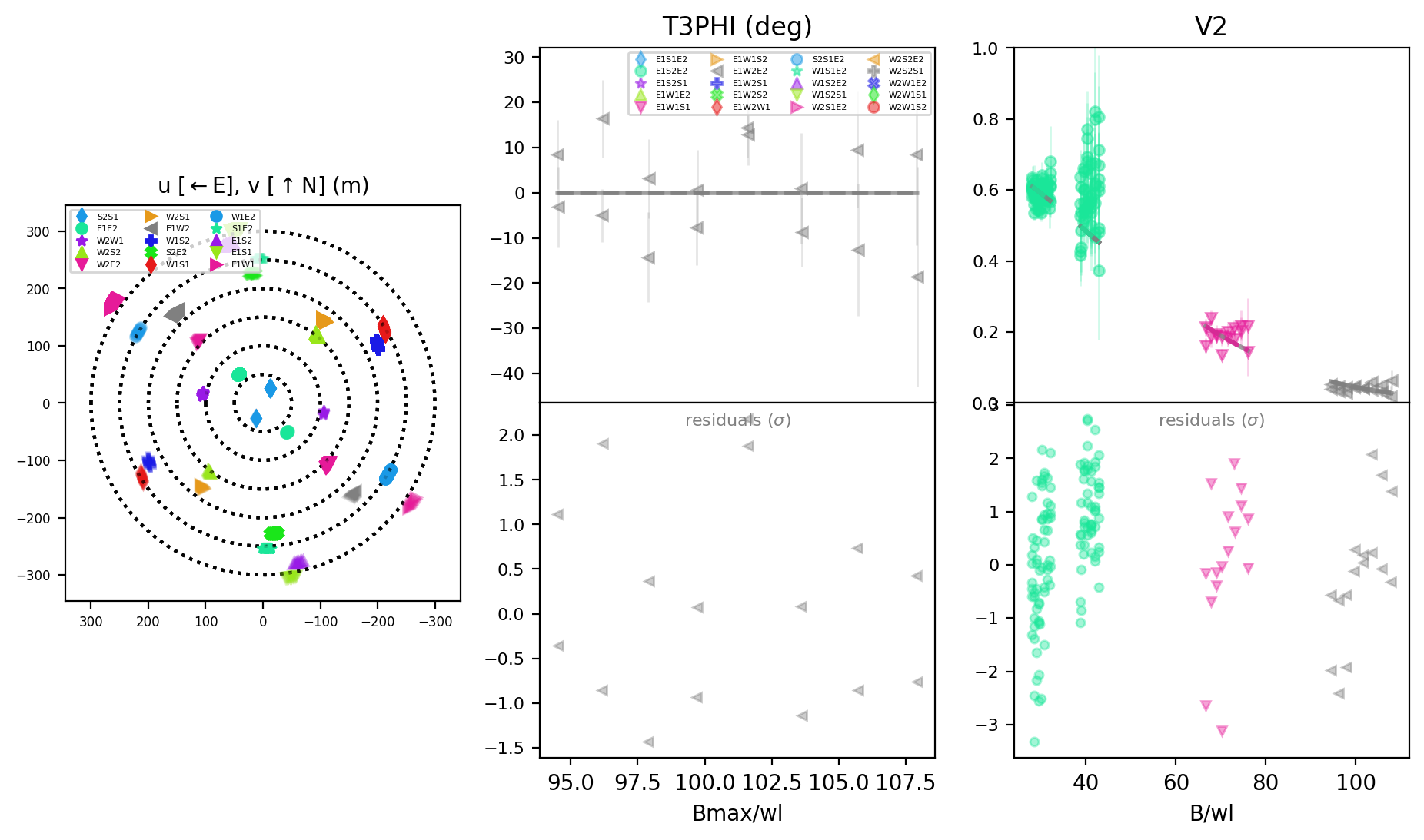}
\hfill
\includegraphics[width=0.36\textwidth]{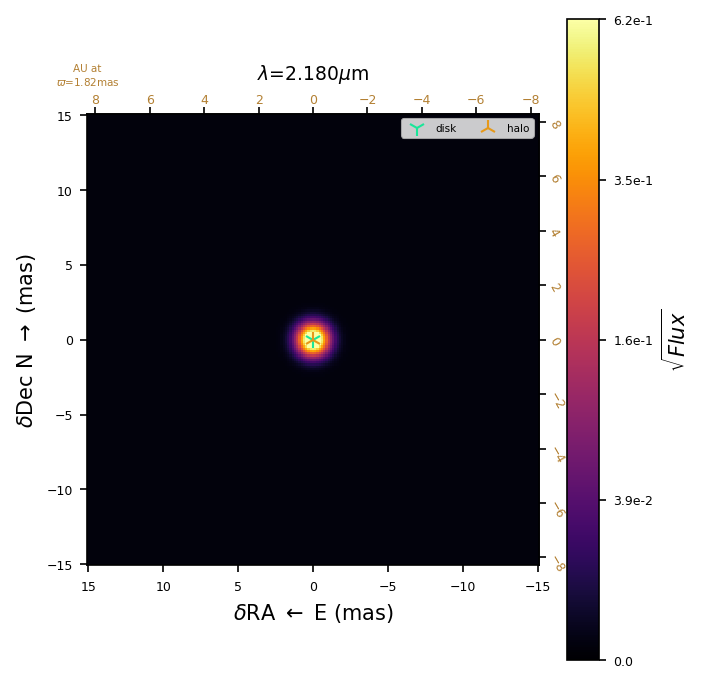}
\caption{HIP~3401 (CHARA, K-band only, Disk+halo, no stellar component). \rev{Only baselines with unflagged data appear in the $V^{2}$ and closure-phase panels (Sect.~\ref{sec:chara_obs}).}}
\label{fig:hip3401_pmoired}
\end{figure*}

Figures~\ref{fig:app_v1650ori}--\ref{fig:hip3401_pmoired} present the \texttt{PMOIRED} geometric model fits for all 13 targets. For each target, the left panel shows the UV coverage, closure phases (T3PHI), and squared visibilities ($V^{2}$) with the best-fit model and residuals. The right panel shows the corresponding model image\rev{, displayed with a square-root stretch on a common $30 \times 30$\,mas field for all single targets so that their angular extents can be compared directly; the two binaries use wider fields to include the companion, and the H-band image of HD~275877 keeps its original field}. All fits were performed as described in Sect.~\ref{sec:pmoired_continuum}.

\end{document}